\documentclass[letterpaper]{article} 

\usepackage[preprint]{aaai2027}
\usepackage[hyphens]{url}  
\usepackage{graphicx} 
\usepackage{natbib}  
\usepackage{caption} 
\usepackage{algorithm}
\usepackage{amsmath,amssymb}
\usepackage{algpseudocode}

\usepackage{tabularx}
\usepackage{multirow}
\usepackage{makecell}

\newcommand{\FOStaticRate}{O\!\left(\sqrt{T+d_{\mathrm{tot}}}\right)}
\newcommand{\FOInRate}{\mathsf{D}_{\mathrm{in}}}
\newcommand{\FOOutRate}{\mathsf{D}_{\mathrm{out}}}

\providecommand{\SBNonDirStaticRate}{
  O\!\left(T^{2/3}+\sqrt{d_{\mathrm{tot}}}\right)
}
\providecommand{\SBDirStaticRate}{
  O\!\left(\sqrt{T+d_{\mathrm{tot}}}\right)
}
\providecommand{\SBSFTTInRate}{
  \ensuremath{\mathsf{SB}_{\mathrm{sftt,in}}}
}
\providecommand{\SBSFTTOutRate}{
  \ensuremath{\mathsf{SB}_{\mathrm{sftt,out}}}
}

\providecommand{\BandNonDirStaticRate}{
  {O\!\left(T^{4/5}+T^{1/2}d_{\mathrm{tot}}^{1/4}\right)}
}
\providecommand{\BandDirStaticRate}{
  {O\!\left(T^{1/2}(T+d_{\mathrm{tot}})^{1/4}\right)}
}
\providecommand{\BandSFTTInRate}{
  \ensuremath{\mathsf{B}_{\mathrm{sftt,in}}}
}
\providecommand{\BandSFTTOutRate}{
  \ensuremath{\mathsf{B}_{\mathrm{sftt,out}}}
}
\providecommand{\BandDirInRate}{
  \ensuremath{\mathsf{B}_{\mathrm{dir,in}}}
}
\providecommand{\BandDirOutRate}{
  \ensuremath{\mathsf{B}_{\mathrm{dir,out}}}
}

\providecommand{\ZOOneStaticRate}{%
  \ensuremath{
  {O\!\left(
  T^{1/2}(T+d_{\mathrm{tot}})^{1/4}
  \right)}}
}
\providecommand{\ZOTwoStaticRate}{%
  \ensuremath{
  O\!\left(
  \sqrt{T+d_{\mathrm{tot}}}
  \right)}
}
\providecommand{\ZOOneInRate}{%
  \ensuremath{\mathsf{ZO}_{1\mathrm P,\mathrm{in}}}
}
\providecommand{\ZOOneOutRate}{%
  \ensuremath{\mathsf{ZO}_{1\mathrm P,\mathrm{out}}}
}
\providecommand{\ZOTwoInRate}{%
  \ensuremath{\mathsf{ZO}_{2\mathrm P,\mathrm{in}}}
}
\providecommand{\ZOTwoOutRate}{%
  \ensuremath{\mathsf{ZO}_{2\mathrm P,\mathrm{out}}}
}

\newcommand{\BandZOTableRef}{Table~\ref{tab:bandit-zo-positioning-drsubmodular}}
\newcommand{\STBAlgorithmRef}{Algorithm~\ref{alg:delayed-stb-generic}}
\newcommand{\FOTZOAlgorithmRef}{Algorithm~\ref{alg:delayed-fotzo}}

\usepackage{newfloat}
\usepackage{listings}
\DeclareCaptionStyle{ruled}{labelfont=normalfont,labelsep=colon,strut=off} 
\floatstyle{ruled}
\newfloat{listing}{tb}{lst}{}
\floatname{listing}{Listing}

\usepackage{booktabs}

\usepackage{amsthm}

\newtheorem{theorem}{Theorem}[section]
\newtheorem{lemma}[theorem]{Lemma}
\newtheorem{corollary}[theorem]{Corollary}

\newtheorem{definition}[theorem]{Definition}

\newtheorem{remark}[theorem]{Remark}

\newtheorem{assumption}[theorem]{Assumption}

\title{A Unified Reduction for Delayed Online Maximization of \\Structured Non-Concave Functions}
\author{
    Hareshkumar Jadav\textsuperscript{\rm 1},
    Yiyang Lu\textsuperscript{\rm 2},
    Mohammad Pedramfar\textsuperscript{\rm 3},
    Ranveer Singh\textsuperscript{\rm 1},
    Vaneet Aggarwal\textsuperscript{\rm 2}
}

\affiliations{
    \textsuperscript{\rm 1}Indian Institute of Technology Indore, India\\
    \textsuperscript{\rm 2}Purdue University, West Lafayette, IN, USA\\
    \textsuperscript{\rm 3}Mila -- Quebec AI Institute and McGill University, Montreal, QC, Canada\\
    hareshjadavcse@gmail.com, yiyanglu@purdue.edu, mohammad.pedramfar@mila.quebec,\\
    ranveer@iiti.ac.in, vaneet@purdue.edu
}

\begin{document}

\maketitle

\begin{abstract}
{Delayed feedback is well understood in online convex optimization, but the reductions that turn online linear optimization into algorithms for structured non-concave objectives, such as DR-submodular functions, assume immediate feedback. We introduce $\mathtt{DOLIL}$, a reduction that runs one immediate-feedback online linear learner on surrogate vectors in the order in which they arrive, while the learner plays an action computed from its internal iterate. Adapting the analysis of delayed online gradient descent, we bound the regret by the regret of the linear learner, a drift caused by stale feedback, and a drift caused by out-of-order feedback. With projected online gradient ascent, $\mathtt{DOLIL}$ attains static $\alpha$-regret $O(\sqrt{T+d_{\mathrm{tot}}})$, where $d_{\mathrm{tot}}$ is the total delay, and dynamic regret whose out-of-order term vanishes when feedback arrives in order. Combined with blocking, smoothing, and one- or two-point value queries, the reduction gives static and dynamic guarantees under semi-bandit, bandit, and zeroth-order feedback. It recovers known delayed rates for convex losses and for two DR-submodular settings, and it gives new guarantees for non-monotone DR-submodular, weakly up-concave, and one-sided smooth objectives.}
\end{abstract}


\section{Introduction}

In many online decision-making problems, an action must be selected before the consequences of earlier actions are observed. Such delayed feedback arises in recommendation, online advertising, influence maximization, and asynchronous learning systems~\cite{he2014facebook,mcmahan2013adclick,mehta2007adwords,chen2012time,yang2016continuous,mcmahan2014delay}. Delayed online optimization is well understood for convex losses and concave rewards~\cite{joulani2013online,quanrud2015online,mcmahan2014delay,joulani2016delay,flaspohler2021online,wan2022online,wu2024online,qiu2025exploiting,wan2024nonstationary}. However, many online maximization problems involve structured non-concave objectives, including DR-submodular, one-sided smooth, and weakly up-concave functions. The recently introduced framework of upper-linearizability unifies these classes and transfers immediate-feedback online linear optimization guarantees to structured non-concave maximization~\cite{pedramfar2024linearizable,lu2026upper,pedramfar2026gamma}. Existing upper-linearizable reductions, however, fundamentally assume immediate feedback.

Upper-linearizable reductions form a surrogate vector at an internal point $z_t$ of the base learner, while the learner plays the possibly different action $h(z_t)$. The upper-linearization inequality accounts for this distinction. Under delayed feedback, the surrogate generated at $z_t$ may reach the base learner after it has moved to a later iterate, and feedback may arrive out of order. In addition, for some function classes, the surrogate is constructed from gradients at points other than the played action. The available feedback model therefore determines how the required surrogate can be obtained or estimated.

To handle delayed feedback, we introduce the Delayed Online Linearizable to Immediate Linear meta-algorithm ($\mathtt{DOLIL}$). It maintains one immediate-feedback online linear learner, plays $h(z_t)$ at its current iterate $z_t$, and passes delayed surrogate vectors to the learner in their arrival order, as in the $\mathtt{SOLID}$ reduction~\cite{joulani2016delay}. Theorem~\ref{thm:stronger-blackbox-reduction} bounds the delayed dynamic $\alpha$-regret by the regret of the linear learner plus two drift terms. The \emph{prediction drift} measures how far the learner moves between the generation of a surrogate and its processing, and the \emph{comparator-arrival drift} measures the mismatch between the comparator sequence and the processing order. For convex losses, the same decomposition appears in the analysis of delayed online gradient descent by \cite{wan2024nonstationary}. Our contribution is to extend this analysis to upper-linearizable rewards with a general action map and to obtain guarantees under the feedback models considered in this work.

\begin{table*}[t]
\centering
{\small
\setlength{\tabcolsep}{4pt}
\begin{tabularx}{\textwidth}{
@{}
p{3.8cm}
p{8.15cm}
p{3.6cm}
X
@{}
}
\toprule
\textbf{Function class}
&
\textbf{Setting and source}
&
\textbf{Approximation factor \(\boldsymbol{\alpha}\)}
&
\textbf{ID}
\\
\midrule

\multirow{4}{2.45cm}{DR-submodular}
&
Monotone, \(0\in\mathcal K\)
\cite{pedramfar2024linearizable}
&
\(1-e^{-1}\)
&
FC\,1
\\
\cmidrule(lr){2-4}

&
Monotone, general convex \(\mathcal K\)
\cite{pedramfar2024linearizable}
&
\(\frac{1}{2}\)
&
FC\,2
\\
\cmidrule(lr){2-4}

&
Non-monotone (d.c.)
{\cite{lu2026upper}}
&
\(\frac{1}{e}\)
&
FC\,3
\\
\cmidrule(lr){2-4}

&
Non-monotone (general, \(\min_{\mathbf{x}\in\mathcal K}\|\mathbf{x}\|_\infty<1\))
{\cite{mualem2023resolving,pedramfar2024linearizable}}
&
\(\frac{1-\min_{\mathbf{x}\in\mathcal K}\|\mathbf{x}\|_\infty}{4}\)
&
FC\,4
\\
\midrule

\(\gamma\)-weakly \(\theta\)-up-concave
&
Monotone
\cite{pedramfar2026gamma}
&
\(1-e^{-\gamma\,\mathrm{geom}_{{\theta}}(\mathcal K)}\)
&
FC\,5
\\
\midrule

\(\sigma\)-one-sided smooth (OSS)
&
Monotone, matroid constraint
\cite{pedramfar2026gamma}
&
{\mbox{\(1-\exp\!\bigl(-\frac{1}{2^{2\sigma}(2\sigma+1)}\bigr)\)}}
&
FC\,6
\\
\bottomrule
\end{tabularx}
}

\caption{
Function classes considered in this work and their approximation factors $\alpha$. Here, FC denotes a function class and d.c.\ denotes a downward-closed convex domain. See Appendix~\ref{app:upper-linearizable-classes} for the definitions of the notation and details of function classes.}
\label{tab:function-class-catalogue}
\end{table*}

\begin{table}[t]
\centering
{\small
\setlength{\tabcolsep}{3pt}
\begin{tabularx}{\columnwidth}{
@{}
p{1.5cm}
p{3.5cm}
X
@{}
}
\toprule
\textbf{Function class(es)}
&
\textbf{\(\boldsymbol{\alpha}\)-static regret}
&
\textbf{\(\boldsymbol{\alpha}\)-dynamic regret}
\\
\midrule

FC\,1,4
&
\makecell[l]{
\textbf{Prior}~\cite{zhang2024boosting}:\\ \(\FOStaticRate\)\\
\textbf{Ours}: \(\FOStaticRate\)
}
&
\makecell[l]{
\textbf{Ours}: \(\FOInRate\) (in-order)\\
\hphantom{\textbf{Ours}: }\(\FOOutRate\) (general)
}
\\
\midrule

FC\,2,3,5-{6}
&
\(\textbf{Ours}: \FOStaticRate\)
&
\makecell[l]{
\textbf{Ours}: \(\FOInRate\) (in-order)\\
\hphantom{\textbf{Ours}: }\(\FOOutRate\) (general)
}
\\
\bottomrule
\end{tabularx}
}

\caption{Delayed first-order full-information regret guarantees. The exact-surrogate and single-query stochastic guarantees follow from Theorem~\ref{thm:oga-upper-linearizable-specialization} and Corollary~\ref{cor:stochastic-surrogates}, respectively; the static and dynamic corollaries are given in Appendix~\ref{sec:proof_coro}. For FC\,5--6, dynamic comparators lie in $\mathcal X=\mathcal K^{\max}$, while the static benchmark is over $\mathcal K$. To the best of our knowledge, all listed guarantees are new except the static guarantees for FC\,1 and FC\,4. Let $\mathcal R_T:=\sqrt{(T+d_{\mathrm{tot}})(D^2+DP_T(u_{1:T}))}$. The in-order rate is $\FOInRate:=O(\mathcal R_T)$, and the general arrival-order rate is $\FOOutRate:=O\!\left(\mathcal R_T+\min\{DT,d_{\max}P_T(u_{1:T})\}\right)$. The stepsize is tuned to a total-delay budget and, for dynamic regret, a path-length budget; see Remark~\ref{rem:parameter-knowledge}.}
\label{tab:positioning-unified}
\end{table}

\begin{table}[t]
\centering
{\small
\setlength{\tabcolsep}{3pt}
\begin{tabularx}{\columnwidth}{
@{}
p{2cm}
p{2.70cm}
X
@{}
}
\toprule
\textbf{Function class(es)}
&
\textbf{\(\boldsymbol{\alpha}\)-static regret}
&
\textbf{\(\boldsymbol{\alpha}\)-dynamic regret}
\\
\midrule

FC\,2
&
\(\SBDirStaticRate\)
&
\makecell[l]{
\(\FOInRate\) (in-order)\\
\(\FOOutRate\) (general)
}
\\
\midrule

FC\,1,\,3-{6}
&
\(\SBNonDirStaticRate\)
&
\makecell[l]{
\(\SBSFTTInRate\) (in-order)\\
\(\SBSFTTOutRate\) (general)
}
\\
\bottomrule
\end{tabularx}
}
\caption{Delayed semi-bandit regret guarantees. FC\,2 is the direct subclass and uses $\mathtt{DOLIL}(\mathtt{OGA})$, while the remaining function classes are non-direct and use $\mathtt{SFTT}(\mathtt{DOLIL}(\mathtt{OGA}))$. The corresponding corollaries are given in Appendices~\ref{sec:proof_coro} and~\ref{sec:proofs-delayed-semibandit-corollaries1}. Let $\mathcal S_T:={T^{2/3}(1+P_T(u_{1:T}))^{1/3}+\sqrt{d_{\mathrm{tot}}(1+P_T(u_{1:T}))}}$. The non-direct in-order and general arrival-order rates are $\SBSFTTInRate:=O(\mathcal S_T)$ and $\SBSFTTOutRate:=O\!\left(\mathcal S_T+{\min\{T,d_{\max}P_T(u_{1:T})\}}\right)$, respectively. {The stepsize and block length are tuned to a total-delay budget and, for dynamic regret, a path-length budget; see Remark~\ref{rem:parameter-knowledge}. The non-direct results assume oblivious rewards and delays.}}
\label{tab:semi-bandit-positioning-unified}
\end{table}

Instantiating $\mathtt{DOLIL}$ with projected online gradient ascent yields static and dynamic regret guarantees for upper-linearizable objectives, with dynamic regret depending explicitly on the comparator path length, total delay, and feedback-arrival order. The framework recovers delayed online convex optimization as a special case and matches known static regret guarantees for previously studied delayed DR-submodular settings~\cite{zhang2022online,zhang2024boosting}. We further extend the analysis to semi-bandit, bandit, and zeroth-order feedback. For semi-bandit feedback, our delayed Stochastic Full-information To Trivial-query ($\mathtt{SFTT}$) reduction handles moving comparators and the delays induced by randomized block queries. For bandit feedback, our delayed Semi-bandit To Bandit ($\mathtt{STB}$) reduction uses one-point value observations to estimate first-order feedback for smoothed objectives. For zeroth-order full-information feedback, our delayed First-Order To Zeroth-Order ($\mathtt{FOTZO}$) reductions use one-point or two-point value queries to construct first-order estimates for smoothed objectives. Together, these results provide a unified treatment of delayed feedback across several structured non-concave function classes and feedback models.

Our contributions are summarized as follows.

\begin{itemize}

\item \textbf{A delay-aware black-box reduction for upper-linearizable maximization.} We introduce $\mathtt{DOLIL}$, which converts any immediate-feedback online linear algorithm into a delayed upper-linearizable algorithm. Theorem~\ref{thm:stronger-blackbox-reduction} bounds its regret by the base linear regret, the prediction drift, and the comparator-arrival drift, which adapts the decomposition of \cite{wan2024nonstationary} from convex losses to upper-linearizable rewards.

\item \textbf{Unified static and dynamic regret guarantees.} With projected $\mathtt{OGA}$ as the base learner, we obtain the delayed first-order static rate $O\!\left(\sqrt{T+d_{\mathrm{tot}}}\right)$ together with path-length-dependent dynamic guarantees and sharper rates under in-order arrivals. The results apply to DR-submodular, one-sided smooth, and $\gamma$-weakly $\theta$-up-concave objectives, as listed in Table~\ref{tab:function-class-catalogue}. Table~\ref{tab:positioning-unified} lists the first-order regret rates.

\item \textbf{Extensions to semi-bandit, bandit, and zeroth-order feedback.} We develop delayed $\mathtt{SFTT}$, $\mathtt{STB}$, and one- and two-point $\mathtt{FOTZO}$ transfers, and tune their block lengths and smoothing radii to delay and path-length budgets. The semi-bandit rates are summarized in Table~\ref{tab:semi-bandit-positioning-unified}, and the bandit and zeroth-order rates are given in \BandZOTableRef. To the best of our knowledge, these results provide the first delayed static and dynamic regret guarantees for the considered subclasses under these feedback models.

\end{itemize}

We use $d_t\ge 0$, with $d_t=0$ denoting immediate feedback. Some prior works instead use $d_t\ge 1$, with $d_t=1$ denoting immediate feedback. Thus, their total delay equals $T$ in the no-delay setting, whereas under our convention $d_{\mathrm{tot}}=0$. A detailed discussion of related work is provided in Appendix~\ref{sec:related}. Details of the six upper-linearizable subclasses considered in this work, including their parameters \((\alpha,\beta,h,g)\), are provided in Appendix~\ref{app:upper-linearizable-classes}.

\section{Preliminaries}
\label{sec:prelim}

Let \(T\in\mathbb N\) be the time horizon and \(\mathcal K\subseteq\mathbb R^d\) a non-empty, compact, convex decision set. At each round \(t\in[T]\), the learner chooses \(x_t\in\mathcal K\) using only previously revealed information. The adversary then selects \(f_t:\mathcal K\to\mathbb R\), and the learner incurs the reward \(f_t(x_t)\). Depending on the feedback model, the learner may receive a gradient, subgradient, or a function value. We call the feedback \emph{first-order} or \emph{zeroth-order full-information} when the learner may query a gradient or value oracle of \(f_t\) at points that may differ from the played action \(x_t\), and \emph{semi-bandit} or \emph{bandit} when its only query is at \(x_t\).

Under delayed feedback, the feedback generated at round \(t\) arrives at the end of round \(t+d_t\), where \(d_t\in\{0,\ldots,T-t\}\), ensuring that all feedback arrives by round \(T\). Define $d_{\max}:=\max_{t\in[T]}d_t$, $d_{\mathrm{tot}}:=\sum_{t=1}^T d_t$, and $F_t:=\{i\in[T]:i+d_i=t\}$. Thus, \(F_t\) contains the feedback indices arriving at round \(t\), and \(F_1,\ldots,F_T\) partition \([T]\).  We next recall upper-linearizable function classes~\cite{pedramfar2024linearizable}.

\begin{definition}[Upper-linearizable function]
\label{def:upper-linearizable-clean}
A function class $\mathcal F$ over $\mathcal K$ is \emph{upper-linearizable} if there exist $0<\alpha\le1$, $\beta>0$, $g:\mathcal F\times\mathcal K\to\mathbb R^d$, and $h:\mathcal K\to\mathcal K$ such that, for all $f\in\mathcal F$ and $x,y\in\mathcal K$,
\begin{equation}\label{eq:upper-linearizable-clean}
\alpha f(y)-f(h(x))
\le
\beta\langle g(f,x),y-x\rangle.
\end{equation}
\end{definition}

\begin{remark}
Introduced in \cite{pedramfar2024linearizable}, this class covers several structured non-concave objectives, including monotone and non-monotone DR-submodular functions over general and downward-closed convex domains \cite{pedramfar2024linearizable,lu2026upper}, $\gamma$-weakly $\theta$-up-concave functions, and one-sided smooth functions \cite{pedramfar2026gamma}. Appendix~\ref{app:upper-linearizable-classes} gives the parameters of each class.
\end{remark}

For FC~5 and FC~6, let $\mathcal K^{\max}:=\overline{\operatorname{conv}}\{v\in\mathcal K:\nexists\,u\in\mathcal K\text{ with }u\ge v,\ u\ne v\}$ be the closed convex hull of the coordinatewise maximal points of $\mathcal K$. We use the internal domain $\mathcal X:=\mathcal K^{\max}$ for these classes because their stated upper-linearization guarantees hold on $\mathcal K^{\max}$; for FC~1--4, we set $\mathcal X:=\mathcal K$. The base learner and dynamic comparators lie in $\mathcal X$, while actions and first-order queries may lie in $\mathcal K$. For FC~5--6, monotonicity ensures that the static benchmarks over $\mathcal K^{\max}$ and $\mathcal K$ coincide. We assume access to a projection oracle for $\mathcal K^{\max}$ and to evaluations of the weight $\ell_\theta$ defined in Appendix~\ref{app:upper-linearizable-classes}; these computations are not included in the gradient-query counts.

For FC~1--4, $\mathcal K\subseteq[0,1]^d$, and each reward $f_t$ is the restriction to $\mathcal K$ of a function that is continuously differentiable on an open set containing $[0,1]^d$ and is nonnegative and DR-submodular on $[0,1]^d$. For FC~1 and FC~2, this function is also monotone on $[0,1]^d$.

Let $\mathcal L_0:=\operatorname{span}(\mathcal K-\mathcal K)$, $k:=\dim(\mathcal L_0)$, and let $P_{\mathcal L_0}$ denote the orthogonal projection onto $\mathcal L_0$. For a differentiable function $\psi$, write $\nabla_{\mathcal L_0}\psi:=P_{\mathcal L_0}\nabla\psi$. Since $u-z\in\mathcal L_0$ for all $u,z\in\mathcal K$, every $w\in\mathbb R^d$ satisfies
\begin{equation}\label{eq:projected-surrogate}
\langle P_{\mathcal L_0}w,u-z\rangle
=
\langle w,u-z\rangle,
\qquad
\|P_{\mathcal L_0}w\|_2\le\|w\|_2.
\end{equation}
Thus, projecting $g$ onto $\mathcal L_0$ preserves the upper-linearization inequality and its norm bound. We take $g$ to be this projected surrogate throughout the paper.

For each realized adversary \(B=(B_1,\ldots,B_T)\in\mathrm{Adv}\), which determines \(f_{1:T}\) and their delayed feedback, let \(x_t\in\mathcal K\) be the action of an online algorithm \(\mathcal A\), and define, for \(u_{1:T}\in\mathcal K^T\), $$\Delta_{\alpha,B}^{T,\mathcal A}(u_{1:T}):=\alpha\sum_{t=1}^T f_t(u_t)-\sum_{t=1}^T f_t(x_t).$$ For any nonempty compact comparator set \(\mathcal U\subseteq\mathcal K^T\), the worst-case expected \(\alpha\)-regret is
\begin{equation}\label{eq:general-alpha-regret}
\mathcal R_{\alpha,\mathrm{Adv}}^{T,\mathcal A}(\mathcal U)
:=
\sup_{B\in\mathrm{Adv}}
\mathbb E\!\left[
\sup_{u_{1:T}\in\mathcal U}
\Delta_{\alpha,B}^{T,\mathcal A}(u_{1:T})
\right],
\end{equation}
where the expectation is over the randomness of \(\mathcal A\) and the feedback oracle. For \(\mathrm{Adv}=\{B\}\), we write \(\mathcal R_{\alpha,B}^{T,\mathcal A}(\mathcal U)\).

Let $\mathcal K_\star^T:=\{(u,\ldots,u)\in\mathcal K^T:u\in\mathcal K\}$. The $\alpha$-static regret is $\mathcal R_{\alpha,\mathrm{Adv}}^{T,\mathcal A}(\mathcal K_\star^T)$, which we write as $\mathcal R_{\alpha,\mathrm{Adv}}^{T,\mathcal A}$. For a comparator sequence $u_{1:T}\in\mathcal K^T$, the comparator-wise $\alpha$-dynamic regret is $\mathcal R_{\alpha,\mathrm{Adv}}^{T,\mathcal A}(\{u_{1:T}\})$, denoted by $\mathcal{DR}_{\alpha,\mathrm{Adv}}^{T,\mathcal A}(u_{1:T})$. Its path length is $P_T(u_{1:T}):=\sum_{t=2}^T\|u_t-u_{t-1}\|_2$. In the comparator-wise definition, $u_{1:T}$ is fixed independently of the learner's randomness. We omit $\mathcal A$ or $\mathrm{Adv}$ from the notation when clear from context.

The goal is to obtain delayed-feedback algorithms with regret sublinear in $T$ and explicit dependence on the total delay and, for dynamic regret, the comparator variation. We use the following standard boundedness and base-learner assumptions~\cite{pedramfar2024linearizable,qiu2025exploiting,wan2024nonstationary}.

\begin{assumption}
\label{ass:bounded-linearization-clean}
There exists $G>0$ such that $\|g(f,x)\|_2\le G$ for all $f\in\mathcal F$ and $x\in\mathcal X$.
\end{assumption}

\begin{assumption}
\label{ass:diameter-clean}
There exists $D>0$ such that $\|x-y\|_2\le D$ for all $x,y\in\mathcal K$.
\end{assumption}

\begin{assumption}
\label{ass:base-linear-guarantee}
Let $\mathcal A$ be an immediate-feedback online linear algorithm. For every $N\in\mathbb N$, $q_{1:N}\in(\mathbb R^d)^N$, and $v_{1:N}\in\mathcal X^N$, when run on $\ell_n(y):=-\langle q_n,y\rangle$, $\mathcal A$ outputs $y_{1:N}\in\mathcal X^N$ satisfying
\begin{equation}\label{eq:base-linear-regret}
\sum_{n=1}^N\langle q_n,v_n-y_n\rangle
\le
\mathcal B_{\mathcal A}(v_{1:N};q_{1:N}),
\end{equation}
where $\mathcal B_{\mathcal A}$ is its regret bound.
\end{assumption}

For a constant comparator $v_1=\cdots=v_N=v$, write $\mathcal B_{\mathcal A}(v;q_{1:N}):=\mathcal B_{\mathcal A}((v,\ldots,v);q_{1:N})$. Our delayed wrapper uses an immediate-feedback online linear algorithm $\mathcal A$. At the start of round $t$, $\mathcal A$ has processed $\sum_{i=1}^{t-1}|F_i|$ feedback items, so we define $m(t):=1+\sum_{i=1}^{t-1}|F_i|$. The wrapper sets $z_t:=y_{m(t)}$, plays $x_t:=h(z_t)$, and issues a query for $s_t:=g(f_t,z_t)$, which satisfies $\|s_t\|_2\le G$ under Assumption~\ref{ass:bounded-linearization-clean}. The queried surrogate is received at the end of round $t+d_t$ and is then processed by $\mathcal A$.

\begin{definition}[Arrival order]
\label{def}
Let $c_1,\ldots,c_T$ be the permutation of $[T]$ such that $s_{c_n}$ is the $n$-th feedback vector processed by $\mathcal A$. Thus, $(s_{c_1},\ldots,s_{c_T})$ is the arrival-ordered surrogate sequence. Ties within a round are resolved by increasing original indices.
\end{definition}

The number of updates that occur while a feedback vector is pending is measured by its virtual delay lag.

\begin{definition}[Virtual delay lag]
\label{def1}
For each $n\in[T]$, define $\lambda_n:=n-m(c_n)$. Thus, $\lambda_n$ counts the updates performed while the feedback from round $c_n$ was pending, and $z_{c_n}=y_{m(c_n)}=y_{n-\lambda_n}$.
\end{definition}

\section{Delayed First-Order Full-Information Feedback}
\label{sec:main_result}

We introduce the Delayed Online Linearizable to Immediate Linear wrapper ($\mathtt{DOLIL}$), a single-instance meta-algorithm that converts delayed upper-linearizable maximization into immediate-feedback Online Linear Optimization (OLO). Here, $t$ indexes rounds of the delayed problem, whereas $n$ indexes updates of the immediate-feedback base algorithm and advances only when feedback is processed.

At round $t$, $\mathtt{DOLIL}$ uses the current base iterate $y_n$ as its internal point $z_t$, plays $h(z_t)$, and queries the surrogate $s_t=g(f_t,z_t)$. Upon receiving delayed surrogates, it passes them to $\mathcal A$ in arrival order, as described in Algorithm~\ref{alg:DOLIL-clean}.

\begin{algorithm}
\caption{Delayed Online Linearizable to Immediate Linear ($\mathtt{DOLIL}$)}
\label{alg:DOLIL-clean}
\begin{algorithmic}[1]
\Require Immediate-feedback online linear algorithm $\mathcal A$
\State Initialize $n\gets1$, let $y_1\in\mathcal X$ be the initial output of $\mathcal A$
\For{$t=1,\ldots,T$}
    \State Set $z_t\gets y_n$ and play $x_t\gets h(z_t)$
    \State Issue a query for $s_t:=g(f_t,z_t)$
    \State Receive $\{s_k:k\in F_t\}$
    \For{each $k\in F_t$ in increasing order}
        \State Feed $\ell_n(y):=-\langle s_k,y\rangle$ to $\mathcal A$
        \State Let $y_{n+1}\in\mathcal X$ be the next output of $\mathcal A$
        \State Set $n\gets n+1$
    \EndFor
\EndFor
\end{algorithmic}
\end{algorithm}

\begin{remark}
Depending on the function class, the surrogate $s_t$ may be constructed using an auxiliary function or oracle queries at points other than $z_t$. The transfer results in this section use the exact surrogate $s_t=g(f_t,z_t)$; Corollary~\ref{cor:stochastic-surrogates} extends the $\mathtt{DOLIL}(\mathtt{OGA})$ guarantee to conditionally unbiased estimates when the rewards and delays are fixed in advance, as in \cite{pedramfar2026linearizable}. The semi-bandit, bandit, and zeroth-order results also use such estimates under this assumption.
\end{remark}

\subsection{Regret Transfer Results}
\label{subsec:regret-transfer-results}

Define the prediction and comparator-arrival drifts, respectively, by $\Delta_{\mathcal A}:=\sum_{n=1}^T\|y_n-y_{n-\lambda_n}\|_2$ and $C_T(u_{1:T};c_{1:T}):=\sum_{n=1}^T\|u_n-u_{c_n}\|_2$. The first measures the effect of stale surrogate feedback, while the second captures the mismatch caused by out-of-order arrivals. Both terms appear in the analysis of delayed online gradient descent for convex losses \cite{wan2024nonstationary}. The following result transfers the immediate-feedback linear regret of $\mathcal A$ to the delayed upper-linearizable setting.

\begin{theorem}
\label{thm:stronger-blackbox-reduction}
Suppose that $\mathcal F$ is upper-linearizable and Assumptions~\ref{ass:bounded-linearization-clean} and~\ref{ass:base-linear-guarantee} hold. Then, for every $u_{1:T}\in\mathcal X^T$, the \(\mathtt{DOLIL}\) meta-algorithm with base algorithm \(\mathcal A\) guarantees
\begin{equation}\label{eq:stronger-blackbox-reduction}
\begin{aligned}
\mathcal{DR}_{\alpha,\mathrm{Adv}}^{T,\mathtt{DOLIL}(\mathcal A)}
(u_{1:T})
&\le
\beta\sup_{B\in\mathrm{Adv}}
\mathbb E\Bigl[
\mathcal B_{\mathcal A}
(u_{1:T};s_{c_1:c_T})
\\
&\quad
+G\Delta_{\mathcal A}
+G C_T(u_{1:T};c_{1:T})
\Bigr],
\end{aligned}
\end{equation}
where the expectation is over the learner and feedback-oracle randomness.
\end{theorem}

The proof is given in Appendix~\ref{sec:first_proof}. Assumption~\ref{ass:base-linear-guarantee} does not bound the prediction drift $\Delta_{\mathcal A}$, which we control separately for $\mathtt{OGA}$ below. For a constant comparator, $C_T(u_{1:T};c_{1:T})=0$, giving the following static guarantee, which is proved in Appendix~\ref{sec:proof-static-regret-transfer}.

\begin{corollary}[Static regret transfer]
\label{cor:static-regret-transfer}
Under the assumptions of Theorem~\ref{thm:stronger-blackbox-reduction}, $\mathtt{DOLIL}(\mathcal A)$ guarantees
\begin{equation*}\label{eq:static-regret-transfer}
\begin{aligned}
\mathcal R_{\alpha,\mathrm{Adv}}^{T,\mathtt{DOLIL}(\mathcal A)}
&\le
\beta\sup_{B\in\mathrm{Adv}}
\mathbb E\Bigl[
\sup_{u\in\mathcal X}
\mathcal B_{\mathcal A}(u;s_{c_1:c_T})
+G\Delta_{\mathcal A}
\Bigr].
\end{aligned}
\end{equation*}
\end{corollary}

\subsection{Special Case: $\mathtt{OGA}$ as Base Algorithm}

We instantiate \(\mathtt{DOLIL}\) with projected online gradient ascent \(\mathtt{OGA}\). At virtual round \(n\), the base algorithm receives the linear loss \(\ell_n(y):=-\langle s_{c_n},y\rangle\), or, equivalently, the linear reward \(r_n(y):=\langle s_{c_n},y\rangle\). Starting from any \(y_1\in\mathcal X\), it updates
\begin{equation}\label{eq:oga-update-specialization}
y_{n+1}
=
\Pi_\mathcal X\!\left(
y_n+\eta s_{c_n}
\right),
\qquad n\in[T],
\end{equation}
where $\eta>0$ and $\Pi_{\mathcal X}$ is the Euclidean projection onto $\mathcal X$. This is the delayed online gradient method of \cite{wan2024nonstationary}, applied to surrogate vectors. The resulting regret bound depends on the total delay, comparator path length, and comparator-arrival drift.

\begin{theorem}
\label{thm:oga-upper-linearizable-specialization}
Suppose that $\mathcal F$ is upper-linearizable and Assumptions~\ref{ass:bounded-linearization-clean} and~\ref{ass:diameter-clean} hold. Then, for every $u_{1:T}\in\mathcal X^T$ and $\eta>0$, $\mathtt{DOLIL}(\mathtt{OGA})$ guarantees
\begin{equation}\label{eq:oga-upper-linearizable-specialization-sharp}
\begin{aligned}
&\mathcal{DR}_{\alpha,\mathrm{Adv}}^{T,\mathtt{DOLIL}(\mathtt{OGA})}
(u_{1:T})
\le \beta\sup_{B\in\mathrm{Adv}}\mathbb E\Bigg[
\frac{D^2}{2\eta}
+\frac{D}{\eta}P_T(u_{1:T})
\\
&\hspace{18mm}+\eta G^2
\left(\frac{T}{2}+d_{\mathrm{tot}}\right)
+G C_T(u_{1:T};c_{1:T})
\Bigg],
\end{aligned}
\end{equation}
where the expectation is over the learner and feedback-oracle randomness.
\end{theorem}

The comparator-arrival drift in Theorem~\ref{thm:oga-upper-linearizable-specialization} vanishes when feedback is processed in the order in which it was generated.

\begin{assumption}
\label{ass:in-order-arrivals}
If $i<j$, then the feedback from round $i$ is processed no later than that from round $j$.
\end{assumption}

Theorem~\ref{thm:oga-upper-linearizable-specialization} yields static and dynamic regret guarantees for the upper-linearizable classes in Table~\ref{tab:positioning-unified}. In particular, $\mathtt{DOLIL}(\mathtt{OGA})$ achieves static regret $O\!\left(\sqrt{T+d_{\mathrm{tot}}}\right)$ and path-length-dependent dynamic regret, with a sharper guarantee under in-order arrivals. The optimized stepsize uses a total-delay budget for static regret and both total-delay and path-length budgets for dynamic regret. For the two previously studied DR-submodular settings, we recover the static dependence of \cite{zhang2024boosting} and additionally establish dynamic guarantees. To the best of our knowledge, the delayed static and dynamic guarantees for the remaining classes are new. Appendix~\ref{sec:proof_coro} states and proves the corresponding corollaries.

The theorem uses the exact surrogate $s_t=g(f_t,z_t)$. For FC~1 and FC~3--6, the surrogate is an integral of gradients and can instead be estimated using one gradient query. The following corollary extends the OGA guarantee to conditionally unbiased surrogate estimates; its proof is given in Appendix~\ref{sec:proof-stochastic-surrogates}.

\begin{corollary}[Stochastic surrogates]
\label{cor:stochastic-surrogates}
Suppose that $\mathcal F$ is upper-linearizable, that Assumption~\ref{ass:diameter-clean} holds, and that the rewards and delays are fixed before the learner's randomness is drawn. Suppose that $\mathtt{DOLIL}(\mathtt{OGA})$ processes estimates $\widehat s_t$ in place of $s_t$, where
\begin{equation}
\label{eq:stochastic-surrogate}
\mathbb E\bigl[\widehat s_t\mid\mathcal H_t\bigr]=g(f_t,z_t),
\qquad
\|\widehat s_t\|_2\le\widehat G
\quad\text{almost surely},
\end{equation}
and $\mathcal H_t$ is the history before the randomness of $\widehat s_t$ is drawn, including all earlier estimates, whether processed or still pending. Then, for every $u_{1:T}\in\mathcal X^T$ and $\eta>0$,
\begin{equation}
\label{eq:stochastic-surrogate-bound}
\begin{aligned}
&\mathcal{DR}_{\alpha,\mathrm{Adv}}^{T,\mathtt{DOLIL}(\mathtt{OGA})}(u_{1:T})
\le
\beta\sup_{B\in\mathrm{Adv}}\mathbb E\Bigl[
\frac{D^2}{2\eta}
+\frac{D}{\eta}P_T(u_{1:T})
\\
&\hspace{14mm}
+\eta\widehat G^2\Bigl(\frac{T}{2}+d_{\mathrm{tot}}\Bigr)
+\widehat G\,C_T(u_{1:T};c_{1:T})
\Bigr].
\end{aligned}
\end{equation}
\end{corollary}
For the classes in Table~\ref{tab:function-class-catalogue}, the required projected surrogate can be obtained or estimated using one first-order query per round. For FC~2, this query gives the exact projected surrogate; for FC~1 and FC~3--6, it gives a conditionally unbiased estimate. If the rewards are $M$-Lipschitz on $\mathcal K$, these estimates have norm at most $M$. The constructions are given in Appendix~\ref{app:single-query-surrogates}.

\section{Delayed Semi-Bandit Feedback}
\label{sec:semi-bandit}

The $\mathtt{DOLIL}$ meta-algorithm of Section~\ref{sec:main_result} uses delayed first-order full-information feedback: the queries needed to construct its surrogate may be at points other than the played action. We use a delayed version of the Stochastic Full-information To Trivial-query ($\mathtt{SFTT}$) meta-algorithm to obtain a semi-bandit algorithm, which queries only at its played actions.

Let $\mathcal B$ be a delayed $K$-query first-order full-information algorithm, where $K$ is independent of $T$. The wrapper divides the physical rounds into blocks, each representing one effective round of $\mathcal B$. Fix an integer block length $L>K$, and set $T':=L\lceil T/L\rceil$ and $Q:=T'/L$. If $T'>T$, append virtual rounds $T<t\le T'$ with $f_t\equiv0$ and $d_t=0$, and extend each comparator by $u_t:=u_T$. These rounds do not change the regret, path length, or total delay, and queries in them return zero feedback. We write $T$ for the padded horizon and partition $[T]$ into
\begin{equation}\label{eq:sftt-blocks}
B_q:=\{(q-1)L+1,\ldots,qL\},
\qquad q\in[Q].
\end{equation}

At the start of block $q$, $\mathcal B$ selects an action $w_q\in\mathcal K$ and query points $p_q^{(1)},\ldots,p_q^{(K)}\in\mathcal K$ before observing the block feedback. The wrapper samples a uniformly random permutation $(\tau_{q,1},\ldots,\tau_{q,L})$ of $B_q$, plays $p_q^{(i)}$ at $\tau_{q,i}$ for each $i\in[K]$, and plays $w_q$ in the remaining rounds. Once all $K$ query responses have arrived, they form the feedback packet for effective round $q$. The wrapper passes completed packets to $\mathcal B$ at the end of each block, resolving ties in increasing order of the original block indices, as in Definition~\ref{def}.

The block lengths chosen in the appendices satisfy $T'\le T+L=O(T)$ for the original horizon $T$, so padding does not change the stated rate orders.

\begin{algorithm}
\caption{Delayed Stochastic Full-information To Trivial-query ($\mathtt{SFTT}$)}
\label{alg:delayed-sftt-generic}
\begin{algorithmic}[1]
\Require Block length $L>K$ and delayed \(K\)-query {first-order full-information} base algorithm \(\mathcal B\)
\State Set $Q\gets {\lceil T/L\rceil}$, {pad the horizon to $QL$ rounds,} and initialize $\mathcal B$
\For{$q=1,\ldots,Q$}
    \State Obtain $w_q$ and $p_q^{(1)},\ldots,p_q^{(K)}$ from $\mathcal B$
    \State Sample a uniformly random permutation $(\tau_{q,1},\ldots,\tau_{q,L})$ of $B_q$
    \For{$t=(q-1)L+1,\ldots,qL$}
        \If{\(t=\tau_{q,i}\) for some \(i\in[K]\)}
            \State Play \(x_t:=p_q^{(i)}\)
        \Else
            \State Play \(x_t:=w_q\)
        \EndIf
        \State Store all delayed query feedback received at round $t$
    \EndFor
    \State Pass the feedback packets completed during block $q$ to $\mathcal B$ {in increasing order of block index}
\EndFor
\end{algorithmic}
\end{algorithm}

For each block $q\in[Q]$, define the averaged reward
\begin{equation}
\label{eq:block-average-function}
\bar f_q(x):=\frac{1}{L}\sum_{t\in B_q}f_t(x),
\qquad x\in\mathcal K,
\end{equation}
and, for $v_{1:Q}\in\mathcal K^Q$, its block-constant lift $\widetilde v_t:=v_q$ for $t\in B_q$. Let $\mathrm{Adv}^{\mathrm{blk}}_L$ denote the induced $Q$-round adversary class formed by $\bar f_{1:Q}$ and the corresponding delayed feedback process. {The following theorem, proved in Appendix~\ref{proof_1}, compares the regret of $\mathtt{SFTT}(\mathcal B)$ with the block-level regret of $\mathcal B$.}

\begin{theorem}[Delayed $\mathtt{SFTT}$ transfer]
\label{thm:delayed-sftt-transfer}
Suppose that Assumption~\ref{ass:diameter-clean} holds and every $f_t$ is $M$-Lipschitz on $\mathcal K$. {Suppose also that the rewards $f_{1:T}$ and the delays are fixed before $\mathtt{SFTT}$ draws its random permutations.} Then, for every $v_{1:Q}\in\mathcal K^Q$,
\begin{equation}
\label{eq:delayed-sftt-transfer}
\mathcal{DR}_{\alpha,\mathrm{Adv}}^{T,\mathtt{SFTT}(\mathcal B)}
(\widetilde v_{1:T})
\le
MDKQ
+
L\,
\mathcal{DR}_{\alpha,\mathrm{Adv}^{\mathrm{blk}}_L}^{Q,\mathcal B}
(v_{1:Q}).
\end{equation}
\end{theorem}

Here, \(MDKQ\) accounts for playing the \(K\) query points instead of \(w_q\) in each block, while the second term is the delayed regret of \(\mathcal B\) on the induced \(Q\)-round problem. {As in \cite{pedramfar2026linearizable}, bounding the second term by a guarantee of \(\mathcal B\) requires the averaged rewards \(\bar f_q\) to satisfy its assumptions and the block feedback to be valid stochastic feedback for \(\bar f_q\). Averaging \eqref{eq:upper-linearizable-clean} preserves the upper-linearization inequality with the averaged surrogate, with bounded and conditionally unbiased block-surrogate feedback.}

\begin{definition}[Direct and non-direct cases]
\label{def:direct-nondirect-cases}
An upper-linearizable class with parameters \((\alpha,\beta,h,g)\) is \emph{direct} if \(h=\operatorname{Id}_{\mathcal K}\) and \(g(f,x)\) can be constructed from first-order feedback at \(x\). {Otherwise}, it is \emph{non-direct}.
\end{definition}

In the direct case, \(\mathtt{DOLIL}\) obtains the required surrogate from feedback at the played point \(x_t=z_t\), so its delayed first-order guarantees apply under semi-bandit feedback. In the non-direct case, we use
\[
\mathtt{SFTT}\bigl(\mathtt{DOLIL}(\mathcal A)\bigr),
\]
which simulates one effective round of \(\mathtt{DOLIL}(\mathcal A)\) per block and randomly embeds its at most \(K\) first-order queries among the \(L\) physical rounds. Combining Theorem~\ref{thm:delayed-sftt-transfer} with the delayed \(\mathtt{DOLIL}\) guarantee yields the non-direct semi-bandit transfer. The transfer, induced block-delay construction, and formal regret corollaries are given in Appendix~\ref{sec:proofs-delayed-semibandit-corollaries1}; {Table~\ref{tab:semi-bandit-positioning-unified} lists the resulting rates.}

\section{Delayed Bandit Feedback}
\label{sec:delayed-bandit}
\label{subsec:generic-delayed-stb}

We convert delayed semi-bandit algorithms into bandit algorithms using the Semi-bandit To Bandit wrapper \(\mathtt{STB}\). Following the smoothing-with-rescaling construction of \cite{pedramfar2026linearizable}, the base algorithm runs on \(\mathcal K\), while the played actions are perturbed and rescaled.

Let \(\mathcal L_0:=\operatorname{span}(\mathcal K-\mathcal K)\), \(k:=\dim(\mathcal L_0)\), and let \(\mathbb B_0\) and \(\mathbb S_0\) denote the unit ball and unit sphere in \(\mathcal L_0\), respectively. Assume \(k\ge1\), and fix \(c\in\operatorname{relint}(\mathcal K)\) and \(r>0\) such that \(c+r\mathbb B_0\subseteq\mathcal K\). For \(\rho\in(0,r)\), set \(a_\rho:=1-\rho/r\) and define
\begin{equation}
\label{eq:shrunk-domain-bandit}
S_\rho(x):=a_\rho x+\frac{\rho}{r}c,
\qquad x\in\mathbb R^d.
\end{equation}
By convexity, \(S_\rho(x)+\rho v\in\mathcal K\) for every \(x\in\mathcal K\) and \(v\in\mathbb B_0\). Moreover, \(\|S_\rho(x)-x\|_2\le\rho D/r\). For \(f:\mathcal K\to\mathbb R\), define
\begin{equation}
\label{eq:smoothed-function-bandit}
f^\rho(x)
:=
\mathbb E_{\xi\sim\operatorname{Unif}(\mathbb B_0)}
\bigl[f(S_\rho(x)+\rho\xi)\bigr],
\qquad x\in\mathcal K,
\end{equation}
and let \(\mathcal F^\rho:=\{f^\rho:f\in\mathcal F\}\). If \(f\) is \(M\)-Lipschitz on \(\mathcal K\), then \(f^\rho\) is \(a_\rho M\)-Lipschitz and \(|f^\rho(x)-f(x)|\le(1+D/r)M\rho\) for every \(x\in\mathcal K\).

The bandit analysis uses the following assumptions.

\begin{assumption}
\label{ass:bandit-bounded-lipschitz}
Every \(f_t\) is \(M\)-Lipschitz on \(\mathcal K\) and satisfies \(|f_t(x)|\le H\) for all \(x\in\mathcal K\).
\end{assumption}

\begin{assumption}
\label{ass:oblivious-delayed-bandit}
The reward sequence \(f_{1:T}\) and delay sequence \(d_{1:T}\) are fixed before the learner draws its random perturbations, query permutations, and auxiliary surrogate samples.
\end{assumption}

Let \(\mathcal B\) be a delayed semi-bandit algorithm over \(\mathcal K\). At round \(t\), \(\mathtt{STB}\) obtains \(z_t\in\mathcal K\) from \(\mathcal B\), samples \(v_t\sim\operatorname{Unif}(\mathbb S_0)\), and plays \(x_t=S_\rho(z_t)+\rho v_t\). When the reward arrives, it passes the following estimate to \(\mathcal B\):
\begin{equation}
\label{eq:stb-one-point-estimator}
\widehat g_t
:=
\frac{a_\rho k}{\rho}
f_t\bigl(S_\rho(z_t)+\rho v_t\bigr)v_t.
\end{equation}
The complete procedure is given in \STBAlgorithmRef.

Let \(\mathcal H_t\) denote the history before sampling \(v_t\). The ball-smoothing identity \cite{flaxman2005online} and the chain rule give
\begin{equation}
\label{eq:stb-estimator-properties}
\begin{aligned}
\mathbb E[\widehat g_t\mid\mathcal H_t]
&=
\nabla_{\mathcal L_0}f_t^\rho(z_t),
\\
\|\widehat g_t\|_2
&\le
\frac{a_\rho kH}{\rho}
\le
G_\rho:=\frac{kH}{\rho}.
\end{aligned}
\end{equation}
Let \(\mathrm{Adv}^\rho\) denote the induced delayed semi-bandit adversary class for the smoothed rewards \(f_{1:T}^\rho\). The following theorem transfers a semi-bandit guarantee on these rewards to a bandit guarantee; its proof is given in Appendix~\ref{sec:thm:delayed-stb-transfer}.

\begin{theorem}[Delayed \(\mathtt{STB}\) transfer]
\label{thm:delayed-stb-transfer}
Suppose that Assumptions~\ref{ass:diameter-clean}, \ref{ass:bandit-bounded-lipschitz}, and~\ref{ass:oblivious-delayed-bandit} hold. Then, for every delayed semi-bandit algorithm \(\mathcal B\) over \(\mathcal K\) and \(u_{1:T}\in\mathcal K^T\),
\begin{equation}
\label{eq:delayed-stb-transfer}
\mathcal{DR}_{\alpha,\mathrm{Adv}}^{T,\mathtt{STB}(\mathcal B)}
(u_{1:T})
\le
\mathcal{DR}_{\alpha,\mathrm{Adv}^\rho}^{T,\mathcal B}
(u_{1:T})
+
\left(3+\frac{D}{r}\right)M\rho T.
\end{equation}
\end{theorem}

The comparator remains in \(\mathcal K\), the domain of the base algorithm. The rescaling cost is included in the smoothing error.

We apply Theorem~\ref{thm:delayed-stb-transfer} to the DR-submodular classes FC~1--4. For rewards satisfying the cube assumptions of Section~\ref{sec:prelim}, smoothing with rescaling preserves nonnegativity, DR-submodularity, and, when present, monotonicity. The decision set remains \(\mathcal K\), so the domain conditions for FC~1 and FC~3 are also preserved. Thus, the upper-linearizations in Appendix~\ref{app:upper-linearizable-classes} apply to the smoothed rewards with the same \((\alpha,\beta,h)\). We restrict the bandit results to FC~1--4.

For the direct case, the \(\mathtt{STB}\) estimator provides stochastic feedback for the smoothed gradient surrogate, so we use \(\mathtt{DOLIL}(\mathtt{OGA})\) as the semi-bandit base algorithm. For the non-direct cases, we use \(\mathtt{SFTT}(\mathtt{DOLIL}(\mathtt{OGA}))\), where \(\mathtt{SFTT}\) implements the required first-order queries blockwise. These query points lie in \(\mathcal K\), making the perturbed actions feasible. The resulting static and dynamic guarantees are summarized in \BandZOTableRef\ and proved in Appendices~\ref{sec:direct-delayed-bandit-corollaries} and~\ref{sec:nondirect-delayed-bandit-corollaries}.

\section{Delayed Zeroth-Order Full-Information Feedback}
\label{sec:delayed-fotzo}

Unlike bandit feedback, delayed zeroth-order full-information feedback allows the learner to play one action while querying function values at separate feasible points. We use the First-Order To Zeroth-Order wrapper (\(\mathtt{FOTZO}\)) to convert a delayed single-query first-order full-information algorithm into a delayed zeroth-order algorithm. The base algorithm need not be \(\mathtt{DOLIL}\).

We use \(S_\rho\), \(a_\rho\), \(k\), and \(f^\rho\) from Section~\ref{sec:delayed-bandit}. The base algorithm runs on \(\mathcal K\), while its value queries are rescaled. Value evaluations are exact. In two-point mode, both queries evaluate the same reward \(f_t\), and their feedback is processed only after both values have arrived. For \(v_t\sim\operatorname{Unif}(\mathbb S_0)\), define
\begin{equation}
\label{eq:fotzo-estimators}
\begin{aligned}
\widehat g_t^{1\mathrm P}
&:=
\frac{a_\rho k}{\rho}
f_t\bigl(S_\rho(z_t)+\rho v_t\bigr)v_t,
\\
\widehat g_t^{2\mathrm P}
&:=
\frac{a_\rho k}{2\rho}
\bigl(
f_t(S_\rho(z_t)+\rho v_t)
-
f_t(S_\rho(z_t)-\rho v_t)
\bigr)v_t.
\end{aligned}
\end{equation}
Both query points \(S_\rho(z_t)\pm\rho v_t\) lie in \(\mathcal K\).

\begin{assumption}
\label{ass:oblivious-delayed-zeroth-order}
The reward sequence \(f_{1:T}\) and delay sequence \(d_{1:T}\) are fixed before the learner draws its perturbation directions and auxiliary surrogate samples.
\end{assumption}


Let \(\mathcal B\) be a delayed first-order full-information algorithm over \(\mathcal K\). At round \(t\), \(\mathcal B\) selects an action \(x_t\in\mathcal K\) and a first-order query point \(z_t\in\mathcal K\). The wrapper plays \(x_t\), replaces the query at \(z_t\) with one or two value queries, and passes the resulting estimate to \(\mathcal B\) when the corresponding feedback arrives. The complete procedure is given in \FOTZOAlgorithmRef.

Let $\mathcal H_t$ be the history before sampling $v_t$. Both estimators satisfy
\begin{equation}
\label{eq:fotzo-estimator-properties}
\mathbb E\!\left[
\widehat g_t^{\mathtt{mode}}
\mid\mathcal H_t
\right]
=
\nabla_{\mathcal L_0}f_t^\rho(z_t),
\qquad
\|\widehat g_t^{\mathtt{mode}}\|_2
\le
G_{\mathrm{zo}},
\end{equation}
where
\begin{equation}
\label{eq:fotzo-estimator-bound}
G_{\mathrm{zo}}
:=
\begin{cases}
\dfrac{kH}{\rho}, & \mathtt{mode}=1\mathrm P,\\[1.2ex]
kM, & \mathtt{mode}=2\mathrm P.
\end{cases}
\end{equation}
Unbiasedness follows from the ball-smoothing identity and the chain rule, as in \eqref{eq:stb-estimator-properties}; the two-point case also uses symmetry of $v_t$. The one-point bound requires $|f_t(x)|\le H$, while the two-point bound follows from $M$-Lipschitz continuity.

Let $\mathrm{Adv}^{\rho,\mathtt{mode}}$ denote the induced delayed stochastic first-order adversary class with rewards $f_{1:T}^\rho$, the original delays, and feedback \eqref{eq:fotzo-estimators}. The following theorem transfers a first-order guarantee on the smoothed rewards to a zeroth-order guarantee; its proof is given in Appendix~\ref{sec:proof-delayed-fotzo-transfer}.

\begin{theorem}[Delayed $\mathtt{FOTZO}$ transfer]
\label{thm:generic-delayed-fotzo-transfer}
Suppose that Assumptions~\ref{ass:diameter-clean} and~\ref{ass:oblivious-delayed-zeroth-order} hold, that every $f_t$ is $M$-Lipschitz on $\mathcal K$, and, in one-point mode, that $|f_t(x)|\le H$ for all $x\in\mathcal K$. Then, for every delayed first-order full-information algorithm $\mathcal B$ over $\mathcal K$, every $\mathtt{mode}\in\{1\mathrm P,2\mathrm P\}$, and every $u_{1:T}\in\mathcal K^T$,
\begin{align}
\label{eq:generic-delayed-fotzo-transfer}
\mathcal{DR}_{\alpha,\mathrm{Adv}}^{
T,\mathtt{FOTZO}_{\mathtt{mode}}(\mathcal B)}
(u_{1:T})
&\le
\mathcal{DR}_{\alpha,\mathrm{Adv}^{\rho,\mathtt{mode}}}^{T,\mathcal B}
(u_{1:T})
\nonumber\\
&\quad+
(1+\alpha)\left(1+\frac{D}{r}\right)M\rho T.
\end{align}
\end{theorem}

For the direct class FC~2, we take $\mathcal B=\mathtt{DOLIL}(\mathtt{OGA})$. For FC~1, FC~3, and FC~4, the required surrogate is a boosted gradient of $f^\rho$; Appendix~\ref{app:zo-surrogate-repair} constructs its estimate using value queries at rescaled points of $\mathcal K$. The resulting static and dynamic guarantees are summarized in \BandZOTableRef\ and proved in Appendices~\ref{sec:fotzo-dolil-corollaries} and~\ref{app:zo-surrogate-repair}.

\begin{remark}[Parameter knowledge]
\label{rem:parameter-knowledge}
The untuned bounds of Theorems~\ref{thm:stronger-blackbox-reduction}, \ref{thm:oga-upper-linearizable-specialization}, \ref{thm:delayed-sftt-transfer}, \ref{thm:delayed-stb-transfer}, and~\ref{thm:generic-delayed-fotzo-transfer} hold for admissible fixed parameter choices. The optimized rates in Tables~\ref{tab:positioning-unified} and~\ref{tab:semi-bandit-positioning-unified}, and in \BandZOTableRef, tune the relevant parameters to a total-delay budget $\Delta_\star\ge d_{\mathrm{tot}}(B)$ for every $B\in\mathrm{Adv}$ and, for dynamic regret, a path-length budget $P_\star\ge P_T(u_{1:T})$. The general-order dynamic bandit and zeroth-order rates also use a maximum-delay budget $d_{\max,\star}\ge d_{\max}(B)$ for every $B\in\mathrm{Adv}$. Since $P_T(u_{1:T})\le D(T-1)$, we may cap $P_\star$ at $D(T-1)$. One algorithm tuned to these budgets satisfies the corresponding bound for every admissible delay and comparator sequence. The tables display rates in terms of the actual quantities; these apply up to constant factors when the budgets are within constant factors of them. Removing advance knowledge of the total delay may be possible through a delay-aware doubling scheme, while removing the path-length budget may require aggregation of delayed learners with different stepsizes; see \cite{pedramfar2024linearizable,wan2024nonstationary}. Extending these approaches to our setting is left for future work.
\end{remark}

\begin{remark}[Sublinear dynamic regret]
\label{rem:sublinear-dynamic}
Under in-order arrivals, the dynamic-regret bounds in Tables~\ref{tab:positioning-unified} and~\ref{tab:semi-bandit-positioning-unified}, and in \BandZOTableRef, are $o(T)$ when $P_T=o(T)$ and $d_{\mathrm{tot}}(1+P_T)=o(T^2)$. For general arrival orders, the additional condition $d_{\max}P_T=o(T)$ controls the comparator-arrival terms. The corresponding conditions on the budgets yield sublinear bounds for the tuned algorithms.
\end{remark}

\section{Conclusion}

We introduced a unified framework for delayed online maximization of upper-linearizable functions under first-order full-information, semi-bandit, bandit, and zeroth-order full-information feedback. Our $\mathtt{DOLIL}$ meta-algorithm reduces the delayed problem to immediate online linear optimization and accounts for stale and out-of-order feedback through two drift terms.

For first-order feedback, our results recover delayed online convex optimization and, to the best of our knowledge, provide the first delayed static and dynamic regret guarantees for four additional classes and for two previously studied DR-submodular settings; we match the known static rate and also establish dynamic guarantees. Using delayed $\mathtt{SFTT}$, $\mathtt{STB}$, and one- and two-point $\mathtt{FOTZO}$, we extend the framework to restricted feedback, including delayed bandit and zeroth-order guarantees for all four DR-submodular settings.

\bibliography{aaai2027}

\onecolumn
\appendix

\section{Related Work}\label{sec:related}

\paragraph{Delayed online convex optimization.}
Delayed-feedback online learning has been studied through both generic reductions and delay-aware algorithms. Early work established reduction-based approaches that transform an immediate-feedback learner into a delayed-feedback learner \cite{weinberger2002delayed,joulani2013online}. In particular, the BOLD reduction of \cite{joulani2013online} runs multiple copies of a base learner on subsequences with delay-free feedback. A complementary line develops single-instance methods that directly process delayed gradients, including delayed OGD and FTRL-style algorithms \cite{langford2009slow,quanrud2015online,mcmahan2014delay,joulani2016delay}, as well as optimistic, curvature-adaptive, and dynamic-regret variants \cite{flaspohler2021online,wan2022online,qiu2025exploiting,wan2024nonstationary}. Recently, \cite{esposito2026parameter} developed a parameter-free approach to dynamic regret that adapts to comparator variation and applies to delayed online convex optimization.
More recent work also gives a reduction from delayed to immediate feedback for first-order and bandit OCO \cite{ryabchenko2026}. 
These results provide an important baseline for our work. Indeed, minimizing convex losses \(\ell_t\) is recovered from our framework by maximizing \(f_t=-\ell_t\), with \(\alpha=\beta=1\), \(h=\mathrm{Id}\), and \(g(f_t,x)=-\nabla \ell_t(x)\).  

\paragraph{Delayed bandit and zeroth-order optimization.}
Delayed bandit and zeroth-order feedback have also received substantial attention. Delayed payoff-based learning has been studied in continuous games \cite{heliou2020gradient}, while delayed bandit optimization has been analyzed using delayed observations and gradient estimators \cite{bistritz2022no,wan2024improved}. In particular, Wan et al.~\cite{wan2024improved} use blocking to decouple part of the interaction between delay and bandit estimation, and Ryabchenko et al.~\cite{ryabchenko2026} obtain improved delayed bandit-convex-optimization guarantees through a delayed-to-immediate reduction. These works assume convex losses or concave rewards and do not address upper-linearizable objectives with a nontrivial action map. Our delayed \(\mathtt{SFTT}\), \(\mathtt{STB}\), and \(\mathtt{FOTZO}\) wrappers extend the reduction principle to semi-bandit, scalar-bandit, and zeroth-order full-information feedback for the structured non-concave classes considered here.

\paragraph{Online structured non-concave optimization and upper-linearizability.}
Online optimization of continuous DR-submodular and related structured non-concave objectives has been studied under first-order, semi-bandit, bandit, and zeroth-order feedback \cite{hassani2017gradient,bian2019guaranteed,mitra2021online,zhang2022online,wan2023bandit,zhang2024boosting}. To provide a common approach to such objectives, upper-linearizability enables a reduction from structured non-concave maximization to online linear optimization \cite{pedramfar2024linearizable}. The framework covers several DR-submodular regimes and has been extended to non-monotone DR-submodular functions over down-closed convex domains, weakly up-concave functions, and one-sided smooth objectives \cite{lu2026upper,pedramfar2026gamma}. For non-monotone $k$-submodular maximization, \cite{aggarwal2026geometryksubmodular} establishes an upper-linearization for the multilinear extensions of the objectives, leading to geometry-dependent approximation guarantees and online approximate-regret bounds. Delayed feedback has been considered for particular nonsubmodular or DR-submodular settings \cite{lin2022online,zhang2022online,zhang2024boosting,yang2025online}. However, these delayed-feedback results are tailored to specific function classes and feedback models, while the upper-linearizable reductions discussed above assume immediate feedback. Our work extends the reduction approach to delayed feedback, yielding static and dynamic guarantees that account for stale and out-of-order surrogate feedback.

\section{Upper-Linearizable Parameters of the Function Classes}
\label{app:upper-linearizable-classes}

This section records the upper-linearizability witnesses for the six subclasses considered in this work. In each case, we specify $(\alpha,\beta,h,g)$ such that, for all $\mathbf{x},\mathbf{y}$ in {the stated decision set},
\begin{equation}\label{eq:app-upper-linearizability}
\alpha f(\mathbf y)-f(h(\mathbf x))
\le
\beta\left\langle g(f,\mathbf x),\mathbf y-\mathbf x\right\rangle.
\end{equation}
{For the first four subclasses, the decision set is $\mathcal K\subseteq[0,1]^d$, and $f$ denotes the extension to $[0,1]^d$ described in Section~\ref{sec:prelim}. For the last two subclasses, the displayed certificates are stated on $\mathcal K^{\max}\subseteq\mathcal K$. The gradient formulas below give representatives of $g$ in $\mathbb R^d$. By \eqref{eq:projected-surrogate}, their projections onto $\mathcal L_0$ satisfy the same certificates, and the algorithms use these projections.}

\subsection{Monotone DR-submodular functions over a convex set containing the origin}
Let $\mathcal K\subseteq[0,1]^d$ be convex with $\mathbf 0\in\mathcal K$, and let $f$ {satisfy the cube assumptions of Section~\ref{sec:prelim}, including monotonicity}. Define
\[
F_f^{\mathrm{M0}}(\mathbf x)
:=
\int_0^1
\frac{e^{z-1}}{(1-e^{-1})z}
\bigl(f(z\mathbf x)-f(\mathbf 0)\bigr)\,dz.
\]
Then, by \cite{pedramfar2024linearizable}, the class is upper-linearizable with
\[
\alpha=1-e^{-1},
\qquad
\beta=1-e^{-1},
\qquad
h(\mathbf x)=\mathbf x,
\qquad
g(f,\mathbf x)=\nabla F_f^{\mathrm{M0}}(\mathbf x).
\]
Equivalently,
\[
(1-e^{-1})f(\mathbf y)-f(\mathbf x)
\le
(1-e^{-1})
\left\langle
\nabla F_f^{\mathrm{M0}}(\mathbf x),
\mathbf y-\mathbf x
\right\rangle.
\]
{This is a non-direct case: although $h(\mathbf x)=\mathbf x$, the surrogate is generally constructed using first-order queries at points on the segment from $\mathbf 0$ to $\mathbf x$.}

\subsection{Monotone DR-submodular functions over a general convex set}
Let $\mathcal K\subseteq[0,1]^d$ be convex, without requiring $\mathbf 0\in\mathcal K$, and let $f$ {satisfy the cube assumptions of Section~\ref{sec:prelim}, including monotonicity}. The standard DR-submodular inequality gives
\[
\frac{1}{2}f(\mathbf y)-f(\mathbf x)
\le
\frac{1}{2}
\left\langle
\nabla f(\mathbf x),\mathbf y-\mathbf x
\right\rangle.
\]
Hence this class is upper-linearizable with
\[
\alpha=\frac{1}{2},
\qquad
\beta=\frac{1}{2},
\qquad
h(\mathbf x)=\mathbf x,
\qquad
g(f,\mathbf x)=\nabla f(\mathbf x);
\]
see \cite{pedramfar2024linearizable}. {This is a direct case because the required gradient is evaluated at the played action.}

\subsection{Non-monotone DR-submodular functions over a general convex set}
Let $\mathcal K\subseteq[0,1]^d$ be {nonempty, compact, and} convex and let
\[
\underline{\mathbf x}
\in
\arg\min_{\mathbf u\in\mathcal K}\|\mathbf u\|_\infty.
\]
For $f$ {satisfying the cube assumptions of Section~\ref{sec:prelim}}, define
\[
F_f^{\mathrm{NM}}(\mathbf x)
:=
\int_0^1
\frac{2}{3z(1-z/2)^3}
\left[
f\!\left(
\frac{z}{2}(\mathbf x-\underline{\mathbf x})
+\underline{\mathbf x}
\right)
-f(\underline{\mathbf x})
\right]dz.
\]
Then \cite{pedramfar2024linearizable} shows that
\[
\frac{1-\|\underline{\mathbf x}\|_\infty}{4}f(\mathbf y)
-
f\!\left(\frac{\mathbf x+\underline{\mathbf x}}{2}\right)
\le
\frac{3}{8}
\left\langle
\nabla F_f^{\mathrm{NM}}(\mathbf x),
\mathbf y-\mathbf x
\right\rangle.
\]
Thus,
\[
\alpha=
\frac{1-\min_{\mathbf u\in\mathcal K}\|\mathbf u\|_\infty}{4},
\qquad
\beta=\frac{3}{8},
\qquad
h(\mathbf x)=\frac{\mathbf x+\underline{\mathbf x}}{2},
\qquad
g(f,\mathbf x)=\nabla F_f^{\mathrm{NM}}(\mathbf x).
\]
{The coefficient is positive when $\|\underline{\mathbf x}\|_\infty<1$, as required by Definition~\ref{def:upper-linearizable-clean}. The surrogate construction generally requires first-order feedback at points other than the played action, so this is a non-direct case.}

\subsection{Non-monotone DR-submodular functions over a downward-closed convex set}
Let $\mathcal K\subseteq[0,1]^d$ be down-closed, convex, and contain $\mathbf 0$. For $f$ {satisfying the cube assumptions of Section~\ref{sec:prelim}}, define
\[
h(\mathbf x):=\mathbf 1-e^{-\mathbf x},
\]
where the exponential is coordinatewise, and
\[
F_f^{\mathrm{DC}}(\mathbf x)
:=
\int_0^1
\frac{e^{z-1}}{(1-e^{-1})z}
\left[
f(\mathbf 1-e^{-z\mathbf x})-f(\mathbf 0)
\right]dz.
\]
By \cite{lu2026upper},
\[
\frac{1}{e}f(\mathbf y)-f(h(\mathbf x))
\le
(1-e^{-1})
\left\langle
\nabla F_f^{\mathrm{DC}}(\mathbf x),
\mathbf y-\mathbf x
\right\rangle.
\]
Therefore,
\[
\alpha=\frac{1}{e},
\qquad
\beta=1-e^{-1},
\qquad
h(\mathbf x)=\mathbf 1-e^{-\mathbf x},
\qquad
g(f,\mathbf x)=\nabla F_f^{\mathrm{DC}}(\mathbf x).
\]
{This is a non-direct case. Since $0\le\mathbf 1-e^{-z\mathbf x}\le\mathbf x$ coordinatewise for $z\in[0,1]$, down-closedness ensures that the points used in the surrogate construction and the played action belong to $\mathcal K$.}

\subsection{$\gamma$-weakly $\theta$-up-concave functions}
Let $\mathcal K\subseteq[0,1]^d$ be {closed,} convex and contain the origin {and at least one other point}. {Let $f$ be a nonnegative, monotone, differentiable $\gamma$-weakly $\theta$-up-concave function satisfying the conditions of \cite{pedramfar2026gamma}.} Following \cite{pedramfar2026gamma}, let
\[
\mathcal K^{\max}
:=
{\overline{\operatorname{conv}}}\!\left\{
\mathbf v\in\mathcal K:
\nexists\,\mathbf u\in\mathcal K
\text{ such that }{\mathbf u\ge\mathbf v,\ \mathbf u\ne\mathbf v}
\right\},
\]
and define
\[
R_\theta(\mathcal K)
:=
\max_{\mathbf u,\mathbf v\in\mathcal K}
\theta(\mathbf u\vee\mathbf v),
\qquad
\operatorname{geom}_\theta(\mathcal K)
:=
\frac{1}{R_\theta(\mathcal K)}
\inf_{\mathbf x\in\mathcal K^{\max}}
\int_0^1\theta(r\mathbf x)\,dr.
\]
{Here, $\mathbf u\vee\mathbf v$ denotes the coordinatewise maximum, and we consider the case $R_\theta(\mathcal K)>0$ and $\operatorname{geom}_\theta(\mathcal K)>0$.} The result is applied on $\mathcal K^{\max}$. Define
\[
\ell_\theta(r,\mathbf x)
:=
-\frac{\gamma}{R_\theta(\mathcal K)}
\int_r^1\theta(s\mathbf x)\,ds
\]
and
\[
g(f,\mathbf x)
:=
\int_0^1
e^{\ell_\theta(r,\mathbf x)}
\nabla f(r\mathbf x)\,dr.
\]
Then, for every $\mathbf x,\mathbf y\in\mathcal K^{\max}$,
\[
\left(
1-\exp\bigl(-\gamma\operatorname{geom}_\theta(\mathcal K)\bigr)
\right)f(\mathbf y)
-f(\mathbf x)
\le
\left\langle
g(f,\mathbf x),\mathbf y-\mathbf x
\right\rangle.
\]
Hence,
\[
\alpha=
1-\exp\bigl(-\gamma\operatorname{geom}_\theta(\mathcal K)\bigr),
\qquad
\beta=1,
\qquad
h(\mathbf x)=\mathbf x,
\]
with $g$ defined above; see \cite{pedramfar2026gamma}. {This is a non-direct case: the surrogate generally uses gradients at $r\mathbf x$ for $r\in[0,1]$, rather than only at the played action $\mathbf x$. These query points belong to $\mathcal K$ by convexity and because $\mathbf 0\in\mathcal K$, but they need not belong to $\mathcal K^{\max}$.}

\subsection{$\sigma$-one-sided smooth functions over a matroid constraint}
Let $\mathcal K$ be a matroid independence polytope and let $\mathcal K^{\max}$ denote its basis polytope. A {nonnegative, differentiable,} monotone $\sigma$-one-sided smooth function belongs to the $\gamma$-weakly $\theta$-up-concave class with
\[
\gamma=1,
\qquad
\theta(\mathbf x)=\|\mathbf x\|_1^{2\sigma}.
\]
Consequently, applying the preceding construction on $\mathcal K^{\max}$ gives
\[
\alpha=
1-\exp\!\left(
-\frac{1}{2^{2\sigma}(2\sigma+1)}
\right),
\qquad
\beta=1,
\qquad
h(\mathbf x)=\mathbf x,
\]
and
\[
g(f,\mathbf x)
=
\int_0^1
\exp\!\left(
-\frac{1}{R_\theta(\mathcal K)}
\int_r^1\|s\mathbf x\|_1^{2\sigma}\,ds
\right)
\nabla f(r\mathbf x)\,dr.
\]
The inclusion of $\sigma$-OSS functions in this weakly up-concave class and the displayed approximation factor are established in \cite{pedramfar2026gamma}. {As in the preceding case, the surrogate generally requires queries at points $r\mathbf x\in\mathcal K$ that need not belong to $\mathcal K^{\max}$, so this is a non-direct case.}

\section{Auxiliary Lemmas}
\label{sec:basic}

The first lemma relates the virtual delay lags to the total delay.

\begin{lemma}
\label{lem:lag-sum}
The virtual delay lags defined in Definition~\ref{def1} satisfy
\begin{equation}
\label{eq:lag-sum}
\sum_{n=1}^T \lambda_n
=
\sum_{t=1}^T d_t
=
d_{\mathrm{tot}}.
\end{equation}
\end{lemma}

\begin{proof}
Since $c_1,\ldots,c_T$ is a permutation of $[T]$, we have
\[
\sum_{n=1}^T m(c_n)
=
\sum_{t=1}^T m(t).
\]
Using the definition
\[
m(t)=1+\sum_{i=1}^{t-1}|F_i|,
\]
we obtain
\begin{align}
\sum_{n=1}^T \lambda_n
&=
\sum_{n=1}^T \bigl(n-m(c_n)\bigr)
\nonumber\\
&=
\sum_{n=1}^T n
-
\sum_{t=1}^T m(t)
\nonumber\\
&=
\frac{T(T+1)}{2}
-
\sum_{t=1}^T
\left(
1+\sum_{i=1}^{t-1}|F_i|
\right)
\nonumber\\
&=
\frac{T(T+1)}{2}
-
T
-
\sum_{t=1}^T\sum_{i=1}^{t-1}|F_i|.
\label{eq:lag-sum-proof-1}
\end{align}
Interchanging the order of summation gives
\[
\sum_{t=1}^T\sum_{i=1}^{t-1}|F_i|
=
\sum_{i=1}^{T-1}(T-i)|F_i|.
\]
Hence, from \eqref{eq:lag-sum-proof-1},
\begin{align}
\sum_{n=1}^T \lambda_n
&=
\frac{T(T-1)}{2}
-
\sum_{i=1}^{T-1}(T-i)|F_i|
\nonumber\\
&=
\frac{T(T-1)}{2}
-
\sum_{i=1}^{T}(T-i)|F_i|.
\label{eq:lag-sum-proof-2}
\end{align}
Since $F_1,\ldots,F_T$ form a partition of $[T]$, we have
\[
\sum_{i=1}^T |F_i|=T.
\]
Therefore,
\begin{align}
\sum_{n=1}^T \lambda_n
&=
\frac{T(T-1)}{2}
-
T\sum_{i=1}^T |F_i|
+
\sum_{i=1}^T i|F_i|
\nonumber\\
&=
\sum_{i=1}^T i|F_i|
-
\frac{T(T+1)}{2}.
\label{eq:lag-sum-proof-3}
\end{align}
By the definition
\[
F_i=\{t\in[T]:t+d_t=i\},
\]
we have
\[
\sum_{i=1}^T i|F_i|
=
\sum_{i=1}^T\sum_{t\in F_i}i
=
\sum_{t=1}^T(t+d_t).
\]
Substituting this identity into \eqref{eq:lag-sum-proof-3} yields
\begin{align*}
\sum_{n=1}^T \lambda_n
&=
\sum_{t=1}^T(t+d_t)
-
\frac{T(T+1)}{2}\\
&=
\sum_{t=1}^T d_t,
\end{align*}
where we used
\[
\sum_{t=1}^T t=\frac{T(T+1)}{2}.
\]
Finally, by the definition of the total delay,
\[
\sum_{n=1}^T\lambda_n
=
\sum_{t=1}^T d_t
=
d_{\mathrm{tot}}.
\]
\end{proof}

The next lemma bounds the comparator-arrival drift by the number of out-of-order positions and by the maximum delay times the path length. It is Lemma~3.5 of \cite{wan2024nonstationary}, adapted to our convention in which \(d_t=0\) denotes immediate feedback. We include the proof because the convention changes the constant.

\begin{lemma}
\label{lem:comparator-arrival-drift-dmax}
Suppose that Assumption~\ref{ass:diameter-clean} holds, and let \({N_{\mathrm{out}}:=|\{n\in[T]:c_n\ne n\}|}\). Then, for every comparator sequence \(u_{1:T}\in\mathcal K^T\),
\begin{equation}
\label{eq:comparator-arrival-drift-dmax}
C_T(u_{1:T};c_{1:T})
\le
{\min\bigl\{D\,N_{\mathrm{out}},\,2d_{\max}P_T(u_{1:T})\bigr\}}.
\end{equation}
In particular, \(C_T(u_{1:T};c_{1:T})=0\) under Assumption~\ref{ass:in-order-arrivals}.
\end{lemma}

\begin{proof}
The claim is immediate when \(T=1\), so suppose that \(T\ge2\). For each \(i\in[T-1]\), define
\[
\delta_i:=\|u_{i+1}-u_i\|_2.
\]
Then
\[
P_T(u_{1:T})
=
\sum_{i=1}^{T-1}\delta_i.
\]

We first show that
\begin{equation}
\label{eq:arrival-index-distance}
|n-c_n|
\le
d_{\max},
\qquad
\forall n\in[T].
\end{equation}
For each \(t\in[T]\), let
\[
a_t:=t+d_t
\]
denote the arrival round of the feedback from round \(t\). Recall that \(c_n\) is the original round index of the \(n\)-th feedback vector processed in arrival order, with ties resolved by increasing original indices.

Suppose first that \(c_n>n\). Among the original indices \(1,\ldots,c_n-1\), at least \(c_n-n\) feedback vectors are not processed before the feedback from round \(c_n\). Let \(j<c_n\) be any such index. By the feedback-processing order and its tie-breaking rule,
\[
a_j\ge a_{c_n}.
\]
Therefore,
\[
j+d_j
\ge
c_n+d_{c_n}
\ge
c_n,
\]
and hence
\[
d_j\ge c_n-j.
\]
Since \(d_j\le d_{\max}\), we have
\[
j\ge c_n-d_{\max}.
\]
Thus, all such indices belong to
\[
\{c_n-d_{\max},\ldots,c_n-1\},
\]
which contains at most \(d_{\max}\) elements. Consequently,
\[
c_n-n\le d_{\max}.
\]

Suppose now that \(n>c_n\). Before the feedback from round \(c_n\) is processed, at least \(n-c_n\) feedback vectors with original indices larger than \(c_n\) have already been processed. Let \(j>c_n\) be any such index. By the feedback-processing order and its tie-breaking rule,
\[
a_j\le a_{c_n}.
\]
Therefore,
\[
j+d_j
\le
c_n+d_{c_n}.
\]
Using \(d_j\ge0\) and \(d_{c_n}\le d_{\max}\), we obtain
\[
j
\le
j+d_j
\le
c_n+d_{c_n}
\le
c_n+d_{\max}.
\]
Thus, all such indices belong to
\[
\{c_n+1,\ldots,c_n+d_{\max}\},
\]
which contains at most \(d_{\max}\) elements. Consequently,
\[
n-c_n\le d_{\max}.
\]
Combining the two cases proves \eqref{eq:arrival-index-distance}.

For each \(n\in[T]\), define
\[
I_n
:=
\left\{
i\in[T-1]:
\min\{n,c_n\}
\le
i
\le
\max\{n,c_n\}-1
\right\}.
\]
By the triangle inequality,
\begin{equation}
\label{eq:comparator-drift-path-bound}
\|u_n-u_{c_n}\|_2
\le
\sum_{i\in I_n}\delta_i.
\end{equation}
{We first prove the bound \(D\,N_{\mathrm{out}}\). If \(c_n=n\), then \(\|u_n-u_{c_n}\|_2=0\). Otherwise, Assumption~\ref{ass:diameter-clean} gives \(\|u_n-u_{c_n}\|_2\le D\). Summing over \(n\in[T]\) gives
\begin{equation}
\label{eq:ct-nout}
C_T(u_{1:T};c_{1:T})
\le
D\,N_{\mathrm{out}}.
\end{equation}
We next prove the bound \(2d_{\max}P_T(u_{1:T})\). Summing \eqref{eq:comparator-drift-path-bound} over \(n\in[T]\) gives
\begin{equation}
\label{eq:ct-cauchy}
C_T(u_{1:T};c_{1:T})
\le
\sum_{n=1}^T
\sum_{i\in I_n}\delta_i.
\end{equation}
}
It remains to bound the double sum. Fix \(i\in[T-1]\). The condition \(i\in I_n\) means that the pair \((n,c_n)\) crosses the edge between \(i\) and \(i+1\). Hence, either
\[
n\le i<c_n
\]
or
\[
c_n\le i<n.
\]

In the first case, \eqref{eq:arrival-index-distance} gives
\[
i-n
<
c_n-n
\le
d_{\max}.
\]
Thus,
\[
i-d_{\max}+1\le n\le i,
\]
so there are at most \(d_{\max}\) possible values of \(n\).

In the second case,
\[
n-i
\le
n-c_n
\le
d_{\max}.
\]
Thus,
\[
i+1\le n\le i+d_{\max},
\]
which again gives at most \(d_{\max}\) possible values of \(n\).

Therefore, each \(\delta_i\) appears in at most \(2d_{\max}\) sets \(I_n\). Consequently,
\begin{equation}
\sum_{n=1}^T
\sum_{i\in I_n}\delta_i
\le
2d_{\max}
\sum_{i=1}^{T-1}\delta_i
=
2d_{\max}P_T(u_{1:T}).
\end{equation}
{Substituting this bound into \eqref{eq:ct-cauchy} gives \(C_T(u_{1:T};c_{1:T})\le2d_{\max}P_T(u_{1:T})\). Together with \eqref{eq:ct-nout}, this proves \eqref{eq:comparator-arrival-drift-dmax}. Under Assumption~\ref{ass:in-order-arrivals}, \(c_n=n\) for every \(n\), so \(N_{\mathrm{out}}=0\).}
\end{proof}

{
Every analysis below in which projected $\mathtt{OGA}$ processes delayed vectors in arrival order uses the same calculation. We state it once for arbitrary bounded vectors, which may be exact surrogates or stochastic estimates, and for every realization of the randomness.

\begin{lemma}[Delayed projected $\mathtt{OGA}$]
\label{lem:delayed-oga}
Let $\mathcal X\subseteq\mathbb R^d$ be nonempty, closed, and convex with $\|x-y\|_2\le D$ for all $x,y\in\mathcal X$, and let $G>0$ and $\eta>0$. Consider $N$ rounds with delays $d_1,\ldots,d_N$ satisfying $d_i\in\{0,\ldots,N-i\}$, and let $m(\cdot)$, $c_{1:N}$, and $\lambda_{1:N}$ be defined from these delays as in Section~2 and Definitions~\ref{def} and~\ref{def1}. Let $q_1,\ldots,q_N\in\mathbb R^d$ satisfy $\|q_i\|_2\le G$ for every $i\in[N]$, let $y_1\in\mathcal X$, and define
\begin{equation}
\label{eq:doga-update}
y_{n+1}
:=
\Pi_{\mathcal X}\bigl(y_n+\eta q_{c_n}\bigr),
\qquad
n\in[N],
\qquad
z_i:=y_{m(i)},
\qquad
i\in[N].
\end{equation}
Then, for every $u_{1:N}\in\mathcal X^N$, the following hold.
\begin{enumerate}
\item[(a)] $\displaystyle\sum_{n=1}^N\langle q_{c_n},u_n-y_n\rangle\le\frac{D^2}{2\eta}+\frac{D}{\eta}P_N(u_{1:N})+\frac{\eta G^2N}{2}$.
\item[(b)] $\|y_n-y_{n-\lambda_n}\|_2\le\eta G\lambda_n$ for every $n\in[N]$, and hence $\sum_{n=1}^N\|y_n-y_{n-\lambda_n}\|_2\le\eta G\sum_{i=1}^Nd_i$.
\item[(c)] $\displaystyle\sum_{i=1}^N\langle q_i,u_i-z_i\rangle\le\frac{D^2}{2\eta}+\frac{D}{\eta}P_N(u_{1:N})+\eta G^2\Bigl(\frac{N}{2}+\sum_{i=1}^Nd_i\Bigr)+G\,C_N(u_{1:N};c_{1:N})$, where $C_N(u_{1:N};c_{1:N}):=\sum_{n=1}^N\|u_n-u_{c_n}\|_2$.
\end{enumerate}
\end{lemma}

\begin{proof}
\emph{Proof of (a).} Fix $n\in[N]$. Since $u_n\in\mathcal X$ and Euclidean projection onto $\mathcal X$ is nonexpansive, \eqref{eq:doga-update} gives
\[
\|y_{n+1}-u_n\|_2^2
=
\|\Pi_{\mathcal X}(y_n+\eta q_{c_n})-\Pi_{\mathcal X}(u_n)\|_2^2
\le
\|y_n+\eta q_{c_n}-u_n\|_2^2.
\]
Expanding the square on the right-hand side gives
\[
\|y_{n+1}-u_n\|_2^2
\le
\|y_n-u_n\|_2^2
+
2\eta\langle q_{c_n},y_n-u_n\rangle
+
\eta^2\|q_{c_n}\|_2^2.
\]
Rearranging and using $\|q_{c_n}\|_2\le G$, we obtain
\begin{equation}
\label{eq:doga-one-step}
\langle q_{c_n},u_n-y_n\rangle
\le
\frac{\|y_n-u_n\|_2^2-\|y_{n+1}-u_n\|_2^2}{2\eta}
+
\frac{\eta G^2}{2}.
\end{equation}
Summing \eqref{eq:doga-one-step} over $n\in[N]$ and regrouping the squared distances gives
\begin{equation}
\label{eq:doga-telescope}
\sum_{n=1}^N
\langle q_{c_n},u_n-y_n\rangle
\le
\frac{1}{2\eta}
\Bigg[
\|y_1-u_1\|_2^2
-
\|y_{N+1}-u_N\|_2^2
+
\sum_{n=1}^{N-1}
\Bigl(
\|y_{n+1}-u_{n+1}\|_2^2
-
\|y_{n+1}-u_n\|_2^2
\Bigr)
\Bigg]
+
\frac{\eta G^2N}{2}.
\end{equation}
Since $y_1,u_1\in\mathcal X$, we have $\|y_1-u_1\|_2^2-\|y_{N+1}-u_N\|_2^2\le D^2$. For each $n\in[N-1]$, the identity $\|a-b\|_2^2-\|a-c\|_2^2=\langle c-b,2a-b-c\rangle$ with $a=y_{n+1}$, $b=u_{n+1}$, and $c=u_n$, followed by the Cauchy--Schwarz inequality and the diameter bound on $\mathcal X$, gives
\begin{equation}
\label{eq:doga-moving}
\|y_{n+1}-u_{n+1}\|_2^2
-
\|y_{n+1}-u_n\|_2^2
\le
\|u_n-u_{n+1}\|_2
\bigl(
\|y_{n+1}-u_{n+1}\|_2
+
\|y_{n+1}-u_n\|_2
\bigr)
\le
2D\|u_{n+1}-u_n\|_2.
\end{equation}
Substituting these two bounds into \eqref{eq:doga-telescope} and using $\sum_{n=1}^{N-1}\|u_{n+1}-u_n\|_2=P_N(u_{1:N})$ proves (a).

\emph{Proof of (b).} For every $j\in[N]$, nonexpansiveness of the projection and \eqref{eq:doga-update} give
\begin{equation}
\label{eq:doga-step}
\|y_{j+1}-y_j\|_2
=
\|\Pi_{\mathcal X}(y_j+\eta q_{c_j})-\Pi_{\mathcal X}(y_j)\|_2
\le
\eta\|q_{c_j}\|_2
\le
\eta G.
\end{equation}
Fix $n\in[N]$. Since $0\le\lambda_n\le n-1$, the triangle inequality and \eqref{eq:doga-step} give
\[
\|y_n-y_{n-\lambda_n}\|_2
\le
\sum_{j=n-\lambda_n}^{n-1}
\|y_{j+1}-y_j\|_2
\le
\eta G\lambda_n.
\]
Summing over $n\in[N]$ and applying Lemma~\ref{lem:lag-sum}, whose proof uses only the definitions of $m(\cdot)$, $c_{1:N}$, and $\lambda_{1:N}$ and therefore gives $\sum_{n=1}^N\lambda_n=\sum_{i=1}^Nd_i$ for any such delay process, proves (b).

\emph{Proof of (c).} Since $c_1,\ldots,c_N$ is a permutation of $[N]$ and $z_{c_n}=y_{m(c_n)}=y_{n-\lambda_n}$ by Definition~\ref{def1}, reindexing and adding and subtracting $u_n$ and $y_n$ give
\begin{equation}
\label{eq:doga-three-terms}
\sum_{i=1}^N
\langle q_i,u_i-z_i\rangle
=
\sum_{n=1}^N
\langle q_{c_n},u_n-y_n\rangle
+
\sum_{n=1}^N
\langle q_{c_n},y_n-y_{n-\lambda_n}\rangle
+
\sum_{n=1}^N
\langle q_{c_n},u_{c_n}-u_n\rangle.
\end{equation}
Part (a) bounds the first sum. By the Cauchy--Schwarz inequality and part (b), the second sum is at most $G\sum_{n=1}^N\|y_n-y_{n-\lambda_n}\|_2\le\eta G^2\sum_{i=1}^Nd_i$. By the Cauchy--Schwarz inequality, the third sum is at most $G\sum_{n=1}^N\|u_{c_n}-u_n\|_2=G\,C_N(u_{1:N};c_{1:N})$. Adding the three bounds proves (c).
\end{proof}
}

{
Under one-point and bandit feedback, the estimator norm scales as \(1/\rho\) while the smoothing error scales as \(\rho\). The next lemma chooses the smoothing radius. It also uses the trivial bound on the regret, because the unconstrained minimizer of the two terms can exceed the admissible range \((0,r/2]\).

\begin{lemma}[Choice of the smoothing radius]
\label{lem:radius-tuning}
Let \(a,b,r,H,T>0\) and \(c\ge0\), and define
\begin{equation}
\label{eq:radius-tuning-choice}
\rho_\star
:=
\min\left\{\frac r2,\ \sqrt{\frac{b}{aT}}\right\},
\qquad
\kappa
:=
\max\left\{2,\ \frac{4H}{ar}\right\}.
\end{equation}
Let \(R\in\mathbb R\) satisfy \(R\le 2HT\) and
\begin{equation}
\label{eq:radius-tuning-hypothesis}
R
\le
c+a\rho_\star T+\frac{b}{\rho_\star}.
\end{equation}
Then
\begin{equation}
\label{eq:radius-tuning-conclusion}
R
\le
c+\kappa\sqrt{abT}.
\end{equation}
\end{lemma}

\begin{proof}
We distinguish two cases according to which term attains the minimum in \eqref{eq:radius-tuning-choice}.

Suppose first that \(\sqrt{b/(aT)}\le r/2\). Then \(\rho_\star=\sqrt{b/(aT)}\), and therefore
\[
a\rho_\star T
=
aT\sqrt{\frac{b}{aT}}
=
\sqrt{abT},
\qquad
\frac{b}{\rho_\star}
=
b\sqrt{\frac{aT}{b}}
=
\sqrt{abT}.
\]
Substituting these two identities into \eqref{eq:radius-tuning-hypothesis} gives \(R\le c+2\sqrt{abT}\), which implies \eqref{eq:radius-tuning-conclusion} because \(\kappa\ge2\).

Suppose next that \(\sqrt{b/(aT)}>r/2\). Multiplying both sides of this inequality by \(aT>0\) gives \(\sqrt{abT}>arT/2\), that is,
\[
T
<
\frac{2}{ar}\sqrt{abT}.
\]
Combining this inequality with the hypothesis \(R\le 2HT\) gives
\[
R
\le
2HT
<
\frac{4H}{ar}\sqrt{abT}
\le
c+\kappa\sqrt{abT},
\]
where the last inequality uses \(c\ge0\) and \(\kappa\ge4H/(ar)\). This proves \eqref{eq:radius-tuning-conclusion} in the second case.
\end{proof}
}

\section{Proof of Theorem~\ref{thm:stronger-blackbox-reduction}}
\label{sec:first_proof}

\begin{proof}
Fix an arbitrary comparator sequence \(u_{1:T}\in\mathcal X^T\), an arbitrary realized adversary \(B\in\mathrm{Adv}\), and a realization of the learner and feedback-oracle randomness. Since the \(\mathtt{DOLIL}\) meta-algorithm in Algorithm~\ref{alg:DOLIL-clean} plays \(x_t=h(z_t)\), upper-linearizability gives, for every \(t\in[T]\),
\begin{equation}
\label{eq:proof-ul-compact}
\alpha f_t(u_t)-f_t(x_t)
=
\alpha f_t(u_t)-f_t(h(z_t))
\le
\beta\langle s_t,u_t-z_t\rangle,
\end{equation}
where \(s_t=g(f_t,z_t)\). Summing over \(t\) yields
\begin{equation}
\label{eq:stronger-proof-start-clean}
\alpha\sum_{t=1}^T f_t(u_t)
-
\sum_{t=1}^T f_t(x_t)
\le
\beta
\sum_{t=1}^T
\langle s_t,u_t-z_t\rangle.
\end{equation}

Since \(c_1,\ldots,c_T\) is a permutation of \([T]\),
\begin{equation}
\label{eq:stronger-proof-arrival-clean}
\sum_{t=1}^T
\langle s_t,u_t-z_t\rangle
=
\sum_{n=1}^T
\langle s_{c_n},u_{c_n}-z_{c_n}\rangle.
\end{equation}
For each \(n\), adding and subtracting \(u_n\) and \(y_n\) gives
\begin{align}
\langle s_{c_n},u_{c_n}-z_{c_n}\rangle
&=
\langle s_{c_n},u_n-y_n\rangle
+
\langle s_{c_n},y_n-z_{c_n}\rangle
+
\langle s_{c_n},u_{c_n}-u_n\rangle.
\label{eq:stronger-proof-decomposition-clean}
\end{align}
Therefore,
\begin{align}
\sum_{n=1}^T
\langle s_{c_n},u_{c_n}-z_{c_n}\rangle
=
\sum_{n=1}^T
\langle s_{c_n},u_n-y_n\rangle
+
\sum_{n=1}^T
\langle s_{c_n},y_n-z_{c_n}\rangle+
\sum_{n=1}^T
\langle s_{c_n},u_{c_n}-u_n\rangle.
\label{eq:stronger-proof-three-terms-clean}
\end{align}

The first term is controlled by the immediate-feedback linear regret guarantee. At virtual round \(n\), the base algorithm receives the linear loss
\[
\ell_n(y)=-\langle s_{c_n},y\rangle.
\]
Applying Assumption~\ref{ass:base-linear-guarantee} with \(N=T\), \(q_n=s_{c_n}\), and \(v_n=u_n\) gives
\begin{equation}
\label{eq:stronger-proof-base-clean}
\sum_{n=1}^T
\langle s_{c_n},u_n-y_n\rangle
\le
\mathcal B_{\mathcal A}
(u_{1:T};s_{c_1:c_T}).
\end{equation}

For the second term, Assumption~\ref{ass:bounded-linearization-clean} and the Cauchy--Schwarz inequality imply
\begin{equation}
\label{eq:stronger-proof-prediction-drift-clean}
\langle s_{c_n},y_n-z_{c_n}\rangle
\le
\|s_{c_n}\|_2\,\|y_n-z_{c_n}\|_2
\le
G\|y_n-y_{n-\lambda_n}\|_2,
\end{equation}
where we used \(z_{c_n}=y_{n-\lambda_n}\). Hence,
\begin{equation}
\label{eq:stronger-proof-prediction-drift-sum-clean}
\sum_{n=1}^T
\langle s_{c_n},y_n-z_{c_n}\rangle
\le
G\sum_{n=1}^T
\|y_n-y_{n-\lambda_n}\|_2
=
G\Delta_{\mathcal A}.
\end{equation}

For the third term, again by Assumption~\ref{ass:bounded-linearization-clean} and the Cauchy--Schwarz inequality,
\begin{equation}
\label{eq:stronger-proof-comparator-drift-clean}
\langle s_{c_n},u_{c_n}-u_n\rangle
\le
\|s_{c_n}\|_2\,\|u_{c_n}-u_n\|_2
\le
G\|u_{c_n}-u_n\|_2.
\end{equation}
Summing over \(n\) gives
\begin{equation}
\label{eq:stronger-proof-comparator-drift-sum-clean}
\sum_{n=1}^T
\langle s_{c_n},u_{c_n}-u_n\rangle
\le
G\sum_{n=1}^T
\|u_{c_n}-u_n\|_2
=
G C_T(u_{1:T};c_{1:T}).
\end{equation}

Combining \eqref{eq:stronger-proof-start-clean}, \eqref{eq:stronger-proof-arrival-clean}, \eqref{eq:stronger-proof-three-terms-clean}, \eqref{eq:stronger-proof-base-clean}, \eqref{eq:stronger-proof-prediction-drift-sum-clean}, and \eqref{eq:stronger-proof-comparator-drift-sum-clean}, we obtain
\begin{equation}
\label{eq:stronger-proof-realized-bound}
\alpha\sum_{t=1}^T f_t(u_t)
-
\sum_{t=1}^T f_t(x_t)
\le
\beta
\left[
\mathcal B_{\mathcal A}(u_{1:T};s_{c_1:c_T})
+
G\Delta_{\mathcal A}
+
G C_T(u_{1:T};c_{1:T})
\right].
\end{equation}

Since \eqref{eq:stronger-proof-realized-bound} holds for every realization, taking expectation over the learner and feedback-oracle randomness for each \(B\in\mathrm{Adv}\), and then taking the supremum over \(B\in\mathrm{Adv}\), yields
\begin{align}
\mathcal{DR}_{\alpha,\mathrm{Adv}}^{T,\mathtt{DOLIL}(\mathcal A)}
(u_{1:T})
&=
\sup_{B\in\mathrm{Adv}}
\mathbb E
\left[
\alpha\sum_{t=1}^T f_t(u_t)
-
\sum_{t=1}^T f_t(x_t)
\right]
\nonumber\\
&\le
\beta
\sup_{B\in\mathrm{Adv}}
\mathbb E
\left[
\mathcal B_{\mathcal A}(u_{1:T};s_{c_1:c_T})
+
G\Delta_{\mathcal A}
+
G C_T(u_{1:T};c_{1:T})
\right].
\end{align}
This proves \eqref{eq:stronger-blackbox-reduction}.
\end{proof}

\section{Proof of Corollary~\ref{cor:static-regret-transfer}}
\label{sec:proof-static-regret-transfer}

\begin{proof}
Fix a realized adversary \(B\in\mathrm{Adv}\) and a realization of the learner and feedback-oracle randomness. For every \(u\in\mathcal X\), apply \eqref{eq:stronger-proof-realized-bound} to the constant comparator \(u_1=\cdots=u_T=u\). Since \(u_n=u_{c_n}=u\), we have \(C_T(u_{1:T};c_{1:T})=0\), and therefore
\[
\alpha\sum_{t=1}^T f_t(u)
-
\sum_{t=1}^T f_t(x_t)
\le
\beta
\left[
\mathcal B_{\mathcal A}(u;s_{c_1:c_T})
+
G\Delta_{\mathcal A}
\right].
\]
The prediction drift \(\Delta_{\mathcal A}\) and the iterates do not depend on \(u\), so taking the supremum over \(u\in\mathcal X\) on both sides of this realized inequality gives
\[
\sup_{u\in\mathcal X}
\left(
\alpha\sum_{t=1}^T f_t(u)
-
\sum_{t=1}^T f_t(x_t)
\right)
\le
\beta
\left[
\sup_{u\in\mathcal X}
\mathcal B_{\mathcal A}(u;s_{c_1:c_T})
+
G\Delta_{\mathcal A}
\right].
\]
Taking expectation and then the supremum over \(B\in\mathrm{Adv}\), this completes the proof. For FC~5--6, the static regret over $\mathcal K$ equals the static regret over $\mathcal X=\mathcal K^{\max}$ by the domination argument in {Section~\ref{sec:prelim}}.
\end{proof}

\section{Proof of Theorem~\ref{thm:oga-upper-linearizable-specialization}}
\label{sec:second_proof}

\begin{proof}
Fix an arbitrary comparator sequence \(u_{1:T}\in\mathcal X^T\), an arbitrary realized adversary \(B\in\mathrm{Adv}\), and a realization of the learner and feedback-oracle randomness. At round \(t\), the \(\mathtt{DOLIL}\) meta-algorithm plays \(x_t=h(z_t)\) and queries \(s_t=g(f_t,z_t)\). By Definition~\ref{def:upper-linearizable-clean}, for every \(t\in[T]\),
\begin{equation}
\label{eq:oga-special-proof-ul}
\alpha f_t(u_t)-f_t(x_t)
=
\alpha f_t(u_t)-f_t(h(z_t))
\le
\beta\langle s_t,u_t-z_t\rangle.
\end{equation}
Summing \eqref{eq:oga-special-proof-ul} over \(t=1,\ldots,T\) gives
\begin{equation}
\label{eq:oga-special-proof-start}
\alpha\sum_{t=1}^T f_t(u_t)
-
\sum_{t=1}^T f_t(x_t)
\le
\beta
\sum_{t=1}^T
\langle s_t,u_t-z_t\rangle.
\end{equation}

The base algorithm updates \(y_{n+1}=\Pi_{\mathcal X}(y_n+\eta s_{c_n})\) by \eqref{eq:oga-update-specialization}, \(\mathtt{DOLIL}\) sets \(z_t=y_{m(t)}\), and \(\|s_t\|_2\le G\) by Assumption~\ref{ass:bounded-linearization-clean}. Lemma~\ref{lem:delayed-oga}(c), applied with \(N=T\), the internal domain \(\mathcal X\), and \(q_t=s_t\), therefore bounds the right-hand side of \eqref{eq:oga-special-proof-start}, and we conclude that
\begin{equation}
\label{eq:oga-special-proof-realized-bound}
\alpha\sum_{t=1}^T f_t(u_t)
-
\sum_{t=1}^T f_t(x_t)
\le
\beta
\left[
\frac{D^2}{2\eta}
+
\frac{D}{\eta}P_T(u_{1:T})
+
\eta G^2
\left(
\frac{T}{2}
+
d_{\mathrm{tot}}
\right)
+
G C_T(u_{1:T};c_{1:T})
\right].
\end{equation}

Since \eqref{eq:oga-special-proof-realized-bound} holds for every realization, taking expectation over the learner and feedback-oracle randomness for each \(B\in\mathrm{Adv}\), and then taking the supremum over \(B\in\mathrm{Adv}\), yields
\begin{align}
\mathcal{DR}_{\alpha,\mathrm{Adv}}^{T,\mathtt{DOLIL}(\mathtt{OGA})}
(u_{1:T})
&=
\sup_{B\in\mathrm{Adv}}
\mathbb E
\left[
\alpha\sum_{t=1}^T f_t(u_t)
-
\sum_{t=1}^T f_t(x_t)
\right]
\nonumber\\
&\le
\beta
\sup_{B\in\mathrm{Adv}}
\mathbb E
\left[
\frac{D^2}{2\eta}
+
\frac{D}{\eta}P_T(u_{1:T})
+
\eta G^2
\left(
\frac{T}{2}
+
d_{\mathrm{tot}}
\right)
+
G C_T(u_{1:T};c_{1:T})
\right].
\end{align}
This proves \eqref{eq:oga-upper-linearizable-specialization-sharp}.
\end{proof}

{
\section{Proof of Corollary~\ref{cor:stochastic-surrogates}}
\label{sec:proof-stochastic-surrogates}

\begin{proof}
Fix a realized adversary \(B\in\mathrm{Adv}\) and a comparator sequence \(u_{1:T}\in\mathcal X^T\). The rewards and delays are fixed before the learner's randomness is drawn. At round \(t\), \(\mathtt{DOLIL}\) plays \(x_t=h(z_t)\), where \(z_t=y_{m(t)}\) depends only on estimates processed before round \(t\). Hence \(z_t\), and therefore \(u_t-z_t\), is \(\mathcal H_t\)-measurable.

By Definition~\ref{def:upper-linearizable-clean}, for every \(t\in[T]\),
\begin{equation}
\label{eq:stochastic-proof-ul}
\alpha f_t(u_t)-f_t(x_t)
\le
\beta\langle g(f_t,z_t),u_t-z_t\rangle.
\end{equation}
By \eqref{eq:stochastic-surrogate} and the \(\mathcal H_t\)-measurability of \(u_t-z_t\),
\begin{equation}
\label{eq:stochastic-proof-unbiased}
\langle g(f_t,z_t),u_t-z_t\rangle
=
\bigl\langle\mathbb E[\widehat s_t\mid\mathcal H_t],u_t-z_t\bigr\rangle
=
\mathbb E\bigl[\langle\widehat s_t,u_t-z_t\rangle\mid\mathcal H_t\bigr].
\end{equation}
Substituting \eqref{eq:stochastic-proof-unbiased} into \eqref{eq:stochastic-proof-ul}, summing over \(t\in[T]\), and taking expectations with the tower property gives
\begin{equation}
\label{eq:stochastic-proof-sum}
\mathbb E\left[
\alpha\sum_{t=1}^Tf_t(u_t)
-
\sum_{t=1}^Tf_t(x_t)
\right]
\le
\beta\,
\mathbb E\left[
\sum_{t=1}^T\langle\widehat s_t,u_t-z_t\rangle
\right].
\end{equation}
The conditional expectation is applied round by round, before the sum is reordered by arrival time.

The base algorithm updates \(y_{n+1}=\Pi_{\mathcal X}(y_n+\eta\widehat s_{c_n})\), and \(\|\widehat s_t\|_2\le\widehat G\) for every realization. Lemma~\ref{lem:delayed-oga}(c), applied with \(N=T\), the internal domain \(\mathcal X\), \(q_t=\widehat s_t\), and \(G=\widehat G\), therefore gives, for every realization,
\begin{equation}
\label{eq:stochastic-proof-realized}
\sum_{t=1}^T\langle\widehat s_t,u_t-z_t\rangle
\le
\frac{D^2}{2\eta}
+\frac{D}{\eta}P_T(u_{1:T})
+\eta\widehat G^2\Bigl(\frac{T}{2}+d_{\mathrm{tot}}\Bigr)
+\widehat G\,C_T(u_{1:T};c_{1:T}).
\end{equation}
Taking expectations in \eqref{eq:stochastic-proof-realized}, substituting into \eqref{eq:stochastic-proof-sum}, and taking the supremum over \(B\in\mathrm{Adv}\) proves \eqref{eq:stochastic-surrogate-bound}.
\end{proof}
}

\section{{Single-Query Surrogate Constructions}}
\label{app:single-query-surrogates}

{We describe the single-query surrogates used in Corollary~\ref{cor:stochastic-surrogates}. For FC~2, the projected surrogate is obtained exactly as $\widehat s_t:=\nabla_{\mathcal L_0}f_t(z_t)$.}

{For FC~1, FC~3, and FC~4, Lemma~\ref{lem:zo-repair-surrogate} gives $g(f,z)=\mathbb E_Z[W_j(z,Z)\nabla_{\mathcal L_0}f(p_j(z,Z))]$, where $j\in\{1,3,4\}$, $p_j(z,Z)\in\mathcal K$, and $\|W_j(z,Z)\|_{\mathrm{op}}\le1$. Drawing a fresh $Z_t$ and making one gradient query at $p_j(z_t,Z_t)$ gives $\widehat s_t:=W_j(z_t,Z_t)\nabla_{\mathcal L_0}f_t(p_j(z_t,Z_t))$, which is conditionally unbiased for $g(f_t,z_t)$.}

{For FC~5 and FC~6, the surrogate in Appendix~\ref{app:upper-linearizable-classes}, after projection onto $\mathcal L_0$, can be written as $\mathbb E_R[e^{\ell_\theta(R,z)}\nabla_{\mathcal L_0}f(Rz)]$, where $R\sim\operatorname{Unif}[0,1]$. Drawing a fresh $R_t\sim\operatorname{Unif}[0,1]$ and making one gradient query at $R_tz_t$ gives $\widehat s_t:=e^{\ell_\theta(R_t,z_t)}\nabla_{\mathcal L_0}f_t(R_tz_t)$, which is conditionally unbiased for $g(f_t,z_t)$.}

{All query points belong to $\mathcal K$. If each $f_t$ is $M$-Lipschitz on $\mathcal K$, then $\|\nabla_{\mathcal L_0}f_t(p)\|_2\le M$ for $p\in\mathcal K$. Since $\|W_j(z,Z)\|_{\mathrm{op}}\le1$ and $e^{\ell_\theta(R,z)}\le1$, the estimates satisfy $\|\widehat s_t\|_2\le M$ almost surely.}

\section{{Proofs of the First-Order Full-Information Rates in Table~\ref{tab:positioning-unified}}}
\label{sec:proof_coro}

{This appendix states and proves the first-order rates summarized in Table~\ref{tab:positioning-unified}. The rates hold both for the exact surrogates of Theorem~\ref{thm:oga-upper-linearizable-specialization} and for the stochastic estimates of Corollary~\ref{cor:stochastic-surrogates}. We write \(\Gamma\) for the bound on the vectors processed by projected \(\mathtt{OGA}\). Thus \(\Gamma=G\) for exact surrogates under Assumption~\ref{ass:bounded-linearization-clean}, and \(\Gamma=\widehat G\) for stochastic estimates satisfying \eqref{eq:stochastic-surrogate}. For the single-query estimators that follow Corollary~\ref{cor:stochastic-surrogates}, \(\widehat G=M\) when every \(f_t\) is \(M\)-Lipschitz on \(\mathcal K\). The stepsizes use the budgets \(\Delta_\star\) and \(P_\star\) of Remark~\ref{rem:parameter-knowledge}, so that \(d_{\mathrm{tot}}(B)\le\Delta_\star\) for every \(B\in\mathrm{Adv}\), where \(d_{\mathrm{tot}}(B)\) is the total delay of \(B\).

The first corollary concerns constant comparators.}

\begin{corollary}[Static regret under delayed first-order full-information feedback]
\label{cor:static-oga-any-subclass}
Fix an upper-linearizable subclass with parameters \((\alpha,\beta,h,g)\) for which Assumption~\ref{ass:diameter-clean} holds, and suppose that each \(f_t\) is continuous on \(\mathcal K\). {Suppose that one of the following two conditions holds.
\begin{enumerate}
\item[(i)] Assumption~\ref{ass:bounded-linearization-clean} holds, \(\mathtt{DOLIL}(\mathtt{OGA})\) processes the exact surrogates \(s_t=g(f_t,z_t)\), and \(\Gamma:=G\).
\item[(ii)] The conditions of Corollary~\ref{cor:stochastic-surrogates} hold, \(\mathtt{DOLIL}(\mathtt{OGA})\) processes the estimates \(\widehat s_t\), and \(\Gamma:=\widehat G\).
\end{enumerate}
Run projected \(\mathtt{OGA}\) on \(\mathcal X\) with the stepsize
\begin{equation}
\label{eq:static-oga-stepsize}
\eta
=
\frac{D}{\Gamma\sqrt{T+2\Delta_\star}}.
\end{equation}
Then}
\begin{equation}
\label{eq:static-oga-any-subclass-bigO}
\mathcal R_{\alpha,\mathrm{Adv}}^{T,\mathtt{DOLIL}(\mathtt{OGA})}
\left(\mathcal K_\star^T\right)
\le
{\beta D\Gamma\sqrt{T+2\Delta_\star}}
=
O\!\left(
\sqrt{T+{\Delta_\star}}
\right).
\end{equation}
\end{corollary}

\begin{proof}
{We first record two facts that both cases use. The first fact evaluates the stepsize. For every \(B\in\mathrm{Adv}\), \(d_{\mathrm{tot}}(B)\le\Delta_\star\), and \eqref{eq:static-oga-stepsize} gives \(D^2/(2\eta)=\tfrac12D\Gamma\sqrt{T+2\Delta_\star}\) and \(\tfrac12\eta\Gamma^2(T+2\Delta_\star)=\tfrac12D\Gamma\sqrt{T+2\Delta_\star}\). Therefore
\begin{equation}
\label{eq:static-oga-common}
\frac{D^2}{2\eta}
+
\eta\Gamma^2
\left(
\frac{T}{2}
+
d_{\mathrm{tot}}(B)
\right)
\le
\frac{D^2}{2\eta}
+
\frac{\eta\Gamma^2}{2}
\left(
T+2\Delta_\star
\right)
=
D\Gamma\sqrt{T+2\Delta_\star}.
\end{equation}
The second fact moves the static benchmark from \(\mathcal X\) to \(\mathcal K\). For FC~1--4, \(\mathcal X=\mathcal K\). For FC~5--6, Section~\ref{sec:prelim} shows that every \(u\in\mathcal K\) is dominated coordinatewise by some \(v\in\mathcal K^{\max}\) with \(f_t(v)\ge f_t(u)\) for every \(t\). Hence, for every reward sequence,
\begin{equation}
\label{eq:static-benchmark-X}
\max_{u\in\mathcal K}\sum_{t=1}^Tf_t(u)
=
\max_{u\in\mathcal X}\sum_{t=1}^Tf_t(u).
\end{equation}

\emph{Proof under (i).} Fix a realized adversary \(B\in\mathrm{Adv}\) and a realization of the learner and feedback-oracle randomness. For \(u\in\mathcal X\), the constant sequence \(u_{1:T}=(u,\ldots,u)\) satisfies \(P_T(u_{1:T})=0\). It also satisfies \(C_T(u_{1:T};c_{1:T})=0\), because \(u_{c_n}=u_n\) for every \(n\). The pathwise bound \eqref{eq:oga-special-proof-realized-bound} therefore gives
\[
\alpha\sum_{t=1}^T f_t(u)
-
\sum_{t=1}^T f_t(x_t)
\le
\beta
\left[
\frac{D^2}{2\eta}
+
\eta G^2
\left(
\frac{T}{2}
+
d_{\mathrm{tot}}(B)
\right)
\right]
\qquad
\text{for every }u\in\mathcal X.
\]
The right-hand side does not depend on \(u\). Taking the maximum over \(u\in\mathcal X\) and using \eqref{eq:static-benchmark-X} gives
\begin{equation}
\label{eq:static-oga-pathwise-max}
\max_{u_{1:T}\in\mathcal K_\star^T}
\left[
\alpha\sum_{t=1}^T f_t(u_t)
-
\sum_{t=1}^T f_t(x_t)
\right]
\le
\beta
\left[
\frac{D^2}{2\eta}
+
\eta G^2
\left(
\frac{T}{2}
+
d_{\mathrm{tot}}(B)
\right)
\right].
\end{equation}
Taking expectations in \eqref{eq:static-oga-pathwise-max}, applying \eqref{eq:static-oga-common} with \(\Gamma=G\), and taking the supremum over \(B\in\mathrm{Adv}\) proves \eqref{eq:static-oga-any-subclass-bigO}.

\emph{Proof under (ii).} Fix a realized adversary \(B\in\mathrm{Adv}\). The rewards and delays of \(B\) are fixed before the learner's randomness is drawn. Since \(\mathcal X\) is compact and each \(f_t\) is continuous, there is
\[
u^\star
\in
\arg\max_{u\in\mathcal X}
\sum_{t=1}^Tf_t(u),
\]
and \(u^\star\) does not depend on the learner's randomness. Corollary~\ref{cor:stochastic-surrogates}, applied with \(\mathrm{Adv}=\{B\}\) to the constant sequence \(u_t=u^\star\), for which \(P_T\) and \(C_T\) vanish, gives
\begin{equation}
\label{eq:static-oga-stochastic}
\mathbb E\!\left[
\alpha\sum_{t=1}^Tf_t(u^\star)
-
\sum_{t=1}^Tf_t(x_t)
\right]
\le
\beta
\left[
\frac{D^2}{2\eta}
+
\eta\widehat G^2
\left(
\frac{T}{2}
+
d_{\mathrm{tot}}(B)
\right)
\right].
\end{equation}
Because the rewards of \(B\) are fixed, the maximum in the static regret does not depend on the learner's randomness. By \eqref{eq:static-benchmark-X} and the choice of \(u^\star\),
\[
\mathbb E\!\left[
\max_{u_{1:T}\in\mathcal K_\star^T}
\left(
\alpha\sum_{t=1}^Tf_t(u_t)
-
\sum_{t=1}^Tf_t(x_t)
\right)
\right]
=
\mathbb E\!\left[
\alpha\sum_{t=1}^Tf_t(u^\star)
-
\sum_{t=1}^Tf_t(x_t)
\right].
\]
Combining this identity with \eqref{eq:static-oga-stochastic} and \eqref{eq:static-oga-common} for \(\Gamma=\widehat G\), and taking the supremum over \(B\in\mathrm{Adv}\), proves \eqref{eq:static-oga-any-subclass-bigO}.}
\end{proof}

{For moving comparators in \(\mathcal X\), tuning the stepsize to the path-length budget gives the following dynamic rates.}

\begin{corollary}[Dynamic regret under delayed first-order full-information feedback]
\label{cor:dynamic-oga-any-subclass-dmax}
{Suppose that the conditions of Corollary~\ref{cor:static-oga-any-subclass} hold, and run projected \(\mathtt{OGA}\) on \(\mathcal X\) with the stepsize
\begin{equation}
\label{eq:dynamic-oga-stepsize}
\eta
=
\frac{\sqrt{D^2+2DP_\star}}{\Gamma\sqrt{T+2\Delta_\star}}.
\end{equation}
Then, for every comparator sequence \(u_{1:T}\in\mathcal X^T\) with \(P_T(u_{1:T})\le P_\star\),
\begin{equation}
\label{eq:dynamic-oga-any-subclass-dmax}
\mathcal{DR}_{\alpha,\mathrm{Adv}}^{T,\mathtt{DOLIL}(\mathtt{OGA})}
(u_{1:T})
\le
\beta\Gamma
\left[
\sqrt{
\bigl(D^2+2DP_\star\bigr)
\bigl(T+2\Delta_\star\bigr)
}
+
\min\bigl\{DT,\,2d_{\max}P_T(u_{1:T})\bigr\}
\right].
\end{equation}
If, in addition, Assumption~\ref{ass:in-order-arrivals} holds, then
\begin{equation}
\label{eq:dynamic-oga-any-subclass-dmax-inorder}
\mathcal{DR}_{\alpha,\mathrm{Adv}}^{T,\mathtt{DOLIL}(\mathtt{OGA})}
(u_{1:T})
\le
\beta\Gamma
\sqrt{
\bigl(D^2+2DP_\star\bigr)
\bigl(T+2\Delta_\star\bigr)
}.
\end{equation}
In particular, the two bounds are \(O\bigl(\sqrt{(T+\Delta_\star)(D^2+DP_\star)}+\min\{DT,d_{\max}P_T(u_{1:T})\}\bigr)\) and \(O\bigl(\sqrt{(T+\Delta_\star)(D^2+DP_\star)}\bigr)\).}
\end{corollary}

\begin{proof}
{Fix a comparator sequence \(u_{1:T}\in\mathcal X^T\) with \(P_T(u_{1:T})\le P_\star\). Under condition (i), Theorem~\ref{thm:oga-upper-linearizable-specialization} applies. Under condition (ii), Corollary~\ref{cor:stochastic-surrogates} applies. Both give, with \(\Gamma\) in place of \(G\) or \(\widehat G\),
\begin{equation}
\label{eq:dynamic-oga-dmax-proof-start}
\mathcal{DR}_{\alpha,\mathrm{Adv}}^{T,\mathtt{DOLIL}(\mathtt{OGA})}
(u_{1:T})
\le
\beta
\sup_{B\in\mathrm{Adv}}
\mathbb E
\left[
\frac{D^2+2DP_T(u_{1:T})}{2\eta}
+
\frac{\eta\Gamma^2}{2}
\bigl(
T+2d_{\mathrm{tot}}(B)
\bigr)
+
\Gamma C_T(u_{1:T};c_{1:T})
\right].
\end{equation}
Here we combined \(D^2/(2\eta)\) and \(DP_T(u_{1:T})/\eta\) into one fraction. Since \(P_T(u_{1:T})\le P_\star\) and \(d_{\mathrm{tot}}(B)\le\Delta_\star\), the first two terms inside the expectation are at most
\[
\frac{D^2+2DP_\star}{2\eta}
+
\frac{\eta\Gamma^2}{2}
\bigl(
T+2\Delta_\star
\bigr).
\]
With the stepsize \eqref{eq:dynamic-oga-stepsize}, each of these two terms equals \(\tfrac12\Gamma\sqrt{(D^2+2DP_\star)(T+2\Delta_\star)}\). Next, Lemma~\ref{lem:comparator-arrival-drift-dmax} and \(N_{\mathrm{out}}\le T\) give
\[
C_T(u_{1:T};c_{1:T})
\le
\min\bigl\{DT,\,2d_{\max}P_T(u_{1:T})\bigr\}
\]
for every realization. Substituting these bounds into \eqref{eq:dynamic-oga-dmax-proof-start} proves \eqref{eq:dynamic-oga-any-subclass-dmax}.

Now suppose that Assumption~\ref{ass:in-order-arrivals} holds. Then \(c_n=n\) for every \(n\in[T]\), and hence \(C_T(u_{1:T};c_{1:T})=\sum_{n=1}^T\|u_n-u_{c_n}\|_2=0\). The last term of \eqref{eq:dynamic-oga-dmax-proof-start} therefore vanishes, and the same computation proves \eqref{eq:dynamic-oga-any-subclass-dmax-inorder}. The \(O(\cdot)\) forms follow from \(\min\{DT,2x\}\le2\min\{DT,x\}\) and \(\sqrt{T+2\Delta_\star}\le\sqrt2\sqrt{T+\Delta_\star}\).}
\end{proof}

\section{Proof of Theorem~\ref{thm:delayed-sftt-transfer}}
\label{proof_1}

\begin{proof}
Fix an arbitrary comparator sequence \(v_{1:Q}\in\mathcal K^Q\), an arbitrary realized adversary \(B\in\mathrm{Adv}\), and a realization of the learner and feedback-oracle randomness, including the random permutations sampled by \(\mathtt{SFTT}\). Let \(\widetilde v_{1:T}\) be the block-constant lift of \(v_{1:Q}\), so that
\[
\widetilde v_t=v_q,
\qquad
t\in B_q.
\]

In block \(B_q\), Algorithm~\ref{alg:delayed-sftt-generic} plays the query point \(p_q^{(i)}\) at round \(\tau_{q,i}\) for each \(i\in[K]\), and plays \(w_q\) at every other round. Therefore,
\begin{align}
\alpha
\sum_{t\in B_q}
f_t(\widetilde v_t)
-
\sum_{t\in B_q}
f_t(x_t)
&=
\alpha
\sum_{t\in B_q}
f_t(v_q)
-
\sum_{t\in B_q}
f_t(w_q)
+
\sum_{i=1}^K
\left(
f_{\tau_{q,i}}(w_q)
-
f_{\tau_{q,i}}\bigl(p_q^{(i)}\bigr)
\right)
\nonumber\\
&=
L
\left(
\alpha\bar f_q(v_q)-\bar f_q(w_q)
\right)
+
\sum_{i=1}^K
\left(
f_{\tau_{q,i}}(w_q)
-
f_{\tau_{q,i}}\bigl(p_q^{(i)}\bigr)
\right),
\label{eq:sftt-transfer-block-decomposition}
\end{align}
where we used the definition
\[
\bar f_q(x)
=
\frac{1}{L}
\sum_{t\in B_q}f_t(x).
\]

Since every \(f_t\) is \(M\)-Lipschitz on \(\mathcal K\), for every \(i\in[K]\),
\begin{align}
f_{\tau_{q,i}}(w_q)
-
f_{\tau_{q,i}}\bigl(p_q^{(i)}\bigr)
&\le
\left|
f_{\tau_{q,i}}(w_q)
-
f_{\tau_{q,i}}\bigl(p_q^{(i)}\bigr)
\right|
\nonumber\\
&\le
M
\left\|
w_q-p_q^{(i)}
\right\|_2
\le
MD,
\label{eq:sftt-transfer-query-cost}
\end{align}
where the last inequality follows from Assumption~\ref{ass:diameter-clean}. Substituting \eqref{eq:sftt-transfer-query-cost} into \eqref{eq:sftt-transfer-block-decomposition} gives
\begin{equation}
\label{eq:sftt-transfer-block-bound}
\alpha
\sum_{t\in B_q}
f_t(\widetilde v_t)
-
\sum_{t\in B_q}
f_t(x_t)
\le
MDK
+
L
\left(
\alpha\bar f_q(v_q)-\bar f_q(w_q)
\right).
\end{equation}

Summing \eqref{eq:sftt-transfer-block-bound} over \(q\in[Q]\), and using that \(B_1,\ldots,B_Q\) partition \([T]\), we obtain the pathwise bound
\begin{align}
\alpha
\sum_{t=1}^T
f_t(\widetilde v_t)
-
\sum_{t=1}^T
f_t(x_t)
&\le
MDKQ
+
L
\sum_{q=1}^Q
\left(
\alpha\bar f_q(v_q)-\bar f_q(w_q)
\right).
\label{eq:sftt-transfer-realized-bound}
\end{align}

Taking expectation over the learner and feedback-oracle randomness, and then taking the supremum over \(B\in\mathrm{Adv}\), yields
\begin{align}
\mathcal{DR}_{\alpha,\mathrm{Adv}}^{
T,\mathtt{SFTT}(\mathcal B)
}
\left(
\widetilde v_{1:T}
\right)
&\le
MDKQ
+
L
\sup_{B\in\mathrm{Adv}}
\mathbb E
\left[
\sum_{q=1}^Q
\left(
\alpha\bar f_q(v_q)-\bar f_q(w_q)
\right)
\right].
\label{eq:sftt-transfer-before-induced-adversary}
\end{align}

For every realized adversary \(B\in\mathrm{Adv}\), the averaged rewards \(\bar f_{1:Q}\), together with the delayed completed-feedback packets passed to \(\mathcal B\), define an induced \(Q\)-round interaction belonging to \(\mathrm{Adv}^{\mathrm{blk}}_L\). Moreover, \(w_q\) is precisely the action played by \(\mathcal B\) at effective round \(q\). Therefore, by the definition of the block-level dynamic regret,
\begin{align}
\sup_{B\in\mathrm{Adv}}
\mathbb E
\left[
\sum_{q=1}^Q
\left(
\alpha\bar f_q(v_q)-\bar f_q(w_q)
\right)
\right]
&\le
\mathcal{DR}_{\alpha,\mathrm{Adv}^{\mathrm{blk}}_L}^{Q,\mathcal B}
\left(
v_{1:Q}
\right).
\end{align}
Combining this inequality with \eqref{eq:sftt-transfer-before-induced-adversary} gives
\[
\mathcal{DR}_{\alpha,\mathrm{Adv}}^{
T,\mathtt{SFTT}(\mathcal B)
}
\left(
\widetilde v_{1:T}
\right)
\le
MDKQ
+
L\,
\mathcal{DR}_{\alpha,\mathrm{Adv}^{\mathrm{blk}}_L}^{Q,\mathcal B}
\left(
v_{1:Q}
\right),
\]
which proves \eqref{eq:delayed-sftt-transfer}.
\end{proof}

\section{{Proofs of the Semi-Bandit Rates in Table~\ref{tab:semi-bandit-positioning-unified}}}
\label{sec:proofs-delayed-semibandit-corollaries1}

For a non-direct upper-linearizable class, let
\begin{equation}
\label{eq:sftt-dolil-composition}
\mathcal B
:=
\mathtt{DOLIL}(\mathcal A),
\qquad
\mathcal S
:=
\mathtt{SFTT}(\mathcal B).
\end{equation}
At effective round \(q\), \(\mathcal B\) selects an internal point \(z_q\in{\mathcal X}\), plays
\[
w_q
:=
h(z_q){\in\mathcal K},
\]
and constructs its surrogate using at most \(K\) non-adaptive first-order queries{ at points of \(\mathcal K\)}. If fewer than \(K\) queries are needed, the query routine is padded with dummy queries whose feedback is discarded, so that exactly \(K\) query rounds are used in every block.

Define the block-averaged surrogate by
\begin{equation}
\label{eq:block-average-surrogate}
\bar s_q(z)
:=
\frac{1}{L}
\sum_{t\in B_q}g(f_t,z),
\qquad
z\in{\mathcal X}.
\end{equation}
Averaging the upper-linearization inequality over \(B_q\) gives, for every \(v,z\in{\mathcal X}\),
\begin{align}
\alpha\bar f_q(v)-\bar f_q(h(z))
&=
\frac{1}{L}
\sum_{t\in B_q}
\left(
\alpha f_t(v)-f_t(h(z))
\right)
\nonumber\\
&\le
\frac{\beta}{L}
\sum_{t\in B_q}
\left\langle
g(f_t,z),
v-z
\right\rangle
\nonumber\\
&=
\beta
\left\langle
\bar s_q(z),
v-z
\right\rangle.
\label{eq:block-average-upper-linearization}
\end{align}

{Let \(\mathcal H_q\) denote the history at the beginning of block \(q\), before its query permutation and its auxiliary query randomness are drawn.} Suppose that the feedback collected in block \(q\) can be combined into a vector \(\widehat s_q\) satisfying
\begin{equation}
\label{eq:sftt-compatible-surrogate}
\mathbb E
\left[
\widehat s_q
\mid
\mathcal H_q
\right]
=
\bar s_q(z_q),
\qquad
\|\widehat s_q\|_2
\le
G_{\mathrm{sb}}
\quad
\text{almost surely},
\end{equation}
{Fix \(v_{1:Q}\in\mathcal X^Q\). Since \(z_q\) is determined by \(\mathcal H_q\), the vector \(v_q-z_q\) is \(\mathcal H_q\)-measurable.} It then follows from \eqref{eq:block-average-upper-linearization} that
\begin{align}
\alpha\bar f_q(v_q)-\bar f_q(h(z_q))
&\le
\beta
\left\langle
\bar s_q(z_q),
v_q-z_q
\right\rangle
\nonumber\\
&=
\beta
\mathbb E
\left[
\left\langle
\widehat s_q,
v_q-z_q
\right\rangle
\middle|
\mathcal H_q
\right].
\label{eq:expected-block-upper-linearization}
\end{align}

\subsection{Induced Block-Level Delay Process}

The feedback packet associated with block \(q\) is complete at physical round
\begin{equation}
\label{eq:block-feedback-completion-time}
r_q^{\mathrm{cmp}}
:=
\max_{i\in[K]}
\left\{
\tau_{q,i}+d_{\tau_{q,i}}
\right\}.
\end{equation}
Define its block-arrival index, induced block-level delay, total block-level delay, and maximum block-level delay by
\begin{equation}
\label{eq:block-delay-definitions}
a_q
:=
\left\lceil
\frac{r_q^{\mathrm{cmp}}}{L}
\right\rceil,
\qquad
d_q^{\mathrm{blk}}
:=
a_q-q,
\qquad
d_{\mathrm{tot}}^{\mathrm{blk}}
:=
\sum_{q=1}^Qd_q^{\mathrm{blk}},
\qquad
d_{\max}^{\mathrm{blk}}
:=
\max_{q\in[Q]}d_q^{\mathrm{blk}}.
\end{equation}
Because \(\tau_{q,i}\in B_q\) and all original feedback arrives by the end of round \(T\),
\[
0
\le
d_q^{\mathrm{blk}}
\le
Q-q,
\qquad
q\in[Q].
\]
Thus, the induced process satisfies the same delay convention as the original \(T\)-round process.

For every \(a\in[Q]\), define
\begin{equation}
\label{eq:block-feedback-arrival-sets}
F_a^{\mathrm{blk}}
:=
\left\{
q\in[Q]:
q+d_q^{\mathrm{blk}}=a
\right\}.
\end{equation}
Let
\[
c_1^{\mathrm{blk}},
\ldots,
c_Q^{\mathrm{blk}}
\]
be the order in which the completed block-feedback packets are processed, with ties resolved by increasing original block index. Define the block-level real-to-virtual index map and virtual lag by
\begin{equation}
\label{eq:block-real-to-virtual-and-lag}
m^{\mathrm{blk}}(a)
:=
1+
\sum_{\ell=1}^{a-1}
\left|
F_\ell^{\mathrm{blk}}
\right|,
\qquad
\lambda_n^{\mathrm{blk}}
:=
n-
m^{\mathrm{blk}}
\left(
c_n^{\mathrm{blk}}
\right).
\end{equation}
Applying Lemma~\ref{lem:lag-sum} to the induced \(Q\)-round delay process gives
\begin{equation}
\label{eq:block-lag-sum}
\sum_{n=1}^Q
\lambda_n^{\mathrm{blk}}
=
d_{\mathrm{tot}}^{\mathrm{blk}}.
\end{equation}

For \(v_{1:Q}\in{\mathcal X^Q}\), define the block-level comparator-arrival drift by
\begin{equation}
\label{eq:block-comparator-arrival-drift}
C_Q
\left(
v_{1:Q};
c_{1:Q}^{\mathrm{blk}}
\right)
:=
\sum_{n=1}^Q
\left\|
v_n-v_{c_n^{\mathrm{blk}}}
\right\|_2.
\end{equation}

\subsection{Delayed \(\mathtt{SFTT}\)--\(\mathtt{DOLIL}\) Transfer}

{Applying Theorem~\ref{thm:delayed-sftt-transfer} with $\mathcal B=\mathtt{DOLIL}(\mathtt{OGA})$ and bounding the block-level regret of $\mathtt{DOLIL}(\mathtt{OGA})$ gives the following transfer.}

\begin{corollary}
\label{cor:delayed-sftt-dolil-oga-transfer}
Suppose that the assumptions of Theorem~\ref{thm:delayed-sftt-transfer} hold{, that the auxiliary query randomness is drawn after the rewards and delays are fixed, and that the block estimator \(\widehat s_q\) satisfies \eqref{eq:sftt-compatible-surrogate}}. Then, for every \(v_{1:Q}\in{\mathcal X^Q}\) and every \(\eta>0\),
\begin{equation}
\label{eq:delayed-sftt-dolil-oga-transfer}
\begin{aligned}
\mathcal{DR}_{\alpha,\mathrm{Adv}}^{
T,\mathtt{SFTT}(\mathtt{DOLIL}(\mathtt{OGA}))
}
(\widetilde v_{1:T})
&\le
MDKQ
+
\beta L
\sup_{B\in\mathrm{Adv}^{\mathrm{blk}}_L}
\mathbb E\Bigg[
\frac{D^2}{2\eta}
+
\frac{D}{\eta}P_Q(v_{1:Q})
\\
&\hspace{30mm}
+
\eta G_{\mathrm{sb}}^2
\left(
\frac{Q}{2}
+
d_{\mathrm{tot}}^{\mathrm{blk}}
\right)
+
G_{\mathrm{sb}}
C_Q
\left(
v_{1:Q};
c_{1:Q}^{\mathrm{blk}}
\right)
\Bigg].
\end{aligned}
\end{equation}
\end{corollary}

\begin{proof}
Fix \(v_{1:Q}\in{\mathcal X^Q}\) and \(\eta>0\). Applying Theorem~\ref{thm:delayed-sftt-transfer} with
\[
\mathcal B
=
\mathtt{DOLIL}(\mathtt{OGA})
\]
gives
\begin{equation}
\label{eq:proof-sftt-dolil-transfer-start}
\mathcal{DR}_{\alpha,\mathrm{Adv}}^{
T,\mathtt{SFTT}(\mathtt{DOLIL}(\mathtt{OGA}))
}
(\widetilde v_{1:T})
\le
MDKQ
+
L\,
\mathcal{DR}_{\alpha,\mathrm{Adv}^{\mathrm{blk}}_L}^{
Q,\mathtt{DOLIL}(\mathtt{OGA})
}
(v_{1:Q}).
\end{equation}

It remains to bound the block-level dynamic regret. Fix an arbitrary realized block-level adversary
\[
B
\in
\mathrm{Adv}^{\mathrm{blk}}_L.
\]
Summing \eqref{eq:expected-block-upper-linearization} over \(q\in[Q]\) and applying the tower property gives
\begin{align}
&
\mathbb E
\left[
\sum_{q=1}^Q
\left(
\alpha\bar f_q(v_q)-\bar f_q(h(z_q))
\right)
\right]
\le
\beta
\mathbb E
\left[
\sum_{q=1}^Q
\left\langle
\widehat s_q,
v_q-z_q
\right\rangle
\right].
\label{eq:proof-sftt-expected-linearization-sum}
\end{align}

{The block-level base algorithm is projected \(\mathtt{OGA}\) on \(\mathcal X\). It processes \(\widehat s_1,\ldots,\widehat s_Q\) in the block arrival order \(c_{1:Q}^{\mathrm{blk}}\), and \(z_q=y_{m^{\mathrm{blk}}(q)}\) with \(m^{\mathrm{blk}}\) from \eqref{eq:block-real-to-virtual-and-lag}. Moreover, \(\|\widehat s_q\|_2\le G_{\mathrm{sb}}\) by \eqref{eq:sftt-compatible-surrogate}. Lemma~\ref{lem:delayed-oga}(c), applied to the induced \(Q\)-round delay process with \(q_q=\widehat s_q\) and \(G=G_{\mathrm{sb}}\), therefore gives, for every realization,
\begin{equation}
\label{eq:proof-sftt-block-realized}
\sum_{q=1}^Q
\left\langle
\widehat s_q,
v_q-z_q
\right\rangle
\le
\frac{D^2}{2\eta}
+
\frac{D}{\eta}P_Q(v_{1:Q})
+
\eta G_{\mathrm{sb}}^2
\left(
\frac{Q}{2}
+
d_{\mathrm{tot}}^{\mathrm{blk}}
\right)
+
G_{\mathrm{sb}}
C_Q
\left(
v_{1:Q};
c_{1:Q}^{\mathrm{blk}}
\right).
\end{equation}
Taking expectations in \eqref{eq:proof-sftt-block-realized} and substituting into \eqref{eq:proof-sftt-expected-linearization-sum} gives}
\begin{align}
&
\mathbb E
\left[
\sum_{q=1}^Q
\left(
\alpha\bar f_q(v_q)-\bar f_q(h(z_q))
\right)
\right]
\le
\beta
\mathbb E
\Bigg[
\frac{D^2}{2\eta}
+
\frac{D}{\eta}P_Q(v_{1:Q})
+
\eta G_{\mathrm{sb}}^2
\left(
\frac{Q}{2}
+
d_{\mathrm{tot}}^{\mathrm{blk}}
\right)
+
G_{\mathrm{sb}}
C_Q
\left(
v_{1:Q};
c_{1:Q}^{\mathrm{blk}}
\right)
\Bigg].
\end{align}
Taking the supremum over \(B\in\mathrm{Adv}^{\mathrm{blk}}_L\) yields
\begin{align}
&
\mathcal{DR}_{\alpha,\mathrm{Adv}^{\mathrm{blk}}_L}^{
Q,\mathtt{DOLIL}(\mathtt{OGA})
}
(v_{1:Q})
\le
\beta
\sup_{B\in\mathrm{Adv}^{\mathrm{blk}}_L}
\mathbb E
\Bigg[
\frac{D^2}{2\eta}
+
\frac{D}{\eta}P_Q(v_{1:Q})
+
\eta G_{\mathrm{sb}}^2
\left(
\frac{Q}{2}
+
d_{\mathrm{tot}}^{\mathrm{blk}}
\right)
+
G_{\mathrm{sb}}
C_Q
\left(
v_{1:Q};
c_{1:Q}^{\mathrm{blk}}
\right)
\Bigg].
\label{eq:proof-block-level-dolil-oga-bound}
\end{align}
Substituting \eqref{eq:proof-block-level-dolil-oga-bound} into \eqref{eq:proof-sftt-dolil-transfer-start} proves \eqref{eq:delayed-sftt-dolil-oga-transfer}.
\end{proof}

\subsection{Original to Block Delay Conversion}

{The block-level delays are controlled by the original delays as follows.}

\begin{lemma}[Original-to-block delay conversion]
\label{lem:real-delay-to-block-delay}
Under Algorithm~\ref{alg:delayed-sftt-generic},
\begin{equation}
\label{eq:real-delay-to-block-delay}
\mathbb E
\left[
d_{\mathrm{tot}}^{\mathrm{blk}}
\right]
\le
Q
+
\frac{K d_{\mathrm{tot}}}{L^2}.
\end{equation}
Moreover, almost surely,
\begin{equation}
\label{eq:real-max-delay-to-block-delay}
d_{\max}^{\mathrm{blk}}
\le
\left\lceil
\frac{d_{\max}}{L}
\right\rceil.
\end{equation}
\end{lemma}

\begin{proof}
Fix \(q\in[Q]\). By \eqref{eq:block-feedback-completion-time} and \eqref{eq:block-delay-definitions},
\begin{align}
d_q^{\mathrm{blk}}
&=
\left\lceil
\frac{r_q^{\mathrm{cmp}}}{L}
\right\rceil-q
\nonumber\\
&=
\max_{i\in[K]}
\left\{
\left\lceil
\frac{\tau_{q,i}+d_{\tau_{q,i}}}{L}
\right\rceil-q
\right\}.
\label{eq:block-delay-max-representation}
\end{align}
Since \(\tau_{q,i}\in B_q\), we have \(\tau_{q,i}\le qL\). Therefore, using \(\lceil x\rceil\le x+1\),
\begin{align}
\left\lceil
\frac{\tau_{q,i}+d_{\tau_{q,i}}}{L}
\right\rceil-q
&\le
\frac{\tau_{q,i}+d_{\tau_{q,i}}}{L}
+1-q
\nonumber\\
&\le
1+
\frac{d_{\tau_{q,i}}}{L}.
\end{align}
It follows that
\begin{align}
d_q^{\mathrm{blk}}
&\le
1+
\frac{1}{L}
\max_{i\in[K]}
d_{\tau_{q,i}}
\nonumber\\
&\le
1+
\frac{1}{L}
\sum_{i=1}^K
d_{\tau_{q,i}}.
\label{eq:block-delay-sum-bound}
\end{align}

Because \((\tau_{q,1},\ldots,\tau_{q,L})\) is a uniformly random permutation of \(B_q\), every \(\tau_{q,i}\) is marginally uniform over \(B_q\). Hence,
\begin{align}
\mathbb E
\left[
\sum_{i=1}^K
d_{\tau_{q,i}}
\right]
&=
\sum_{i=1}^K
\mathbb E
\left[
d_{\tau_{q,i}}
\right]
\nonumber\\
&=
\frac{K}{L}
\sum_{t\in B_q}
d_t.
\label{eq:expected-block-query-delays}
\end{align}
Taking expectation in \eqref{eq:block-delay-sum-bound} gives
\[
\mathbb E
\left[
d_q^{\mathrm{blk}}
\right]
\le
1+
\frac{K}{L^2}
\sum_{t\in B_q}
d_t.
\]
Summing over \(q\in[Q]\) gives
\begin{align}
\mathbb E
\left[
d_{\mathrm{tot}}^{\mathrm{blk}}
\right]
&=
\sum_{q=1}^Q
\mathbb E
\left[
d_q^{\mathrm{blk}}
\right]
\nonumber\\
&\le
Q+
\frac{K}{L^2}
\sum_{q=1}^Q
\sum_{t\in B_q}
d_t
\nonumber\\
&=
Q+
\frac{K d_{\mathrm{tot}}}{L^2},
\end{align}
which proves \eqref{eq:real-delay-to-block-delay}.

For the maximum delay, write
\[
\tau_{q,i}
=
(q-1)L+\rho_{q,i},
\qquad
\rho_{q,i}\in[L].
\]
Then
\begin{align}
\left\lceil
\frac{\tau_{q,i}+d_{\tau_{q,i}}}{L}
\right\rceil-q
&=
\left\lceil
\frac{\rho_{q,i}+d_{\tau_{q,i}}}{L}
\right\rceil-1
\nonumber\\
&\le
\left\lceil
\frac{d_{\tau_{q,i}}}{L}
\right\rceil
\nonumber\\
&\le
\left\lceil
\frac{d_{\max}}{L}
\right\rceil.
\end{align}
Applying this bound to \eqref{eq:block-delay-max-representation} yields
\[
d_q^{\mathrm{blk}}
\le
\left\lceil
\frac{d_{\max}}{L}
\right\rceil
\]
for every \(q\in[Q]\). Taking the maximum over \(q\in[Q]\) proves \eqref{eq:real-max-delay-to-block-delay}.
\end{proof}

\subsection{Static Regret}

For a constant block-level comparator, both
\[
P_Q(v_{1:Q})
\quad\text{and}\quad
C_Q(v_{1:Q};c_{1:Q}^{\mathrm{blk}})
\]
vanish.

\begin{corollary}[Non-direct static regret under delayed semi-bandit feedback]
\label{cor:delayed-sftt-dolil-static}
Suppose that the assumptions of Corollary~\ref{cor:delayed-sftt-dolil-oga-transfer} hold and that \(K\) is independent of \(T\). {Let \(\Delta_\star\ge d_{\mathrm{tot}}(B)\) for every \(B\in\mathrm{Adv}\). Choose the block length \(L:=\max\{K+1,\lceil T^{1/3}\rceil\}\) and the stepsize
\begin{equation}
\label{eq:proof-static-sftt-stepsize}
\eta
=
\frac{D}{
G_{\mathrm{sb}}
\sqrt{
3Q+2K\Delta_\star/L^2
}
}.
\end{equation}
Then}
\begin{equation}
\label{eq:delayed-sftt-static-dtot}
\mathcal R_{\alpha,\mathrm{Adv}}^{
T,\mathtt{SFTT}(\mathtt{DOLIL}(\mathtt{OGA}))
}
=
O\!\left(
T^{2/3}
+
\sqrt{{\Delta_\star}}
\right).
\end{equation}
\end{corollary}

\begin{proof}
{Fix a realized adversary \(B\in\mathrm{Adv}\). The rewards and delays of \(B\) are fixed before the block permutations and the auxiliary query randomness are drawn. Since \(\mathcal X\) is compact and each \(f_t\) is continuous, there is \(u^\star\in\arg\max_{u\in\mathcal X}\sum_{t=1}^Tf_t(u)\), and \(u^\star\) does not depend on the learner's randomness. By \eqref{eq:static-benchmark-X}, \(\sum_{t=1}^Tf_t(u^\star)=\max_{u\in\mathcal K}\sum_{t=1}^Tf_t(u)\). Define}
\[
v_1=\cdots=v_Q=u^\star.
\]
Its block-constant lift is
\[
\widetilde v_{1:T}
=
(u^\star,\ldots,u^\star)
\in
\mathcal K_\star^T.
\]
Moreover,
\[
P_Q(v_{1:Q})
=
0,
\qquad
C_Q
\left(
v_{1:Q};
c_{1:Q}^{\mathrm{blk}}
\right)
=
0.
\]

{Since the rewards of \(B\) are fixed and \(u^\star\) attains the maximum over \(\mathcal K\), the static regret against \(B\) equals \(\mathcal{DR}_{\alpha,B}^{T,\mathtt{SFTT}(\mathtt{DOLIL}(\mathtt{OGA}))}(\widetilde v_{1:T})\).} Applying Corollary~\ref{cor:delayed-sftt-dolil-oga-transfer} {with \(\mathrm{Adv}=\{B\}\)} gives
\begin{align}
\mathcal R_{\alpha,{B}}^{
T,\mathtt{SFTT}(\mathtt{DOLIL}(\mathtt{OGA}))
}
&\le
MDKQ
+
\beta L
\left[
\frac{D^2}{2\eta}
+
\eta G_{\mathrm{sb}}^2
\left(
\frac{Q}{2}
+
\mathbb E
\left[
d_{\mathrm{tot}}^{\mathrm{blk}}
\right]
\right)
\right].
\label{eq:proof-static-sftt-pre-delay}
\end{align}
{By Lemma~\ref{lem:real-delay-to-block-delay} and \(d_{\mathrm{tot}}(B)\le\Delta_\star\),
\[
\mathbb E
\left[
d_{\mathrm{tot}}^{\mathrm{blk}}
\right]
\le
Q+
\frac{K d_{\mathrm{tot}}(B)}{L^2}
\le
Q+
\frac{K\Delta_\star}{L^2}.
\]
Therefore,}
\begin{align}
\mathcal R_{\alpha,{B}}^{
T,\mathtt{SFTT}(\mathtt{DOLIL}(\mathtt{OGA}))
}
&\le
MDKQ
+
\beta L
\left[
\frac{D^2}{2\eta}
+
\frac{\eta G_{\mathrm{sb}}^2}{2}
\left(
3Q+
\frac{2K{\Delta_\star}}{L^2}
\right)
\right].
\label{eq:proof-static-sftt-pre-stepsize}
\end{align}
{With the stepsize \eqref{eq:proof-static-sftt-stepsize}, each of the two terms in the brackets equals \(\tfrac12DG_{\mathrm{sb}}\sqrt{3Q+2K\Delta_\star/L^2}\). Using \(Q=T/L\), we obtain}
\begin{align}
\mathcal R_{\alpha,{B}}^{
T,\mathtt{SFTT}(\mathtt{DOLIL}(\mathtt{OGA}))
}
&\le
MDKQ
+
\beta D G_{\mathrm{sb}}L
\sqrt{
3Q+
\frac{2K{\Delta_\star}}{L^2}
}
\nonumber\\
&=
\frac{MDKT}{L}
+
\beta D G_{\mathrm{sb}}
\sqrt{
3LT+2K{\Delta_\star}
}.
\label{eq:proof-static-sftt-explicit}
\end{align}
{The right-hand side does not depend on \(B\), so the same bound holds after taking the supremum over \(B\in\mathrm{Adv}\).

It remains to insert the block length. Since \(T\ge1\) and \(K\) is independent of \(T\), \(L=\max\{K+1,\lceil T^{1/3}\rceil\}\) satisfies \(T^{1/3}\le L\le(K+2)T^{1/3}\). Hence \(T/L\le T^{2/3}\) and \(\sqrt{3LT}\le\sqrt{3(K+2)}\,T^{2/3}\). Using \(\sqrt{x+y}\le\sqrt x+\sqrt y\) in \eqref{eq:proof-static-sftt-explicit} gives}
\[
\mathcal R_{\alpha,\mathrm{Adv}}^{
T,\mathtt{SFTT}(\mathtt{DOLIL}(\mathtt{OGA}))
}
\le
{MDKT^{2/3}
+
\beta DG_{\mathrm{sb}}
\left(
\sqrt{3(K+2)}\,T^{2/3}
+
\sqrt{2K\Delta_\star}
\right)},
\]
which proves \eqref{eq:delayed-sftt-static-dtot}.
\end{proof}

\subsection{Dynamic Regret}

For \(u_{1:T}\in{\mathcal X^T}\), define the block-level comparator sequence and the within-block variation by
\begin{equation}
\label{eq:block-comparator-and-variation}
v_q
:=
u_{(q-1)L+1},
\qquad
\mathcal V_L(u_{1:T})
:=
\sum_{q=1}^Q
\sum_{t\in B_q}
\|u_t-v_q\|_2.
\end{equation}
For \(t\in B_q\), the triangle inequality gives
\[
\|u_t-v_q\|_2
\le
\sum_{i=(q-1)L+1}^{t-1}
\|u_{i+1}-u_i\|_2.
\]
Summing over \(t\in B_q\) and then over \(q\in[Q]\) yields
\[
\mathcal V_L(u_{1:T})
\le
L P_T(u_{1:T}).
\]
Moreover, for every \(q\in[Q-1]\),
\[
\|v_{q+1}-v_q\|_2
\le
\sum_{i=(q-1)L+1}^{qL}
\|u_{i+1}-u_i\|_2.
\]
The corresponding index intervals are disjoint, and therefore
\begin{equation}
\label{eq:within-block-variation-bounds}
\mathcal V_L(u_{1:T})
\le
L P_T(u_{1:T}),
\qquad
P_Q(v_{1:Q})
\le
P_T(u_{1:T}).
\end{equation}

Since every \(f_t\) is \(M\)-Lipschitz,
\begin{align}
\alpha\sum_{t=1}^T f_t(u_t)
-
\sum_{t=1}^T f_t(x_t)
&=
\alpha\sum_{t=1}^T f_t(\widetilde v_t)
-
\sum_{t=1}^T f_t(x_t)
+
\alpha
\sum_{t=1}^T
\left(
f_t(u_t)-f_t(\widetilde v_t)
\right)
\nonumber\\
&\le
\alpha\sum_{t=1}^T f_t(\widetilde v_t)
-
\sum_{t=1}^T f_t(x_t)
+
\alpha M\mathcal V_L(u_{1:T}).
\end{align}
Taking expectation and the supremum over the adversary gives
\begin{equation}
\label{eq:original-to-block-comparator-regret}
\begin{aligned}
\mathcal{DR}_{\alpha,\mathrm{Adv}}^{
T,\mathtt{SFTT}(\mathtt{DOLIL}(\mathtt{OGA}))
}
(u_{1:T})
&\le
\mathcal{DR}_{\alpha,\mathrm{Adv}}^{
T,\mathtt{SFTT}(\mathtt{DOLIL}(\mathtt{OGA}))
}
(\widetilde v_{1:T})
+
\alpha M\mathcal V_L(u_{1:T}).
\end{aligned}
\end{equation}

{Tuning the block length and the stepsize to the path-length and delay budgets gives the following dynamic rates.}

\begin{corollary}[Non-direct dynamic regret under delayed semi-bandit feedback]
\label{cor:delayed-sftt-dolil-dynamic}
Suppose that the assumptions of Corollary~\ref{cor:delayed-sftt-dolil-oga-transfer} hold and that \(K\) is independent of \(T\). {Let \(\Delta_\star\ge d_{\mathrm{tot}}(B)\) for every \(B\in\mathrm{Adv}\), let \(P_\star\in[0,D(T-1)]\), and write \(\Lambda_\star:=1+P_\star\). Choose the block length and the stepsize
\begin{equation}
\label{eq:sftt-dynamic-block-length}
L
:=
\max\left\{K+1,\ \left\lceil\left(\frac{T}{\Lambda_\star}\right)^{1/3}\right\rceil\right\},
\qquad
\eta
:=
\frac{\sqrt{D^2+2DP_\star}}{G_{\mathrm{sb}}\sqrt{3Q+2K\Delta_\star/L^2}}.
\end{equation}
Then, for every \(u_{1:T}\in\mathcal X^T\) with \(P_T(u_{1:T})\le P_\star\),}
\begin{equation}
\label{eq:delayed-sftt-dynamic}
\mathcal{DR}_{\alpha,\mathrm{Adv}}^{
T,\mathtt{SFTT}(\mathtt{DOLIL}(\mathtt{OGA}))
}
(u_{1:T})
=
{O\!\left(
T^{2/3}\Lambda_\star^{1/3}
+
\sqrt{\Delta_\star\Lambda_\star}
+
\min\bigl\{T,\,d_{\max}P_T(u_{1:T})\bigr\}
\right)}.
\end{equation}
If the induced block-level feedback arrives in order, that is,
\[
c_n^{\mathrm{blk}}
=
n,
\qquad
n\in[Q],
\]
then
\begin{equation}
\label{eq:delayed-sftt-dynamic-inorder}
\mathcal{DR}_{\alpha,\mathrm{Adv}}^{
T,\mathtt{SFTT}(\mathtt{DOLIL}(\mathtt{OGA}))
}
(u_{1:T})
=
{O\!\left(
T^{2/3}\Lambda_\star^{1/3}
+
\sqrt{\Delta_\star\Lambda_\star}
\right)}.
\end{equation}
\end{corollary}

\begin{proof}
{Fix \(u_{1:T}\in\mathcal X^T\) with \(P_T(u_{1:T})\le P_\star\), and let \(v_{1:Q}\) be defined by \eqref{eq:block-comparator-and-variation}. Write \(P_Q:=P_Q(v_{1:Q})\). By \eqref{eq:within-block-variation-bounds},
\begin{equation}
\label{eq:proof-dynamic-sftt-path-chain}
P_Q
\le
P_T(u_{1:T})
\le
P_\star.
\end{equation}
By \eqref{eq:original-to-block-comparator-regret} and \eqref{eq:within-block-variation-bounds},
\begin{equation}
\label{eq:proof-dynamic-original-to-lift}
\mathcal{DR}_{\alpha,\mathrm{Adv}}^{
T,\mathtt{SFTT}(\mathtt{DOLIL}(\mathtt{OGA}))
}
(u_{1:T})
\le
\mathcal{DR}_{\alpha,\mathrm{Adv}}^{
T,\mathtt{SFTT}(\mathtt{DOLIL}(\mathtt{OGA}))
}
(\widetilde v_{1:T})
+
\alpha ML P_T(u_{1:T}).
\end{equation}
Corollary~\ref{cor:delayed-sftt-dolil-oga-transfer}, Lemma~\ref{lem:real-delay-to-block-delay}, and \(d_{\mathrm{tot}}(B)\le\Delta_\star\) give
\begin{align}
\mathcal{DR}_{\alpha,\mathrm{Adv}}^{
T,\mathtt{SFTT}(\mathtt{DOLIL}(\mathtt{OGA}))
}
(\widetilde v_{1:T})
&\le
MDKQ
+
\beta L
\left[
\frac{D^2+2DP_Q}{2\eta}
+
\frac{\eta G_{\mathrm{sb}}^2}{2}
\left(
3Q+
\frac{2K\Delta_\star}{L^2}
\right)
\right]
\nonumber\\
&\qquad+
\beta L G_{\mathrm{sb}}
\sup_{B\in\mathrm{Adv}^{\mathrm{blk}}_L}
\mathbb E
\left[
C_Q
\left(
v_{1:Q};
c_{1:Q}^{\mathrm{blk}}
\right)
\right].
\label{eq:proof-dynamic-sftt-pre-stepsize}
\end{align}
By \eqref{eq:proof-dynamic-sftt-path-chain}, \(D^2+2DP_Q\le D^2+2DP_\star\). With the stepsize in \eqref{eq:sftt-dynamic-block-length}, each of the terms \((D^2+2DP_\star)/(2\eta)\) and \(\tfrac12\eta G_{\mathrm{sb}}^2(3Q+2K\Delta_\star/L^2)\) equals \(\tfrac12G_{\mathrm{sb}}\sqrt{(D^2+2DP_\star)(3Q+2K\Delta_\star/L^2)}\). Multiplying by \(L\) and using \(LQ=T\), we obtain
\begin{equation}
\label{eq:proof-dynamic-optimized-base}
L
\left[
\frac{D^2+2DP_Q}{2\eta}
+
\frac{\eta G_{\mathrm{sb}}^2}{2}
\left(
3Q+
\frac{2K\Delta_\star}{L^2}
\right)
\right]
\le
G_{\mathrm{sb}}
\sqrt{
\left(
D^2+2DP_\star
\right)
\left(
3LT+2K\Delta_\star
\right)
}.
\end{equation}

We next bound the comparator-arrival term. Lemma~\ref{lem:comparator-arrival-drift-dmax}, applied to the induced \(Q\)-round delay process, gives
\[
C_Q
\left(
v_{1:Q};
c_{1:Q}^{\mathrm{blk}}
\right)
\le
\min\bigl\{DQ,\ 2d_{\max}^{\mathrm{blk}}P_Q\bigr\},
\]
because at most \(Q\) block indices are out of order. By Lemma~\ref{lem:real-delay-to-block-delay}, almost surely,
\[
d_{\max}^{\mathrm{blk}}
\le
\left\lceil
\frac{d_{\max}}{L}
\right\rceil
\le
1+
\frac{d_{\max}}{L}.
\]
Multiplying the bound on \(C_Q\) by \(L\) and using \(LQ=T\) and \eqref{eq:proof-dynamic-sftt-path-chain}, we obtain, almost surely,
\begin{equation}
\label{eq:proof-dynamic-block-arrival-bound}
L\,
C_Q
\left(
v_{1:Q};
c_{1:Q}^{\mathrm{blk}}
\right)
\le
\min\bigl\{DT,\ 2(L+d_{\max})P_T(u_{1:T})\bigr\}
\le
2LP_T(u_{1:T})
+
\min\bigl\{DT,\ 2d_{\max}P_T(u_{1:T})\bigr\}.
\end{equation}
The second inequality uses \(\min\{x,y+z\}\le y+\min\{x,z\}\) for \(x,y,z\ge0\).

Combining \eqref{eq:proof-dynamic-original-to-lift}, \eqref{eq:proof-dynamic-sftt-pre-stepsize}, \eqref{eq:proof-dynamic-optimized-base}, and \eqref{eq:proof-dynamic-block-arrival-bound}, and using \(MDKQ=MDKT/L\) and \(P_T(u_{1:T})\le P_\star\le\Lambda_\star\), gives
\begin{align}
\mathcal{DR}_{\alpha,\mathrm{Adv}}^{
T,\mathtt{SFTT}(\mathtt{DOLIL}(\mathtt{OGA}))
}
(u_{1:T})
&\le
\bigl(\alpha M+2\beta G_{\mathrm{sb}}\bigr)L\Lambda_\star
+
\frac{MDKT}{L}
+
\beta G_{\mathrm{sb}}
\sqrt{
\left(
D^2+2D P_\star
\right)
\left(
3LT+2K\Delta_\star
\right)
}
\nonumber\\
&\qquad+
\beta G_{\mathrm{sb}}
\min\bigl\{DT,\ 2d_{\max}P_T(u_{1:T})\bigr\}.
\label{eq:proof-dynamic-sftt-explicit}
\end{align}

We now insert the block length. Write
\[
L_0
:=
\left(\frac{T}{\Lambda_\star}\right)^{1/3},
\qquad
D_1
:=
\max\{1,D\},
\qquad
D_2
:=
\max\{D^2,2D\}.
\]
Since \(P_\star\le D(T-1)\), we have \(\Lambda_\star\le D_1T\). Consequently \(L_0\ge D_1^{-1/3}\), that is, \(1\le D_1^{1/3}L_0\). The block length therefore satisfies
\begin{equation}
\label{eq:proof-dynamic-sftt-L-range}
L_0
\le
L
\le
K+2+L_0
\le
c_KL_0,
\qquad
c_K
:=
(K+2)D_1^{1/3}+1.
\end{equation}
We bound the terms of \eqref{eq:proof-dynamic-sftt-explicit} one at a time. The lower bound in \eqref{eq:proof-dynamic-sftt-L-range} gives
\[
\frac{T}{L}
\le
\frac{T}{L_0}
=
T^{2/3}\Lambda_\star^{1/3}.
\]
The upper bound in \eqref{eq:proof-dynamic-sftt-L-range}, together with \(\Lambda_\star\le D_1T\), gives
\[
L\Lambda_\star
\le
c_KT^{1/3}\Lambda_\star^{-1/3}\Lambda_\star
=
c_KT^{1/3}\Lambda_\star^{1/3}\Lambda_\star^{1/3}
\le
c_KD_1^{1/3}T^{2/3}\Lambda_\star^{1/3}.
\]
For the square-root term, we use \(D^2+2DP_\star\le D_2\Lambda_\star\) and \(\sqrt{x+y}\le\sqrt x+\sqrt y\). This gives
\[
\sqrt{
\left(
D^2+2D P_\star
\right)
\left(
3LT+2K\Delta_\star
\right)
}
\le
\sqrt{3D_2LT\Lambda_\star}
+
\sqrt{2KD_2\Delta_\star\Lambda_\star}.
\]
By the upper bound in \eqref{eq:proof-dynamic-sftt-L-range}, \(LT\Lambda_\star\le c_KT^{4/3}\Lambda_\star^{2/3}\), and therefore
\[
\sqrt{3D_2LT\Lambda_\star}
\le
\sqrt{3c_KD_2}\,T^{2/3}\Lambda_\star^{1/3}.
\]
For the last term, \(\min\{DT,2d_{\max}P_T(u_{1:T})\}\le\max\{D,2\}\min\{T,d_{\max}P_T(u_{1:T})\}\). Substituting these four bounds into \eqref{eq:proof-dynamic-sftt-explicit} and treating \(K\), \(D\), \(M\), \(\alpha\), \(\beta\), and \(G_{\mathrm{sb}}\) as constants proves \eqref{eq:delayed-sftt-dynamic}.

Finally, suppose that the induced block-level feedback arrives in order. Then \(c_n^{\mathrm{blk}}=n\) for every \(n\in[Q]\), and hence \(C_Q(v_{1:Q};c_{1:Q}^{\mathrm{blk}})=0\). The last term of \eqref{eq:proof-dynamic-sftt-pre-stepsize} therefore vanishes, and \eqref{eq:proof-dynamic-sftt-explicit} holds with \(\alpha M\) in place of \(\alpha M+2\beta G_{\mathrm{sb}}\) and without its last term. The remaining terms are bounded as above, which proves \eqref{eq:delayed-sftt-dynamic-inorder}.}
\end{proof}

\section{Proof of Theorem~\ref{thm:delayed-stb-transfer}}
\label{sec:thm:delayed-stb-transfer}

\begin{algorithm}
\caption{Delayed Semi-bandit To Bandit (\(\mathtt{STB}\))}
\label{alg:delayed-stb-generic}
\begin{algorithmic}[1]
\Require \(\rho\), \(S_\rho\), and delayed semi-bandit algorithm \(\mathcal B\) on \(\mathcal K\)
\For{\(t=1,\ldots,T\)}
    \State Obtain \(z_t\in\mathcal K\) and sample \(v_t\sim\operatorname{Unif}(\mathbb S_0)\)
    \State Play \(x_t\gets S_\rho(z_t)+\rho v_t\)
    \State Receive \(\{f_i(x_i):i\in F_t\}\)
    \For{each \(i\in F_t\)}
        \State Pass \(\widehat g_i\gets\frac{a_\rho k}{\rho}f_i(x_i)v_i\) to \(\mathcal B\)
    \EndFor
\EndFor
\end{algorithmic}
\end{algorithm}

{\begin{proof}
Fix an arbitrary comparator sequence \(u_{1:T}\in\mathcal K^T\) and an arbitrary realized adversary \(B\in\mathrm{Adv}\). By Assumption~\ref{ass:oblivious-delayed-bandit}, the reward functions and delays are fixed before the random perturbations are sampled. At round \(t\), \(\mathtt{STB}\) obtains \(z_t\in\mathcal K\), samples \(v_t\sim\operatorname{Unif}(\mathbb S_0)\), and plays
\[
x_t=S_\rho(z_t)+\rho v_t\in\mathcal K.
\]

For every \(t\in[T]\), adding and subtracting the smoothed rewards at \(u_t\) and \(z_t\) gives
\begin{align}
\alpha f_t(u_t)-f_t(x_t)
&=
\alpha\left(f_t(u_t)-f_t^\rho(u_t)\right)
+
\left(\alpha f_t^\rho(u_t)-f_t^\rho(z_t)\right)
\nonumber\\
&\quad+
\left(f_t^\rho(z_t)-f_t(x_t)\right).
\label{eq:stb-transfer-decomposition}
\end{align}

For every \(x\in\mathcal K\), the points \(S_\rho(x)\) and \(S_\rho(x)+\rho\xi\), \(\xi\in\mathbb B_0\), belong to \(\mathcal K\). Hence Assumption~\ref{ass:bandit-bounded-lipschitz} gives
\begin{align}
\left|f_t(x)-f_t^\rho(x)\right|
&\le
\left|f_t(x)-f_t(S_\rho(x))\right|
+
\mathbb E_{\xi}\left|f_t(S_\rho(x))-f_t(S_\rho(x)+\rho\xi)\right|
\nonumber\\
&\le
M\frac{\rho}{r}\|x-c\|_2
+
M\rho
\le
\left(1+\frac{D}{r}\right)M\rho,
\label{eq:stb-shrinking-error}
\end{align}
where we used \(x-S_\rho(x)=\frac{\rho}{r}(x-c)\) and \(c\in\mathcal K\). Since \(0<\alpha\le1\), applying \eqref{eq:stb-shrinking-error} at \(x=u_t\) yields
\begin{equation}
\alpha\left(f_t(u_t)-f_t^\rho(u_t)\right)
\le
\left(1+\frac{D}{r}\right)M\rho.
\label{eq:stb-comparator-smoothing-error}
\end{equation}

For the played action, the definition of \(f_t^\rho\) and \(\|v_t\|_2=1\) give
\begin{align}
f_t^\rho(z_t)-f_t(x_t)
&\le
\mathbb E_{\xi}\left|f_t(S_\rho(z_t)+\rho\xi)-f_t(S_\rho(z_t))\right|
+
\left|f_t(S_\rho(z_t))-f_t(S_\rho(z_t)+\rho v_t)\right|
\nonumber\\
&\le
2M\rho.
\label{eq:stb-action-smoothing-error}
\end{align}

Combining \eqref{eq:stb-transfer-decomposition}, \eqref{eq:stb-comparator-smoothing-error}, and \eqref{eq:stb-action-smoothing-error}, we obtain
\begin{equation}
\alpha f_t(u_t)-f_t(x_t)
\le
\left(3+\frac{D}{r}\right)M\rho
+
\alpha f_t^\rho(u_t)-f_t^\rho(z_t).
\end{equation}
Summing over \(t\in[T]\) yields the pathwise inequality
\begin{align}
\alpha\sum_{t=1}^T f_t(u_t)
-
\sum_{t=1}^T f_t(x_t)
&\le
\left(3+\frac{D}{r}\right)M\rho T
+
\alpha\sum_{t=1}^T f_t^\rho(u_t)
-
\sum_{t=1}^T f_t^\rho(z_t).
\label{eq:stb-transfer-realized}
\end{align}

Let \(B^\rho\) denote the delayed semi-bandit adversary induced by \(B\), consisting of the smoothed reward sequence \(f_{1:T}^\rho\) on \(\mathcal K\), the original delay sequence, and the estimator feedback \eqref{eq:stb-one-point-estimator}. By Assumption~\ref{ass:oblivious-delayed-bandit} and \eqref{eq:stb-estimator-properties},
\[
\mathbb E\left[\widehat g_t\mid\mathcal H_t\right]
=
\nabla_{\mathcal L_0}f_t^\rho(z_t),
\]
so \(B^\rho\in\mathrm{Adv}^\rho\), and the base algorithm \(\mathcal B\) interacts with \(B^\rho\) exactly as it does inside \(\mathtt{STB}\).

Taking expectation in \eqref{eq:stb-transfer-realized} over the randomness of \(\mathtt{STB}\), the base algorithm \(\mathcal B\), and the feedback oracle gives
\begin{align}
\mathbb E\left[
\alpha\sum_{t=1}^T f_t(u_t)
-
\sum_{t=1}^T f_t(x_t)
\right]
&\le
\left(3+\frac{D}{r}\right)M\rho T
+
\mathbb E\left[
\alpha\sum_{t=1}^T f_t^\rho(u_t)
-
\sum_{t=1}^T f_t^\rho(z_t)
\right]
\nonumber\\
&\le
\left(3+\frac{D}{r}\right)M\rho T
+
\mathcal{DR}_{\alpha,\mathrm{Adv}^\rho}^{T,\mathcal B}
(u_{1:T}),
\end{align}
where the last inequality follows because \(B^\rho\in\mathrm{Adv}^\rho\). Taking the supremum over \(B\in\mathrm{Adv}\) proves \eqref{eq:delayed-stb-transfer}.
\end{proof}
}

\section{{Proofs of the Bandit Rates for FC~2 in Table~\ref{tab:bandit-zo-positioning-drsubmodular}}}
\label{sec:direct-delayed-bandit-corollaries}

\begin{table*}[t]
\centering
{\small
\setlength{\tabcolsep}{3pt}
\begin{tabularx}{\textwidth}{
@{}
p{1.50cm}
p{6.50cm}
p{3.50cm}
X
@{}
}
\toprule
\textbf{Function class(es)}
&
\textbf{Feedback and reduction}
&
\textbf{\(\boldsymbol{\alpha}\)-static regret}
&
\textbf{\(\boldsymbol{\alpha}\)-dynamic regret}
\\
\midrule

FC\,2
&
\makecell[l]{
Bandit, direct
\(\mathtt{STB}(\mathtt{DOLIL}(\mathtt{OGA}))\)
}
&
\(\BandDirStaticRate\)
&
\makecell[l]{
\(\BandDirInRate\) (in-order)
\(\BandDirOutRate\) (general)
}
\\
\midrule

FC\,1,\,3,\,4
&
\makecell[l]{
Bandit, non-direct
\(\mathtt{STB}(\mathtt{SFTT}(\mathtt{DOLIL}(\mathtt{OGA})))\)
}
&
\(\BandNonDirStaticRate\)
&
\makecell[l]{
\(\BandSFTTInRate\) (in-order)
\(\BandSFTTOutRate\) (general)
}
\\
\midrule

{\multirow{2}{*}{FC\,1--4}}
&
\makecell[l]{
Zeroth-order full-information, one-point
\(\mathtt{FOTZO}_{1\mathrm P}\)
}
&
\(\ZOOneStaticRate\)
&
\makecell[l]{
\(\ZOOneInRate\) (in-order)
\(\ZOOneOutRate\) (general)
}
\\
\cmidrule(lr){2-4}

&
\makecell[l]{
Zeroth-order full-information, two-point
\(\mathtt{FOTZO}_{2\mathrm P}\)
}
&
\(\ZOTwoStaticRate\)
&
\makecell[l]{
\(\ZOTwoInRate\) (in-order)
\(\ZOTwoOutRate\) (general)
}
\\
\bottomrule
\end{tabularx}
}

\caption{Delayed bandit and zeroth-order full-information regret guarantees. All reductions use $\mathtt{DOLIL}(\mathtt{OGA})$; the non-direct bandit reduction for FC\,1, FC\,3, and FC\,4 also uses $\mathtt{SFTT}$. The one-point and two-point zeroth-order reductions use one and two value queries per round, respectively. The bandit guarantees are given in Appendices~\ref{sec:direct-delayed-bandit-corollaries} and~\ref{sec:nondirect-delayed-bandit-corollaries}; the zeroth-order guarantees are given in Appendices~\ref{sec:fotzo-dolil-corollaries} and~\ref{app:zo-surrogate-repair}. All results assume oblivious rewards and delays, with parameters tuned to the budgets in Remark~\ref{rem:parameter-knowledge}. Let $\Lambda_T:=1+P_T(u_{1:T})$, $\mathcal D_T:=T^{1/2}((T+d_{\mathrm{tot}})\Lambda_T)^{1/4}$, and $\mathcal B_T:=T^{4/5}\Lambda_T^{1/5}+T^{1/2}(d_{\mathrm{tot}}\Lambda_T)^{1/4}$. The direct bandit and one-point zeroth-order rates are $\BandDirInRate=\ZOOneInRate:=O(\mathcal D_T)$ and $\BandDirOutRate=\ZOOneOutRate:=O(\mathcal D_T+\sqrt{T d_{\max}P_T(u_{1:T})})$. The non-direct bandit rates are $\BandSFTTInRate:=O(\mathcal B_T)$ and $\BandSFTTOutRate:=O(\mathcal B_T+\sqrt{T d_{\max}P_T(u_{1:T})})$. The two-point zeroth-order rates are $\ZOTwoInRate:=O(\mathcal R_T)$ and $\ZOTwoOutRate:=O(\mathcal R_T+\min\{DT,d_{\max}P_T(u_{1:T})\})$, where $\mathcal R_T$ is defined in Table~\ref{tab:positioning-unified}. }
\label{tab:bandit-zo-positioning-drsubmodular}
\end{table*}

{We use the notation of Section~\ref{sec:delayed-bandit}.} Throughout this section, \(\mathcal F\) denotes a differentiable direct DR-submodular subclass such that, for every \(\rho\in(0,r)\), the smoothed class \(\mathcal F^\rho\) is upper-linearizable over {\(\mathcal K\)} with parameters
\[
\left(
\alpha,
\beta,
\operatorname{Id}_{\mathcal K},
g_\rho
\right),
\qquad
g_\rho(f,z)
=
\nabla_{\mathcal L_0}f^\rho(z).
\]
{For FC~2, this follows from the class-preservation argument after Theorem~\ref{thm:delayed-stb-transfer}.} Thus, for every \(f\in\mathcal F\) and {\(u,z\in\mathcal K\)},
\begin{equation}
\label{eq:direct-smoothed-upper-linearization}
\alpha f^\rho(u)-f^\rho(z)
\le
\beta
\left\langle
\nabla_{\mathcal L_0}f^\rho(z),
u-z
\right\rangle.
\end{equation}

Recall that \(k:=\dim(\mathcal L_0)\). The one-point \(\mathtt{STB}\) estimator is
\[
\widehat g_t
:=
{\frac{a_\rho k}{\rho}
f_t\bigl(S_\rho(z_t)+\rho v_t\bigr)v_t},
\qquad
v_t\sim\operatorname{Unif}(\mathbb S_0),
\]
and, by \eqref{eq:stb-estimator-properties},
\begin{equation}
\label{eq:direct-stb-estimator-properties}
\mathbb E
\left[
\widehat g_t
\mid
\mathcal H_t
\right]
=
\nabla_{\mathcal L_0}f_t^\rho(z_t),
\qquad
\|\widehat g_t\|_2
\le
G_\rho
:=
\frac{kH}{\rho}
\quad
\text{almost surely}.
\end{equation}

{The optimized corollaries below tune their parameters to the budgets \(\Delta_\star\), \(P_\star\), and \(d_{\max,\star}\) of Remark~\ref{rem:parameter-knowledge}.}

\begin{corollary}[Direct delayed-bandit regret transfer]
\label{cor:direct-delayed-stb-dolil-oga-transfer}
Suppose that  Assumptions~\ref{ass:diameter-clean}, \ref{ass:bandit-bounded-lipschitz}, and~\ref{ass:oblivious-delayed-bandit} hold. Then, for every comparator sequence \(u_{1:T}\in\mathcal K^T\), every \(\rho\in(0,r)\), and every fixed stepsize \(\eta>0\),
\begin{align}
\label{eq:direct-delayed-stb-dolil-oga-transfer}
&
\mathcal{DR}_{\alpha,\mathrm{Adv}}^{
T,\mathtt{STB}(\mathtt{DOLIL}(\mathtt{OGA}))
}
(u_{1:T})
\le
\left(
3+\frac{D}{r}
\right)M\rho T
+
\beta
\sup_{B\in\mathrm{Adv}^\rho}
\mathbb E
\Bigg[
\frac{D^2}{2\eta}
+
\frac{D}{\eta}
P_T(u_{1:T})
+
\eta G_\rho^2
\left(
\frac{T}{2}
+
d_{\mathrm{tot}}
\right)
\nonumber\\
&\hspace{97mm}
+
G_\rho
C_T
\left(
u_{1:T};
c_{1:T}
\right)
\Bigg].
\end{align}
\end{corollary}

\begin{proof}
Apply Theorem~\ref{thm:delayed-stb-transfer} with
$\mathcal B
=
\mathtt{DOLIL}(\mathtt{OGA}).$
This gives
\begin{align}
&
\mathcal{DR}_{\alpha,\mathrm{Adv}}^{
T,\mathtt{STB}(\mathtt{DOLIL}(\mathtt{OGA}))
}
(u_{1:T})
\le
\left(
3+\frac{D}{r}
\right)M\rho T
+
\mathcal{DR}_{\alpha,\mathrm{Adv}^\rho}^{
T,\mathtt{DOLIL}(\mathtt{OGA})
}
(u_{1:T}).
\label{eq:direct-stb-transfer-proof-start}
\end{align}

It remains to bound the delayed semi-bandit regret on the smoothed problem. By \eqref{eq:direct-smoothed-upper-linearization}, for every \(t\in[T]\),
\[
\alpha f_t^\rho(u_t)-f_t^\rho(z_t)
\le
\beta
\left\langle
\nabla_{\mathcal L_0}f_t^\rho(z_t),
u_t-z_t
\right\rangle.
\]
Since \(u_t-z_t\) is \(\mathcal H_t\)-measurable, \eqref{eq:direct-stb-estimator-properties} implies
\begin{align}
\alpha f_t^\rho(u_t)-f_t^\rho(z_t)
&\le
\beta
\mathbb E
\left[
\left\langle
\widehat g_t,
u_t-z_t
\right\rangle
\middle|
\mathcal H_t
\right].
\label{eq:direct-expected-upper-linearization-proof}
\end{align}

{Fix a realized adversary \(B\in\mathrm{Adv}^\rho\). In the direct case, \(\mathtt{DOLIL}\) plays \(z_t\). Summing \eqref{eq:direct-expected-upper-linearization-proof} over \(t\in[T]\) and applying the tower property gives
\begin{equation}
\label{eq:direct-bandit-summed}
\mathbb E\left[
\alpha\sum_{t=1}^T f_t^\rho(u_t)
-
\sum_{t=1}^T f_t^\rho(z_t)
\right]
\le
\beta\,
\mathbb E\left[
\sum_{t=1}^T
\langle\widehat g_t,u_t-z_t\rangle
\right].
\end{equation}
By \eqref{eq:direct-stb-estimator-properties}, \(\|\widehat g_t\|_2\le G_\rho\) for every realization, and \(\mathtt{DOLIL}(\mathtt{OGA})\) processes \(\widehat g_{1:T}\) in arrival order with the projected update \(y_{n+1}=\Pi_{\mathcal K}(y_n+\eta\widehat g_{c_n})\) and \(z_t=y_{m(t)}\). Lemma~\ref{lem:delayed-oga}(c), applied with \(q_t=\widehat g_t\) and \(G=G_\rho\), therefore gives, for every realization,
\begin{equation}
\label{eq:direct-bandit-realized}
\sum_{t=1}^T
\langle\widehat g_t,u_t-z_t\rangle
\le
\frac{D^2}{2\eta}
+
\frac{D}{\eta}P_T(u_{1:T})
+
\eta G_\rho^2\left(\frac{T}{2}+d_{\mathrm{tot}}\right)
+
G_\rho C_T(u_{1:T};c_{1:T}).
\end{equation}
Substituting \eqref{eq:direct-bandit-realized} into \eqref{eq:direct-bandit-summed} and taking the supremum over \(B\in\mathrm{Adv}^\rho\), we obtain}
\begin{align}
&
\mathcal{DR}_{\alpha,\mathrm{Adv}^\rho}^{
T,\mathtt{DOLIL}(\mathtt{OGA})
}
(u_{1:T})
\le
\beta
\sup_{B\in\mathrm{Adv}^\rho}
\mathbb E
\Bigg[
\frac{D^2}{2\eta}
+
\frac{D}{\eta}
P_T(u_{1:T})
+
\eta G_\rho^2
\left(
\frac{T}{2}
+
d_{\mathrm{tot}}
\right)
+
G_\rho
C_T
\left(
u_{1:T};
c_{1:T}
\right)
\Bigg].
\label{eq:direct-smoothed-dolil-oga-proof-bound}
\end{align}
Substituting \eqref{eq:direct-smoothed-dolil-oga-proof-bound} into \eqref{eq:direct-stb-transfer-proof-start} proves \eqref{eq:direct-delayed-stb-dolil-oga-transfer}.
\end{proof}

For a constant comparator, both \(P_T(u_{1:T})\) and \(C_T(u_{1:T};c_{1:T})\) vanish.

\begin{corollary}[Direct static regret under delayed bandit feedback]
\label{cor:direct-delayed-bandit-static}
Under the conditions of Corollary~\ref{cor:direct-delayed-stb-dolil-oga-transfer}, {let \(\Delta_\star\ge d_{\mathrm{tot}}(B)\) for every \(B\in\mathrm{Adv}\). Then the stepsize and smoothing radius chosen in the proof yield}
\begin{equation}
\label{eq:direct-delayed-bandit-static-rate}
\mathcal R_{\alpha,\mathrm{Adv}}^{
T,\mathtt{STB}(\mathtt{DOLIL}(\mathtt{OGA}))
}
=
{O\!\left(
T^{1/2}\bigl(T+\Delta_\star\bigr)^{1/4}
\right)}.
\end{equation}
\end{corollary}

\begin{proof}
Fix an arbitrary realized adversary \(B\in\mathrm{Adv}\). Since the adversary is oblivious, the reward sequence \(f_{1:T}\) is fixed independently of the learner and perturbation randomness. Let \(u^\star\in\mathcal K\) be a maximizer of
\[
u
\longmapsto
\sum_{t=1}^T f_t(u).
\]
Consider the constant comparator sequence
\[
u_1=\cdots=u_T=u^\star.
\]
{Hence}
\[
P_T(u_{1:T})=0,
\qquad
C_T(u_{1:T};c_{1:T})=0.
\]
Corollary~\ref{cor:direct-delayed-stb-dolil-oga-transfer}{, together with \(d_{\mathrm{tot}}(B)\le\Delta_\star\) for every \(B\in\mathrm{Adv}^\rho\),} therefore gives, for every \(\eta>0\),
\begin{align}
\mathcal R_{\alpha,\mathrm{Adv}}^{
T,\mathtt{STB}(\mathtt{DOLIL}(\mathtt{OGA}))
}
&\le
\left(
3+\frac{D}{r}
\right)M\rho T
+
\beta
\left[
\frac{D^2}{2\eta}
+
\eta G_\rho^2
\left(
\frac{T}{2}
+
{\Delta_\star}
\right)
\right].
\label{eq:direct-static-preoptimization}
\end{align}
Choose
\begin{equation}
\label{eq:direct-static-stepsize}
\eta
=
\frac{D}{
G_\rho\sqrt{T+2{\Delta_\star}}
}
=
\frac{D\rho}{
kH\sqrt{T+2{\Delta_\star}}
}.
\end{equation}
Then
\begin{align}
\mathcal R_{\alpha,\mathrm{Adv}}^{
T,\mathtt{STB}(\mathtt{DOLIL}(\mathtt{OGA}))
}
&\le
\left(
3+\frac{D}{r}
\right)M\rho T
+
\beta D G_\rho
\sqrt{
T+2{\Delta_\star}
}
\nonumber\\
&=
\left(
3+\frac{D}{r}
\right)M\rho T
+
\frac{\beta DkH}{\rho}
\sqrt{
T+2{\Delta_\star}
}.
\label{eq:direct-static-after-stepsize}
\end{align}
{Write
\[
a
:=
\left(3+\frac Dr\right)M,
\qquad
b
:=
\beta DkH\sqrt{T+2\Delta_\star}.
\]
Then \eqref{eq:direct-static-after-stepsize} states that the regret is at most \(a\rho T+b/\rho\) for every \(\rho\in(0,r)\). Moreover, every played action lies in \(\mathcal K\), \(|f_t|\le H\) on \(\mathcal K\) by Assumption~\ref{ass:bandit-bounded-lipschitz}, and \(0<\alpha\le1\). Hence \(\alpha f_t(u^\star)-f_t(x_t)\le2H\) for every \(t\), and the regret is at most \(2HT\). Choose
\begin{equation}
\label{eq:direct-static-smoothing-radius}
\rho
=
\min\left\{\frac r2,\ \sqrt{\frac{b}{aT}}\right\}.
\end{equation}
Lemma~\ref{lem:radius-tuning}, applied with \(c=0\), gives
\[
\mathcal R_{\alpha,\mathrm{Adv}}^{
T,\mathtt{STB}(\mathtt{DOLIL}(\mathtt{OGA}))
}
\le
\kappa\sqrt{abT}
=
\kappa\sqrt{a\beta DkH}\;
T^{1/2}\bigl(T+2\Delta_\star\bigr)^{1/4},
\]
where \(\kappa=\max\{2,4H/(ar)\}\). Since \(T+2\Delta_\star\le2(T+\Delta_\star)\), this proves \eqref{eq:direct-delayed-bandit-static-rate}.}
\end{proof}

{ For moving comparators, the same transfer gives the following dynamic rates.}

\begin{corollary}[Direct dynamic regret under delayed bandit feedback]
\label{cor:direct-delayed-bandit-dynamic}
Under the conditions of Corollary~\ref{cor:direct-delayed-stb-dolil-oga-transfer}, { let \(\Delta_\star\ge d_{\mathrm{tot}}(B)\) and \(d_{\max,\star}\ge d_{\max}(B)\) for every \(B\in\mathrm{Adv}\), and let \(P_\star\ge0\). Then the stepsize and smoothing radius chosen in the proof yield, for every comparator sequence \(u_{1:T}\in\mathcal K^T\) with \(P_T(u_{1:T})\le P_\star\),}
\begin{align}
\label{eq:direct-delayed-bandit-dynamic-rate}
&
\mathcal{DR}_{\alpha,\mathrm{Adv}}^{
T,\mathtt{STB}(\mathtt{DOLIL}(\mathtt{OGA}))
}
(u_{1:T})
=
{ O\Bigg(
T^{1/2}
\Bigl(
\bigl(T+\Delta_\star\bigr)
\bigl(1+P_\star\bigr)
\Bigr)^{1/4}
+
\sqrt{
T d_{\max,\star}P_\star
}
\Bigg)}.
\end{align}
If Assumption~\ref{ass:in-order-arrivals} additionally holds, then
\begin{equation}
\label{eq:direct-delayed-bandit-dynamic-inorder}
\mathcal{DR}_{\alpha,\mathrm{Adv}}^{
T,\mathtt{STB}(\mathtt{DOLIL}(\mathtt{OGA}))
}
(u_{1:T})
=
{ O\!\left(
T^{1/2}
\Bigl(
\bigl(T+\Delta_\star\bigr)
\bigl(1+P_\star\bigr)
\Bigr)^{1/4}
\right)}.
\end{equation}
\end{corollary}

\begin{proof}
{Fix \(u_{1:T}\in\mathcal K^T\) with \(P_T(u_{1:T})\le P_\star\). Corollary~\ref{cor:direct-delayed-stb-dolil-oga-transfer}, together with \(P_T(u_{1:T})\le P_\star\) and \(d_{\mathrm{tot}}(B)\le\Delta_\star\) for every \(B\in\mathrm{Adv}^\rho\), gives, for every \(\eta>0\),}
\begin{align}
&
\mathcal{DR}_{\alpha,\mathrm{Adv}}^{
T,\mathtt{STB}(\mathtt{DOLIL}(\mathtt{OGA}))
}
(u_{1:T})
\le
\left(
3+\frac{D}{r}
\right)M\rho T
+
\beta
\sup_{B\in\mathrm{Adv}^\rho}
\mathbb E
\Bigg[
\frac{D^2+2DP_\star}{2\eta}
+
\frac{\eta G_\rho^2}{2}
\left(
T+2\Delta_\star
\right)
+
G_\rho
C_T
\left(
u_{1:T};
c_{1:T}
\right)
\Bigg].
\label{eq:direct-dynamic-preoptimization}
\end{align}
Choose 
\begin{equation}
\label{eq:direct-dynamic-stepsize}
\eta
=
\frac{
\sqrt{
D^2+2DP_\star
}
}{
G_\rho
\sqrt{
T+2\Delta_\star
}
}.
\end{equation}
Then
\begin{align}
\mathcal{DR}_{\alpha,\mathrm{Adv}}^{
T,\mathtt{STB}(\mathtt{DOLIL}(\mathtt{OGA}))
}
(u_{1:T})
&\le
\left(
3+\frac{D}{r}
\right)M\rho T
+
\beta G_\rho
\sqrt{
\left(
D^2+2DP_\star
\right)
\left(
T+2\Delta_\star
\right)
}
\nonumber\\
&\qquad\qquad\qquad+
\beta G_\rho
\sup_{B\in\mathrm{Adv}^\rho}
\mathbb E
\left[
C_T
\left(
u_{1:T};
c_{1:T}
\right)
\right].
\label{eq:direct-dynamic-after-stepsize}
\end{align}

{Lemma~\ref{lem:comparator-arrival-drift-dmax}, applied to \(u_{1:T}\) with \(N_{\mathrm{out}}\le T\), \(P_T(u_{1:T})\le P_\star\), and \(d_{\max}(B)\le d_{\max,\star}\), gives
\[
C_T
\left(
u_{1:T};
c_{1:T}
\right)
\le
\min\bigl\{DT,\ 2d_{\max,\star}P_\star\bigr\}.
\]
Substituting this bound and \(G_\rho=kH/\rho\) into \eqref{eq:direct-dynamic-after-stepsize} gives, for every \(\rho\in(0,r)\),
\begin{equation}
\label{eq:direct-dynamic-after-drift}
\mathcal{DR}_{\alpha,\mathrm{Adv}}^{
T,\mathtt{STB}(\mathtt{DOLIL}(\mathtt{OGA}))
}
(u_{1:T})
\le
a\rho T
+
\frac b\rho,
\end{equation}
where
\[
a
:=
\left(3+\frac Dr\right)M,
\qquad
b
:=
\beta kH
\left[
\sqrt{
\left(
D^2+2DP_\star
\right)
\left(
T+2\Delta_\star
\right)
}
+
\min\bigl\{DT,\ 2d_{\max,\star}P_\star\bigr\}
\right].
\]
Every played action lies in \(\mathcal K\), \(|f_t|\le H\) on \(\mathcal K\), and \(0<\alpha\le1\). Hence \(\alpha f_t(u_t)-f_t(x_t)\le2H\) for every \(t\), and the dynamic regret is at most \(2HT\). Choose
\[
\rho
=
\min\left\{\frac r2,\ \sqrt{\frac{b}{aT}}\right\}.
\]
Lemma~\ref{lem:radius-tuning}, applied with \(c=0\), gives
\begin{equation}
\label{eq:direct-dynamic-after-radius}
\mathcal{DR}_{\alpha,\mathrm{Adv}}^{
T,\mathtt{STB}(\mathtt{DOLIL}(\mathtt{OGA}))
}
(u_{1:T})
\le
\kappa\sqrt{abT},
\qquad
\kappa
=
\max\left\{2,\frac{4H}{ar}\right\}.
\end{equation}
It remains to evaluate \(\sqrt{abT}\). Write \(D_2:=\max\{D^2,2D\}\), so that \(D^2+2DP_\star\le D_2(1+P_\star)\). Moreover, \(T+2\Delta_\star\le2(T+\Delta_\star)\) and \(\min\{DT,2d_{\max,\star}P_\star\}\le2d_{\max,\star}P_\star\). Using \(\sqrt{x+y}\le\sqrt x+\sqrt y\), we obtain
\[
\sqrt{abT}
\le
\sqrt{a\beta kH}
\left[
(2D_2)^{1/4}\,
T^{1/2}
\Bigl(
\bigl(T+\Delta_\star\bigr)
\bigl(1+P_\star\bigr)
\Bigr)^{1/4}
+
\sqrt{2Td_{\max,\star}P_\star}
\right].
\]
Substituting this bound into \eqref{eq:direct-dynamic-after-radius} proves \eqref{eq:direct-delayed-bandit-dynamic-rate}.

If Assumption~\ref{ass:in-order-arrivals} holds, then \(c_n=n\) for every \(n\in[T]\), and hence \(C_T(u_{1:T};c_{1:T})=0\). The argument above then applies with \(b=\beta kH\sqrt{(D^2+2DP_\star)(T+2\Delta_\star)}\), and the term \(\sqrt{2Td_{\max,\star}P_\star}\) does not appear. This proves \eqref{eq:direct-delayed-bandit-dynamic-inorder}.}
\end{proof}

\section{{Proofs of the Bandit Rates for FC~1, FC~3, and FC~4 in Table~\ref{tab:bandit-zo-positioning-drsubmodular}}}
\label{sec:nondirect-delayed-bandit-corollaries}

{We use the notation of Section~\ref{sec:delayed-bandit}.} Throughout this section, \(\mathcal F\) denotes one of the differentiable non-direct DR-submodular subclasses considered in this work. For every \(\rho\in(0,r)\), the smoothed class \(\mathcal F^\rho\) is upper-linearizable over {\(\mathcal K\)} with parameters
\[
{(\alpha,\beta,h,g),
\qquad
h:\mathcal K\to\mathcal K,}
\]
so that, for every \(f\in\mathcal F\) and {\(u,z\in\mathcal K\)},
\begin{equation}
\label{eq:nondirect-smoothed-upper-linearization}
\alpha f^\rho(u)-f^\rho({h(z)})
\le
\beta
\left\langle
{g(f^\rho,z)},
u-z
\right\rangle.
\end{equation}
{For FC~1, FC~3, and FC~4, this holds with the maps \((h_j,g_j)\) of Appendix~\ref{app:zo-surrogate-repair}, because \(f^\rho\) coincides with the transformed reward \(\phi\) there. By Lemma~\ref{lem:zo-repair-geometry}, which restates \cite[Remark~1]{pedramfar2026linearizable}, the cube extension of \(f^\rho\) inherits nonnegativity, monotonicity where required, and DR-submodularity. The domain conditions \(\mathbf 0\in\mathcal K\) and down-closedness are preserved because the domain is still \(\mathcal K\).}

We further assume that {\(g(f^\rho,z)\)} admits the class-specific one-query realization used by the corresponding non-direct DR-submodular upper-linearization. More precisely, there is an auxiliary random variable \(\omega\), a matrix-valued weight \(W(z,\omega)\) with \(\|W(z,\omega)\|_{\mathrm{op}}\le1\), and a query-point map
\[
{p:\mathcal K\times\Omega\to\mathcal K}
\]
such that
\begin{equation}
\label{eq:nondirect-one-query-realization}
\mathbb E_{\omega}
\left[
{W(z,\omega)}
\nabla_{\mathcal L_0}
f^\rho
\left(
{p(z,\omega)}
\right)
\right]
=
{g(f^\rho,z)}.
\end{equation}
{For FC~1 and FC~4, \(W=I\); for FC~3, \(W(z,s)=\operatorname{diag}(e^{-sz})\) (Lemma~\ref{lem:zo-repair-surrogate}).} The feasibility condition
\(
{p(z,\omega)\in\mathcal K}
\)
ensures that
\[
{S_\rho(p(z,\omega))+\rho v\in\mathcal K}
\qquad
\text{for every }v\in\mathbb S_0.
\]

Set
\[
\mathcal B
:=
\mathtt{SFTT}(\mathtt{DOLIL}(\mathtt{OGA})).
\]
The non-direct DR-submodular constructions considered here require one non-adaptive first-order query per effective round. Thus, in the \(\mathtt{SFTT}\) construction, \(K=1\). Assume \(T=QL\) with \(L>1\), and let
\[
B_q
=
\{(q-1)L+1,\ldots,qL\},
\qquad
q\in[Q].
\]
{If \(L\) does not divide \(T\), the horizon is padded as in Section~\ref{sec:semi-bandit}.}

At effective round \(q\), \(\mathtt{DOLIL}\) selects {\(z_q\in\mathcal K\)}, its nominal action is {\(h(z_q)\)}, and its class-specific query oracle samples \(\omega_q\) and forms
\[
p_q
:=
{p(z_q,\omega_q)}.
\]
The \(\mathtt{SFTT}\) wrapper selects a uniformly random query round
\[
\tau_q
\sim
\operatorname{Unif}(B_q)
\]
and plays \(p_q\) at \(\tau_q\), while playing {\(h(z_q)\)} at the remaining rounds of \(B_q\). The outer \(\mathtt{STB}\) wrapper {rescales and perturbs every action before it is played, so the physical action at round \(t\) is \(S_\rho(\cdot)+\rho v_t\) applied to the action of \(\mathtt{SFTT}\)}.

Define the smoothed block-average reward and surrogate by
\begin{equation}
\label{eq:nondirect-smoothed-block-averages}
\bar f_q^\rho(x)
:=
\frac{1}{L}
\sum_{t\in B_q}
f_t^\rho(x),
\qquad
\bar s_q^\rho(z)
:=
\frac{1}{L}
\sum_{t\in B_q}
{g(f_t^\rho,z)}.
\end{equation}
Averaging \eqref{eq:nondirect-smoothed-upper-linearization} over \(B_q\) gives
\begin{equation}
\label{eq:nondirect-block-upper-linearization}
\alpha\bar f_q^\rho(u)-\bar f_q^\rho({h(z)})
\le
\beta
\left\langle
\bar s_q^\rho(z),
u-z
\right\rangle.
\end{equation}

Let \(v_{\tau_q}\sim\operatorname{Unif}(\mathbb S_0)\) be the \(\mathtt{STB}\) direction used at the query round, and define
\begin{equation}
\label{eq:nondirect-block-bandit-estimator}
\widehat s_q
:=
{\frac{a_\rho k}{\rho}\,
W(z_q,\omega_q)\,
f_{\tau_q}
\left(
S_\rho(p_q)+\rho v_{\tau_q}
\right)}
v_{\tau_q}.
\end{equation}
Let \(\mathcal H_q\) denote the history before \(\omega_q\), \(\tau_q\), and \(v_{\tau_q}\) are sampled. Since the adversary is oblivious, the functions in \(B_q\) are fixed independently of these random choices. Therefore,
\begin{align}
\mathbb E
\left[
\widehat s_q
\mid
\mathcal H_q
\right]
&=
\frac{1}{L}
\sum_{t\in B_q}
\mathbb E_{\omega_q}
\left[
{W(z_q,\omega_q)\,}\mathbb E_{v}
\left[
{\frac{a_\rho k}{\rho}
f_t
\left(
S_\rho(p(z_q,\omega_q))+\rho v
\right)}v
\right]
\right]
\nonumber\\
&=
\frac{1}{L}
\sum_{t\in B_q}
\mathbb E_{\omega_q}
\left[
{W(z_q,\omega_q)}
\nabla_{\mathcal L_0}
f_t^\rho
\left(
{p(z_q,\omega_q)}
\right)
\right]
\nonumber\\
&=
\frac{1}{L}
\sum_{t\in B_q}
{g(f_t^\rho,z_q)}
=
\bar s_q^\rho(z_q).
\label{eq:nondirect-unbiased-block-surrogate}
\end{align}
Moreover, {since \(a_\rho\le1\) and \(\|W\|_{\mathrm{op}}\le1\),}
\begin{equation}
\label{eq:nondirect-block-surrogate-bound}
\|\widehat s_q\|_2
\le
G_\rho
:=
\frac{kH}{\rho}
\qquad
\text{almost surely}.
\end{equation}
Thus, for the smoothed block-level problem we have
\[
G_{\mathrm{sb}}=G_\rho.
\]

For \(w_{1:Q}\in\mathcal K^Q\), let \(\widetilde w_{1:T}\) denote its block-constant lift.

The query feedback from block \(q\) is completed at physical round
\[
r_q^{\mathrm{cmp}}
=
\tau_q+d_{\tau_q}.
\]
Define
\begin{equation}
\label{eq:nondirect-block-delay-definitions}
a_q
:=
\left\lceil
\frac{r_q^{\mathrm{cmp}}}{L}
\right\rceil,
\qquad
d_q^{\mathrm{blk}}
:=
a_q-q,
\qquad
d_{\mathrm{tot}}^{\mathrm{blk}}
:=
\sum_{q=1}^Qd_q^{\mathrm{blk}},
\qquad
d_{\max}^{\mathrm{blk}}
:=
\max_{q\in[Q]}d_q^{\mathrm{blk}}.
\end{equation}
Let
\[
c_1^{\mathrm{blk}},
\ldots,
c_Q^{\mathrm{blk}}
\]
be the order in which the completed block-feedback packets are processed. Let
\[
\mathrm{Adv}^{\rho,\mathrm{blk}}_L
:=
(\mathrm{Adv}^\rho)^{\mathrm{blk}}_L
\]
denote the induced block-level adversary class for the smoothed rewards.

Specializing Lemma~\ref{lem:real-delay-to-block-delay} to the one-query case gives
\begin{equation}
\label{eq:nondirect-block-delay-conversion}
\sup_{B\in\mathrm{Adv}^{\rho,\mathrm{blk}}_L}
\mathbb E
\left[
d_{\mathrm{tot}}^{\mathrm{blk}}
\right]
\le
Q+\frac{d_{\mathrm{tot}}}{L^2},
\qquad
d_{\max}^{\mathrm{blk}}
\le
\left\lceil
\frac{d_{\max}}{L}
\right\rceil
\quad
\text{almost surely}.
\end{equation}

{With these block-level quantities, Theorem~\ref{thm:delayed-stb-transfer} and Corollary~\ref{cor:delayed-sftt-dolil-oga-transfer} combine as follows.}

\begin{corollary}[Non-direct delayed-bandit regret transfer]
\label{cor:nondirect-delayed-stb-sftt-dolil-oga-transfer}
Suppose that Assumptions~\ref{ass:diameter-clean}, \ref{ass:bandit-bounded-lipschitz}, and~\ref{ass:oblivious-delayed-bandit} hold. Then, for every \(w_{1:Q}\in\mathcal K^Q\), every \(\rho\in(0,r)\), and every fixed stepsize \(\eta>0\),
\begin{align}
\label{eq:nondirect-delayed-stb-sftt-dolil-oga-transfer}
\mathcal{DR}_{\alpha,\mathrm{Adv}}^{
T,\mathtt{STB}(\mathtt{SFTT}(\mathtt{DOLIL}(\mathtt{OGA})))
}
(\widetilde w_{1:T})
&\le
\left(
3+\frac{D}{r}
\right)M\rho T
+
MDQ
+
\beta L
\sup_{B\in\mathrm{Adv}^{\rho,\mathrm{blk}}_L}
\mathbb E
\Bigg[
\frac{D^2}{2\eta}
+
\frac{D}{\eta}
P_Q(w_{1:Q})
\nonumber\\
&\hspace{40mm}
+
\eta G_\rho^2
\left(
\frac{Q}{2}
+
d_{\mathrm{tot}}^{\mathrm{blk}}
\right)
+
G_\rho
C_Q
\left(
w_{1:Q};
c_{1:Q}^{\mathrm{blk}}
\right)
\Bigg].
\end{align}
\end{corollary}

\begin{proof}
Apply Theorem~\ref{thm:delayed-stb-transfer} with
\[
\mathcal B
=
\mathtt{SFTT}(\mathtt{DOLIL}(\mathtt{OGA}))
\]
and comparator \(\widetilde w_{1:T}\). {This gives}
\begin{align}
\mathcal{DR}_{\alpha,\mathrm{Adv}}^{
T,\mathtt{STB}(\mathtt{SFTT}(\mathtt{DOLIL}(\mathtt{OGA})))
}
(\widetilde w_{1:T})
&\le
\left(
3+\frac{D}{r}
\right)M\rho T
+
\mathcal{DR}_{\alpha,\mathrm{Adv}^\rho}^{
T,\mathtt{SFTT}(\mathtt{DOLIL}(\mathtt{OGA}))
}
(\widetilde w_{1:T}).
\label{eq:nondirect-stb-transfer-proof-start}
\end{align}

{The smoothed functions \(f_t^\rho\) are \(a_\rho M\)-Lipschitz, hence \(M\)-Lipschitz, on \(\mathcal K\), whose diameter is at most \(D\).} {We check that Corollary~\ref{cor:delayed-sftt-dolil-oga-transfer} applies to the smoothed problem. First, the block-averaged smoothed rewards satisfy the upper-linearization \eqref{eq:nondirect-block-upper-linearization} with the block surrogate \(\bar s_q^\rho\). Second, the block estimator \(\widehat s_q\) is conditionally unbiased for \(\bar s_q^\rho(z_q)\) by \eqref{eq:nondirect-unbiased-block-surrogate} and satisfies \(\|\widehat s_q\|_2\le G_\rho\) by \eqref{eq:nondirect-block-surrogate-bound}. Third, by Assumption~\ref{ass:oblivious-delayed-bandit}, the rewards and delays are fixed independently of the permutations, the auxiliary variables \(\omega_q\), and the directions \(v_t\), as required by Theorem~\ref{thm:delayed-sftt-transfer}.} Since the non-direct DR-submodular construction uses one query per effective round, Corollary~\ref{cor:delayed-sftt-dolil-oga-transfer}, applied to the smoothed block-level problem with \(K=1\){, gradient bound \(G_{\mathrm{sb}}=G_\rho\), Lipschitz constant \(M\), and diameter \(D\)}, gives
\begin{align}
\mathcal{DR}_{\alpha,\mathrm{Adv}^\rho}^{
T,\mathtt{SFTT}(\mathtt{DOLIL}(\mathtt{OGA}))
}
(\widetilde w_{1:T})
&\le
MDQ
+
\beta L
\sup_{B\in\mathrm{Adv}^{\rho,\mathrm{blk}}_L}
\mathbb E
\Bigg[
\frac{D^2}{2\eta}
+
\frac{D}{\eta}
P_Q(w_{1:Q})
+
\eta G_\rho^2
\left(
\frac{Q}{2}
+
d_{\mathrm{tot}}^{\mathrm{blk}}
\right)
\nonumber\\
&\hspace{73mm}
+
G_\rho
C_Q
\left(
w_{1:Q};
c_{1:Q}^{\mathrm{blk}}
\right)
\Bigg].
\label{eq:nondirect-smoothed-sftt-bound}
\end{align}
Substituting \eqref{eq:nondirect-smoothed-sftt-bound} into \eqref{eq:nondirect-stb-transfer-proof-start} proves \eqref{eq:nondirect-delayed-stb-sftt-dolil-oga-transfer}.
\end{proof}

For a constant comparator, both the block-level path length and the block-level comparator-arrival drift vanish.

\begin{corollary}[Non-direct static regret under delayed bandit feedback]
\label{cor:nondirect-delayed-bandit-static}
Under the conditions of Corollary~\ref{cor:nondirect-delayed-stb-sftt-dolil-oga-transfer}, {let \(\Delta_\star\ge d_{\mathrm{tot}}(B)\) for every \(B\in\mathrm{Adv}\). Then the block length, stepsize, and smoothing radius chosen in the proof yield}
\begin{equation}
\label{eq:nondirect-delayed-bandit-static-rate}
\mathcal R_{\alpha,\mathrm{Adv}}^{
T,\mathtt{STB}(\mathtt{SFTT}(\mathtt{DOLIL}(\mathtt{OGA})))
}
=
{O\!\left(
T^{4/5}
+
T^{1/2}\Delta_\star^{1/4}
\right)}.
\end{equation}
\end{corollary}

\begin{proof}
Fix an arbitrary realized adversary \(B\in\mathrm{Adv}\). Since the adversary is oblivious, its best constant comparator is fixed independently of the learner, block-permutation, query-oracle, and perturbation randomness. Let \(u^\star\in\mathcal K\) be such a comparator, and set
\[
w_1=\cdots=w_Q=u^\star.
\]
{Then}
\[
P_Q(w_{1:Q})=0,
\qquad
C_Q
\left(
w_{1:Q};
c_{1:Q}^{\mathrm{blk}}
\right)
=
0.
\]
Corollary~\ref{cor:nondirect-delayed-stb-sftt-dolil-oga-transfer} therefore gives, for every \(\eta>0\),
\begin{align}
\mathcal R_{\alpha,\mathrm{Adv}}^{
T,\mathtt{STB}(\mathtt{SFTT}(\mathtt{DOLIL}(\mathtt{OGA})))
}
&\le
\left(
3+\frac{D}{r}
\right)M\rho T
+
MDQ
+
\beta L
\left[
\frac{D^2}{2\eta}
+
\eta G_\rho^2
\left(
\frac{Q}{2}
+
\sup_{B\in\mathrm{Adv}^{\rho,\mathrm{blk}}_L}
\mathbb E
\left[
\Delta_\star^{\mathrm{blk}}
\right]
\right)
\right].
\label{eq:nondirect-static-pre-delay}
\end{align}
Using \eqref{eq:nondirect-block-delay-conversion} {and \(d_{\mathrm{tot}}(B)\le\Delta_\star\)},
\begin{align}
\mathcal R_{\alpha,\mathrm{Adv}}^{
T,\mathtt{STB}(\mathtt{SFTT}(\mathtt{DOLIL}(\mathtt{OGA})))
}
&\le
\left(
3+\frac{D}{r}
\right)M\rho T
+
MDQ
+
\beta L
\left[
\frac{D^2}{2\eta}
+
\frac{\eta G_\rho^2}{2}
\left(
3Q+
\frac{2\Delta_\star}{L^2}
\right)
\right].
\label{eq:nondirect-static-preoptimization}
\end{align}
Choose
\begin{equation}
\label{eq:nondirect-static-stepsize}
\eta
=
\frac{D}{
G_\rho
\sqrt{
3Q+\frac{2\Delta_\star}{L^2}
}
}
=
\frac{D\rho}{
kH
\sqrt{
3Q+\frac{2\Delta_\star}{L^2}
}
}.
\end{equation}
Then
\begin{align}
\mathcal R_{\alpha,\mathrm{Adv}}^{
T,\mathtt{STB}(\mathtt{SFTT}(\mathtt{DOLIL}(\mathtt{OGA})))
}
&\le
\left(
3+\frac{D}{r}
\right)M\rho T
+
\frac{MDT}{L}
+
\beta D G_\rho
\sqrt{
3LT+2\Delta_\star
}
\nonumber\\
&=
\left(
3+\frac{D}{r}
\right)M\rho T
+
\frac{MDT}{L}
+
\frac{\beta DkH}{\rho}
\sqrt{
3LT+2\Delta_\star
}.
\label{eq:nondirect-static-after-stepsize}
\end{align}
{Fix the block length
\begin{equation}
\label{eq:nondirect-static-parameters}
L
:=
\max\bigl\{2,\ \lceil T^{1/5}\rceil\bigr\}.
\end{equation}
Since \(T\ge1\), we have \(T^{1/5}\le L\le 2T^{1/5}\). Write
\[
a
:=
\left(3+\frac Dr\right)M,
\qquad
b
:=
\beta DkH\sqrt{3LT+2\Delta_\star},
\qquad
c
:=
\frac{MDT}{L}.
\]
Then \eqref{eq:nondirect-static-after-stepsize} states that the regret is at most \(c+a\rho T+b/\rho\) for every \(\rho\in(0,r)\). Every played action lies in \(\mathcal K\), \(|f_t|\le H\) on \(\mathcal K\), and \(0<\alpha\le1\), so the regret is also at most \(2HT\). Choose
\[
\rho
=
\min\left\{\frac r2,\ \sqrt{\frac{b}{aT}}\right\}.
\]
Lemma~\ref{lem:radius-tuning} gives
\begin{equation}
\label{eq:nondirect-static-after-radius}
\mathcal R_{\alpha,\mathrm{Adv}}^{
T,\mathtt{STB}(\mathtt{SFTT}(\mathtt{DOLIL}(\mathtt{OGA})))
}
\le
\frac{MDT}{L}
+
\kappa\sqrt{a\beta DkH}\;
T^{1/2}\bigl(3LT+2\Delta_\star\bigr)^{1/4},
\qquad
\kappa
=
\max\left\{2,\frac{4H}{ar}\right\}.
\end{equation}
We bound the two terms using \(T^{1/5}\le L\le2T^{1/5}\). First, \(T/L\le T^{4/5}\). Second, \((x+y)^{1/4}\le x^{1/4}+y^{1/4}\) for \(x,y\ge0\), so
\[
T^{1/2}\bigl(3LT+2\Delta_\star\bigr)^{1/4}
\le
T^{1/2}\bigl(6T^{6/5}\bigr)^{1/4}
+
T^{1/2}\bigl(2\Delta_\star\bigr)^{1/4}
=
6^{1/4}T^{4/5}
+
2^{1/4}T^{1/2}\Delta_\star^{1/4}.
\]
Substituting these bounds into \eqref{eq:nondirect-static-after-radius} proves \eqref{eq:nondirect-delayed-bandit-static-rate}.}
\end{proof}

For an arbitrary comparator sequence \(u_{1:T}\in\mathcal K^T\), define
\begin{equation}
\label{eq:bandit-block-comparator}
w_q
:=
u_{(q-1)L+1},
\qquad
\mathcal V_L(u_{1:T})
:=
\sum_{q=1}^Q
\sum_{t\in B_q}
\|u_t-w_q\|_2.
\end{equation}
The triangle inequality gives
\begin{equation}
\label{eq:bandit-block-variation}
\mathcal V_L(u_{1:T})
\le
L P_T(u_{1:T}),
\qquad
P_Q(w_{1:Q})
\le
P_T(u_{1:T}).
\end{equation}

Let \(\widetilde w_{1:T}\) be the block-constant lift of \(w_{1:Q}\). Since every \(f_t\) is \(M\)-Lipschitz,
\begin{align}
\alpha\sum_{t=1}^T f_t(u_t)
-
\sum_{t=1}^T f_t(x_t)
\le
\alpha\sum_{t=1}^T f_t(\widetilde w_t)
-
\sum_{t=1}^T f_t(x_t)
+
\alpha M\mathcal V_L(u_{1:T}).
\end{align}
Taking expectation and the supremum over the adversary gives
\begin{equation}
\label{eq:bandit-original-to-block-comparator}
\begin{aligned}
\mathcal{DR}_{\alpha,\mathrm{Adv}}^{
T,\mathtt{STB}(\mathtt{SFTT}(\mathtt{DOLIL}(\mathtt{OGA})))
}
(u_{1:T})
\le
\mathcal{DR}_{\alpha,\mathrm{Adv}}^{
T,\mathtt{STB}(\mathtt{SFTT}(\mathtt{DOLIL}(\mathtt{OGA})))
}
(\widetilde w_{1:T})
+
\alpha M\mathcal V_L(u_{1:T}).
\end{aligned}
\end{equation}

{For moving comparators, we obtain the following dynamic rates.}

\begin{corollary}[Non-direct dynamic regret under delayed bandit feedback]
\label{cor:nondirect-delayed-bandit-dynamic}
Suppose that the conditions of Corollary~\ref{cor:nondirect-delayed-stb-sftt-dolil-oga-transfer} hold. {Let \(\Delta_\star\ge d_{\mathrm{tot}}(B)\) and \(d_{\max,\star}\ge d_{\max}(B)\) for every \(B\in\mathrm{Adv}\), let \(P_\star\in[0,D(T-1)]\), and write \(\Lambda_\star:=1+P_\star\). Then the block length, stepsize, and smoothing radius chosen in the proof yield, for every comparator sequence \(u_{1:T}\in\mathcal K^T\) with \(P_T(u_{1:T})\le P_\star\),
\begin{equation}
\label{eq:nondirect-delayed-bandit-dynamic-rate}
\mathcal{DR}_{\alpha,\mathrm{Adv}}^{
T,\mathtt{STB}(\mathtt{SFTT}(\mathtt{DOLIL}(\mathtt{OGA})))
}
(u_{1:T})
=
O\!\left(
T^{4/5}\Lambda_\star^{1/5}
+
T^{1/2}\bigl(\Delta_\star\Lambda_\star\bigr)^{1/4}
+
\sqrt{T d_{\max,\star}P_\star}
\right).
\end{equation}}
If the induced block-level feedback arrives in order, that is,
\[
c_n^{\mathrm{blk}}=n,
\qquad
n\in[Q],
\]
then
\begin{equation}
\label{eq:nondirect-delayed-bandit-dynamic-inorder}
\mathcal{DR}_{\alpha,\mathrm{Adv}}^{
T,\mathtt{STB}(\mathtt{SFTT}(\mathtt{DOLIL}(\mathtt{OGA})))
}
(u_{1:T})
=
{O\!\left(
T^{4/5}\Lambda_\star^{1/5}
+
T^{1/2}\bigl(\Delta_\star\Lambda_\star\bigr)^{1/4}
\right)}.
\end{equation}
\end{corollary}

\begin{proof}
{Fix \(u_{1:T}\in\mathcal K^T\) with \(P_T(u_{1:T})\le P_\star\), and define \(w_{1:Q}\) by \eqref{eq:bandit-block-comparator}. Write \(\bar P_Q:=P_Q(w_{1:Q})\). By \eqref{eq:bandit-block-variation},
\begin{equation}
\label{eq:nondirect-dynamic-path-chain}
\bar P_Q
\le
P_T(u_{1:T})
\le
P_\star.
\end{equation}
By \eqref{eq:bandit-original-to-block-comparator} and \eqref{eq:bandit-block-variation},
\begin{equation}
\label{eq:nondirect-dynamic-original-to-lift}
\mathcal{DR}_{\alpha,\mathrm{Adv}}^{
T,\mathtt{STB}(\mathtt{SFTT}(\mathtt{DOLIL}(\mathtt{OGA})))
}
(u_{1:T})
\le
\mathcal{DR}_{\alpha,\mathrm{Adv}}^{
T,\mathtt{STB}(\mathtt{SFTT}(\mathtt{DOLIL}(\mathtt{OGA})))
}
(\widetilde w_{1:T})
+
\alpha ML P_T(u_{1:T}).
\end{equation}
Corollary~\ref{cor:nondirect-delayed-stb-sftt-dolil-oga-transfer}, \eqref{eq:nondirect-block-delay-conversion}, and \(d_{\mathrm{tot}}(B)\le\Delta_\star\) give, for every \(\eta>0\),
\begin{align}
\mathcal{DR}_{\alpha,\mathrm{Adv}}^{
T,\mathtt{STB}(\mathtt{SFTT}(\mathtt{DOLIL}(\mathtt{OGA})))
}
(\widetilde w_{1:T})
&\le
\left(
3+\frac{D}{r}
\right)M\rho T
+
MDQ
+
\beta L
\left[
\frac{D^2+2D\bar P_Q}{2\eta}
+
\frac{\eta G_\rho^2}{2}
\left(
3Q+
\frac{2\Delta_\star}{L^2}
\right)
\right]
\nonumber\\
&\qquad+
\beta L G_\rho
\sup_{B\in\mathrm{Adv}^{\rho,\mathrm{blk}}_L}
\mathbb E
\left[
C_Q
\left(
w_{1:Q};
c_{1:Q}^{\mathrm{blk}}
\right)
\right].
\label{eq:nondirect-dynamic-preoptimization}
\end{align}
Choose
\begin{equation}
\label{eq:nondirect-dynamic-stepsize}
\eta
=
\frac{
\sqrt{
D^2+2DP_\star
}
}{
G_\rho
\sqrt{
3Q+2\Delta_\star/L^2
}
}.
\end{equation}
By \eqref{eq:nondirect-dynamic-path-chain}, \(D^2+2D\bar P_Q\le D^2+2DP_\star\). With the stepsize \eqref{eq:nondirect-dynamic-stepsize}, each of the terms \((D^2+2DP_\star)/(2\eta)\) and \(\tfrac12\eta G_\rho^2(3Q+2\Delta_\star/L^2)\) equals \(\tfrac12G_\rho\sqrt{(D^2+2DP_\star)(3Q+2\Delta_\star/L^2)}\). Multiplying by \(L\), and using \(LQ=T\) and \(MDQ=MDT/L\), we obtain
\begin{align}
\mathcal{DR}_{\alpha,\mathrm{Adv}}^{
T,\mathtt{STB}(\mathtt{SFTT}(\mathtt{DOLIL}(\mathtt{OGA})))
}
(\widetilde w_{1:T})
&\le
\left(
3+\frac{D}{r}
\right)M\rho T
+
\frac{MDT}{L}
+
\beta G_\rho
\sqrt{
\left(
D^2+2DP_\star
\right)
\left(
3LT+2\Delta_\star
\right)
}
\nonumber\\
&\qquad+
\beta L G_\rho
\sup_{B\in\mathrm{Adv}^{\rho,\mathrm{blk}}_L}
\mathbb E
\left[
C_Q
\left(
w_{1:Q};
c_{1:Q}^{\mathrm{blk}}
\right)
\right].
\label{eq:nondirect-dynamic-after-stepsize}
\end{align}

Lemma~\ref{lem:comparator-arrival-drift-dmax}, applied to the induced \(Q\)-round block-level delay process, gives
\[
C_Q
\left(
w_{1:Q};
c_{1:Q}^{\mathrm{blk}}
\right)
\le
\min\bigl\{DQ,\ 2d_{\max}^{\mathrm{blk}}\bar P_Q\bigr\},
\]
because at most \(Q\) block indices are out of order. By \eqref{eq:nondirect-block-delay-conversion} and \(d_{\max}(B)\le d_{\max,\star}\), \(d_{\max}^{\mathrm{blk}}\le\lceil d_{\max,\star}/L\rceil\le1+d_{\max,\star}/L\) almost surely. Multiplying by \(L\) and using \(LQ=T\) and \eqref{eq:nondirect-dynamic-path-chain}, we obtain, almost surely,
\begin{equation}
\label{eq:nondirect-block-arrival-drift-bound}
L\,
C_Q
\left(
w_{1:Q};
c_{1:Q}^{\mathrm{blk}}
\right)
\le
\min\bigl\{DT,\ 2(L+d_{\max,\star})P_\star\bigr\}
\le
2LP_\star
+
\min\bigl\{DT,\ 2d_{\max,\star}P_\star\bigr\},
\end{equation}
where the second inequality uses \(\min\{x,y+z\}\le y+\min\{x,z\}\) for \(x,y,z\ge0\).

Combining \eqref{eq:nondirect-dynamic-original-to-lift}, \eqref{eq:nondirect-dynamic-after-stepsize}, and \eqref{eq:nondirect-block-arrival-drift-bound}, and using \(P_T(u_{1:T})\le P_\star\) and \(G_\rho=kH/\rho\), gives, for every \(\rho\in(0,r)\),
\begin{equation}
\label{eq:nondirect-dynamic-explicit}
\mathcal{DR}_{\alpha,\mathrm{Adv}}^{
T,\mathtt{STB}(\mathtt{SFTT}(\mathtt{DOLIL}(\mathtt{OGA})))
}
(u_{1:T})
\le
c+a\rho T+\frac b\rho,
\end{equation}
where
\begin{align*}
a
&:=
\left(3+\frac Dr\right)M,
\qquad
c
:=
\alpha MLP_\star
+
\frac{MDT}{L},
\\
b
&:=
\beta kH
\left[
\sqrt{
\left(
D^2+2DP_\star
\right)
\left(
3LT+2\Delta_\star
\right)
}
+
2LP_\star
+
\min\bigl\{DT,\ 2d_{\max,\star}P_\star\bigr\}
\right].
\end{align*}
Every played action lies in \(\mathcal K\), \(|f_t|\le H\) on \(\mathcal K\), and \(0<\alpha\le1\), so the dynamic regret is also at most \(2HT\). Choose
\[
\rho
=
\min\left\{\frac r2,\ \sqrt{\frac{b}{aT}}\right\}.
\]
Lemma~\ref{lem:radius-tuning} gives
\begin{equation}
\label{eq:nondirect-dynamic-after-radius}
\mathcal{DR}_{\alpha,\mathrm{Adv}}^{
T,\mathtt{STB}(\mathtt{SFTT}(\mathtt{DOLIL}(\mathtt{OGA})))
}
(u_{1:T})
\le
\alpha MLP_\star
+
\frac{MDT}{L}
+
\kappa\sqrt{abT},
\qquad
\kappa
=
\max\left\{2,\frac{4H}{ar}\right\}.
\end{equation}
Write \(D_2:=\max\{D^2,2D\}\), so that \(D^2+2DP_\star\le D_2\Lambda_\star\). Using \(\sqrt{x+y}\le\sqrt x+\sqrt y\), \((x+y)^{1/4}\le x^{1/4}+y^{1/4}\), and \(\min\{DT,2d_{\max,\star}P_\star\}\le2d_{\max,\star}P_\star\), we obtain
\begin{equation}
\label{eq:nondirect-dynamic-sqrt-ab}
\sqrt{abT}
\le
\sqrt{a\beta kH}
\Bigl[
(3D_2)^{1/4}T^{1/2}\bigl(LT\Lambda_\star\bigr)^{1/4}
+
(2D_2)^{1/4}T^{1/2}\bigl(\Delta_\star\Lambda_\star\bigr)^{1/4}
+
\sqrt{2TL\Lambda_\star}
+
\sqrt{2Td_{\max,\star}P_\star}
\Bigr].
\end{equation}

We now choose the block length
\[
L
:=
\max\bigl\{2,\ \lceil L_0\rceil\bigr\},
\qquad
L_0
:=
\left(\frac{T}{\Lambda_\star}\right)^{1/5}.
\]
Since \(P_\star\le D(T-1)\), we have \(\Lambda_\star\le D_1T\), where \(D_1:=\max\{1,D\}\). Consequently \(1\le D_1^{1/5}L_0\), and
\begin{equation}
\label{eq:nondirect-dynamic-L-range}
L_0
\le
L
\le
3+L_0
\le
c_1L_0,
\qquad
c_1
:=
3D_1^{1/5}+1.
\end{equation}
We bound the \(L\)-dependent terms of \eqref{eq:nondirect-dynamic-after-radius} and \eqref{eq:nondirect-dynamic-sqrt-ab} one at a time. The lower bound in \eqref{eq:nondirect-dynamic-L-range} gives
\[
\frac TL
\le
\frac{T}{L_0}
=
T^{4/5}\Lambda_\star^{1/5}.
\]
The upper bound in \eqref{eq:nondirect-dynamic-L-range} gives \(L\Lambda_\star\le c_1T^{1/5}\Lambda_\star^{4/5}\). Combined with \(P_\star\le\Lambda_\star\le D_1T\), it yields
\[
LP_\star
\le
c_1T^{1/5}\Lambda_\star^{1/5}\Lambda_\star^{3/5}
\le
c_1D_1^{3/5}T^{4/5}\Lambda_\star^{1/5}.
\]
The same bound \(L\Lambda_\star\le c_1T^{1/5}\Lambda_\star^{4/5}\) gives
\[
T^{1/2}\bigl(LT\Lambda_\star\bigr)^{1/4}
\le
c_1^{1/4}T^{1/2}\bigl(T^{6/5}\Lambda_\star^{4/5}\bigr)^{1/4}
=
c_1^{1/4}T^{4/5}\Lambda_\star^{1/5},
\]
and
\[
\sqrt{TL\Lambda_\star}
\le
\sqrt{c_1}\,T^{3/5}\Lambda_\star^{2/5}
=
\sqrt{c_1}\,T^{3/5}\Lambda_\star^{1/5}\Lambda_\star^{1/5}
\le
\sqrt{c_1}\,D_1^{1/5}T^{4/5}\Lambda_\star^{1/5}.
\]
Substituting these bounds into \eqref{eq:nondirect-dynamic-sqrt-ab} and \eqref{eq:nondirect-dynamic-after-radius}, and treating \(D\), \(r\), \(k\), \(M\), \(H\), \(\alpha\), and \(\beta\) as constants, proves \eqref{eq:nondirect-delayed-bandit-dynamic-rate}.

Finally, suppose that the induced block-level feedback arrives in order. Then \(c_n^{\mathrm{blk}}=n\) for every \(n\in[Q]\), and hence \(C_Q(w_{1:Q};c_{1:Q}^{\mathrm{blk}})=0\). The argument above then applies with \(b=\beta kH\sqrt{(D^2+2DP_\star)(3LT+2\Delta_\star)}\). The last two terms of \eqref{eq:nondirect-dynamic-sqrt-ab} do not appear, and the remaining terms are bounded as above. This proves \eqref{eq:nondirect-delayed-bandit-dynamic-inorder}.}
\end{proof}

\section{Proof of Theorem~\ref{thm:generic-delayed-fotzo-transfer}}
\label{sec:proof-delayed-fotzo-transfer}

\begin{algorithm}
\caption{Delayed First-Order To Zeroth-Order (\(\mathtt{FOTZO}\))}
\label{alg:delayed-fotzo}
\begin{algorithmic}[1]
\Require \(\rho\in(0,r)\), \(\mathtt{mode}\in\{1\mathrm P,2\mathrm P\}\), and a delayed first-order full-information algorithm \(\mathcal B\) over \(\mathcal K\)
\For{\(t=1,\ldots,T\)}
    \State Obtain \(x_t,z_t\in\mathcal K\) from \(\mathcal B\)
    \State Play \(x_t\) and sample \(v_t\sim\operatorname{Unif}(\mathbb S_0)\)
    \If{\(\mathtt{mode}=1\mathrm P\)}
        \State Query \(f_t(S_\rho(z_t)+\rho v_t)\)
    \Else
        \State Query \(f_t(S_\rho(z_t)+\rho v_t)\) and \(f_t(S_\rho(z_t)-\rho v_t)\)
    \EndIf
    \State Receive the delayed feedback packets indexed by \(F_t\)
    \For{each \(i\in F_t\) in arrival order}
        \State Construct \(\widehat g_i^{\mathtt{mode}}\) using \eqref{eq:fotzo-estimators}
        \State Pass \(\widehat g_i^{\mathtt{mode}}\) to \(\mathcal B\) as feedback generated at \(z_i\)
    \EndFor
\EndFor
\end{algorithmic}
\end{algorithm}

{
\begin{proof}
Fix an arbitrary comparator sequence \(u_{1:T}\in\mathcal K^T\), an arbitrary realized adversary \(B\in\mathrm{Adv}\), and a realization of the learner, feedback-oracle, and perturbation randomness. At round \(t\), the delayed {first-order full-information} algorithm \(\mathcal B\) selects a played action \(x_t\in\mathcal K\) and a query point \(z_t\in\mathcal K\); \(\mathtt{FOTZO}_{\mathtt{mode}}\) plays the same action \(x_t\) and queries values only at the feasible points \(S_\rho(z_t)\pm\rho v_t\).

For every \(t\in[T]\), adding and subtracting the smoothed rewards gives
\begin{align}
\alpha f_t(u_t)-f_t(x_t)=
\alpha
\left(
f_t(u_t)-f_t^\rho(u_t)
\right)
+
\left(
\alpha f_t^\rho(u_t)-f_t^\rho(x_t)
\right)
+
\left(
f_t^\rho(x_t)-f_t(x_t)
\right).
\label{eq:fotzo-original-smoothed-decomposition}
\end{align}

For every \(x\in\mathcal K\), the points \(S_\rho(x)\) and \(S_\rho(x)+\rho\xi\), \(\xi\in\mathbb B_0\), belong to \(\mathcal K\), and \(x-S_\rho(x)=\frac{\rho}{r}(x-c)\) with \(\|x-c\|_2\le D\). Hence, {by the \(M\)-Lipschitz assumption of Theorem~\ref{thm:generic-delayed-fotzo-transfer}}, the first term below is at most \(M\rho D/r\) and the second is at most \(M\rho\), which gives
\begin{equation}
\left|
f_t(x)-f_t^\rho(x)
\right|
\le
\left|f_t(x)-f_t(S_\rho(x))\right|
+
\mathbb E_{\xi}\left|f_t(S_\rho(x))-f_t(S_\rho(x)+\rho\xi)\right|
\le
\left(
1+\frac{D}{r}
\right)M\rho.
\label{eq:fotzo-smoothing-error-action}
\end{equation}
{Applying \eqref{eq:fotzo-smoothing-error-action} at \(x=u_t\) bounds the first term of \eqref{eq:fotzo-original-smoothed-decomposition} by \(\alpha(1+D/r)M\rho\), and applying it at \(x=x_t\) bounds the third term by \((1+D/r)M\rho\). Hence
\begin{equation}
\alpha f_t(u_t)-f_t(x_t)
\le
\alpha f_t^\rho(u_t)-f_t^\rho(x_t)
+
(1+\alpha)\left(1+\frac{D}{r}\right)M\rho.
\label{eq:fotzo-original-smoothed-comparison}
\end{equation}}

Summing \eqref{eq:fotzo-original-smoothed-comparison} over \(t\in[T]\) gives the pathwise bound
\begin{align}
\alpha\sum_{t=1}^T f_t(u_t)
-
\sum_{t=1}^T f_t(x_t)
&\le
\alpha\sum_{t=1}^T f_t^\rho(u_t)
-
\sum_{t=1}^T f_t^\rho(x_t)
+
{(1+\alpha)\left(1+\frac{D}{r}\right)}M\rho T.
\label{eq:fotzo-pathwise-transfer}
\end{align}

Let \(B^{\rho,\mathtt{mode}}\) denote the delayed stochastic first-order adversary induced by \(B\), consisting of the smoothed reward sequence \(f_{1:T}^\rho\) on \(\mathcal K\), the original delay sequence, and the estimator feedback \(\widehat g_t^{\mathtt{mode}}\) defined in \eqref{eq:fotzo-estimators}. By Assumption~\ref{ass:oblivious-delayed-zeroth-order} and \eqref{eq:fotzo-estimator-properties},
\begin{equation}
\mathbb E
\left[
\widehat g_t^{\mathtt{mode}}
\mid
\mathcal H_t
\right]
=
\nabla_{\mathcal L_0}f_t^\rho(z_t).
\end{equation}
Hence, the feedback supplied by \(\mathtt{FOTZO}_{\mathtt{mode}}\) to \(\mathcal B\) is valid delayed stochastic first-order feedback for \(f_t^\rho\), and therefore
\(
B^{\rho,\mathtt{mode}}
\in
\mathrm{Adv}^{\rho,\mathtt{mode}}.
\)

Taking expectation in \eqref{eq:fotzo-pathwise-transfer} over the learner, feedback-oracle, and perturbation randomness gives
\begin{align}
\mathbb E
\left[
\alpha\sum_{t=1}^T f_t(u_t)
-
\sum_{t=1}^T f_t(x_t)
\right]
&\le
\mathbb E
\left[
\alpha\sum_{t=1}^T f_t^\rho(u_t)
-
\sum_{t=1}^T f_t^\rho(x_t)
\right]
+
{(1+\alpha)\left(1+\frac{D}{r}\right)}M\rho T
\nonumber\\
&\le
\mathcal{DR}_{\alpha,\mathrm{Adv}^{\rho,\mathtt{mode}}}^{T,\mathcal B}
(u_{1:T})
+
{(1+\alpha)\left(1+\frac{D}{r}\right)}M\rho T,
\end{align}
where the last inequality follows because
\(B^{\rho,\mathtt{mode}}\in\mathrm{Adv}^{\rho,\mathtt{mode}}\).
Taking the supremum over \(B\in\mathrm{Adv}\) proves \eqref{eq:generic-delayed-fotzo-transfer}.
\end{proof}
}

\section{{Proofs of the Zeroth-Order Rates for FC~2 in Table~\ref{tab:bandit-zo-positioning-drsubmodular}}}
\label{sec:fotzo-dolil-corollaries}

The generic \(\mathtt{FOTZO}\) transfer can be specialized to \(\mathtt{DOLIL}\) whenever the upper-linearization of the smoothed class uses the gradient of the smoothed reward. {Here \(f^\rho\) is the smoothed and rescaled reward \eqref{eq:smoothed-function-bandit}.} More precisely, throughout this section, suppose that, for every \(\rho\in(0,r)\), the smoothed class \(\mathcal F^\rho\) is upper-linearizable over \(\mathcal K\) with parameters
\[
(\alpha,\beta,h,g_\rho),
\qquad
h:\mathcal K\to\mathcal K,
\qquad
g_\rho(f,z)
:=
\nabla_{\mathcal L_0}f^\rho(z).
\]
Thus, for every \(f\in\mathcal F\) and every \(u,z\in\mathcal K\),
\begin{equation}
\label{eq:fotzo-compatible-upper-linearization}
\alpha f^\rho(u)-f^\rho(h(z))
\le
\beta
\left\langle
\nabla_{\mathcal L_0}f^\rho(z),
u-z
\right\rangle.
\end{equation}
{This condition holds for FC~2 by the argument after Theorem~\ref{thm:delayed-stb-transfer}. It fails for the boosted surrogates of FC~1, FC~3, and FC~4, which Appendix~\ref{app:zo-surrogate-repair} treats separately.}

For \(\mathtt{mode}\in\{1\mathrm P,2\mathrm P\}\), recall from \eqref{eq:fotzo-estimator-properties} that
\begin{equation}
\label{eq:fotzo-dolil-estimator-properties}
\mathbb E
\left[
\widehat g_t^{\mathtt{mode}}
\mid
\mathcal H_t
\right]
=
\nabla_{\mathcal L_0}f_t^\rho(z_t),
\qquad
\left\|
\widehat g_t^{\mathtt{mode}}
\right\|_2
\le
G_{\mathrm{zo}}
\quad
\text{almost surely},
\end{equation}
where
\begin{equation}
\label{eq:fotzo-dolil-estimator-bound}
G_{\mathrm{zo}}
=
\begin{cases}
\dfrac{kH}{\rho},
&
\mathtt{mode}=1\mathrm P,
\\[1.2ex]
kM,
&
\mathtt{mode}=2\mathrm P.
\end{cases}
\end{equation}

Let \(c_1,\ldots,c_T\) denote the order in which the estimated surrogate vectors are processed by \(\mathtt{DOLIL}\), with ties resolved by increasing original indices. 

{The optimized corollaries below tune their parameters to the budgets \(\Delta_\star\), \(P_\star\), and \(d_{\max,\star}\) of Remark~\ref{rem:parameter-knowledge}.}

\subsection{Black-Box {\(\mathtt{DOLIL}\)} Specialization}

{Taking $\mathcal B=\mathtt{DOLIL}(\mathcal A)$ in Theorem~\ref{thm:generic-delayed-fotzo-transfer} gives the following transfer.}

\begin{corollary}[Delayed \(\mathtt{FOTZO}\)--\(\mathtt{DOLIL}\) transfer]
\label{cor:delayed-fotzo-dolil-transfer}
Suppose that the assumptions of Theorem~\ref{thm:generic-delayed-fotzo-transfer} hold. Let \(\mathcal A\) be an immediate-feedback online linear algorithm over \(\mathcal K\) satisfying Assumption~\ref{ass:base-linear-guarantee}. Then, for every \(\mathtt{mode}\in\{1\mathrm P,2\mathrm P\}\) and every \(u_{1:T}\in\mathcal K^T\),
\begin{equation}
\label{eq:delayed-fotzo-dolil-transfer}
\begin{aligned}
\mathcal{DR}_{\alpha,\mathrm{Adv}}^{
T,\mathtt{FOTZO}_{\mathtt{mode}}(\mathtt{DOLIL}(\mathcal A))
}
(u_{1:T})
&\le
{(1+\alpha)\left(1+\frac{D}{r}\right)}M\rho T
+
\beta
\sup_{B\in\mathrm{Adv}^{\rho,\mathtt{mode}}}
\mathbb E\Bigl[
\mathcal B_{\mathcal A}
\left(
u_{1:T};
\widehat g_{c_1:c_T}^{\mathtt{mode}}
\right)
\\
&\hspace{52mm}
+
G_{\mathrm{zo}}\Delta_{\mathcal A}
+
G_{\mathrm{zo}}
C_T
\left(
u_{1:T};
c_{1:T}
\right)
\Bigr].
\end{aligned}
\end{equation}
\end{corollary}

\begin{proof}
Applying Theorem~\ref{thm:generic-delayed-fotzo-transfer} with
\[
\mathcal B
=
\mathtt{DOLIL}(\mathcal A)
\]
gives
\begin{align}
&
\mathcal{DR}_{\alpha,\mathrm{Adv}}^{
T,\mathtt{FOTZO}_{\mathtt{mode}}(\mathtt{DOLIL}(\mathcal A))
}
(u_{1:T})
\le
{(1+\alpha)\left(1+\frac{D}{r}\right)}M\rho T
+
\mathcal{DR}_{\alpha,\mathrm{Adv}^{\rho,\mathtt{mode}}}^{
T,\mathtt{DOLIL}(\mathcal A)
}
(u_{1:T}).
\label{eq:fotzo-dolil-blackbox-proof-start}
\end{align}
It remains to bound the delayed regret of \(\mathtt{DOLIL}(\mathcal A)\) on the smoothed problem.

Fix an arbitrary realized adversary
\[
B\in\mathrm{Adv}^{\rho,\mathtt{mode}}.
\]
At round \(t\), \(\mathtt{DOLIL}\) selects \(z_t\in\mathcal K\), plays
\[
x_t=h(z_t),
\]
and receives the delayed estimator \(\widehat g_t^{\mathtt{mode}}\). By \eqref{eq:fotzo-compatible-upper-linearization},
\begin{align}
\alpha f_t^\rho(u_t)-f_t^\rho(h(z_t))
&\le
\beta
\left\langle
\nabla_{\mathcal L_0}f_t^\rho(z_t),
u_t-z_t
\right\rangle.
\label{eq:fotzo-dolil-smoothed-linearization}
\end{align}
Since \(u_t-z_t\) is \(\mathcal H_t\)-measurable, conditional unbiasedness in \eqref{eq:fotzo-dolil-estimator-properties} gives
\begin{align}
\left\langle
\nabla_{\mathcal L_0}f_t^\rho(z_t),
u_t-z_t
\right\rangle
&=
\mathbb E
\left[
\left\langle
\widehat g_t^{\mathtt{mode}},
u_t-z_t
\right\rangle
\middle|
\mathcal H_t
\right].
\label{eq:fotzo-dolil-unbiased-linearization}
\end{align}
Summing over \(t\in[T]\) and using the tower property yields
\begin{align}
&
\mathbb E
\left[
\alpha\sum_{t=1}^T f_t^\rho(u_t)
-
\sum_{t=1}^T f_t^\rho(h(z_t))
\right]
\le
\beta
\mathbb E
\left[
\sum_{t=1}^T
\left\langle
\widehat g_t^{\mathtt{mode}},
u_t-z_t
\right\rangle
\right].
\label{eq:fotzo-dolil-expected-linearization-sum}
\end{align}

Since \(c_1,\ldots,c_T\) is a permutation of \([T]\),
\begin{align}
\sum_{t=1}^T
\left\langle
\widehat g_t^{\mathtt{mode}},
u_t-z_t
\right\rangle
&=
\sum_{n=1}^T
\left\langle
\widehat g_{c_n}^{\mathtt{mode}},
u_{c_n}-z_{c_n}
\right\rangle.
\end{align}
For each \(n\in[T]\), adding and subtracting \(u_n\) and \(y_n\) gives
\begin{align}
\left\langle
\widehat g_{c_n}^{\mathtt{mode}},
u_{c_n}-z_{c_n}
\right\rangle
&=
\left\langle
\widehat g_{c_n}^{\mathtt{mode}},
u_n-y_n
\right\rangle
+
\left\langle
\widehat g_{c_n}^{\mathtt{mode}},
y_n-z_{c_n}
\right\rangle
+
\left\langle
\widehat g_{c_n}^{\mathtt{mode}},
u_{c_n}-u_n
\right\rangle.
\label{eq:fotzo-dolil-arrival-decomposition}
\end{align}

Assumption~\ref{ass:base-linear-guarantee}, applied pathwise with
\[
q_n
=
\widehat g_{c_n}^{\mathtt{mode}},
\qquad
v_n
=
u_n,
\]
gives
\begin{equation}
\sum_{n=1}^T
\left\langle
\widehat g_{c_n}^{\mathtt{mode}},
u_n-y_n
\right\rangle
\le
\mathcal B_{\mathcal A}
\left(
u_{1:T};
\widehat g_{c_1:c_T}^{\mathtt{mode}}
\right).
\label{eq:fotzo-dolil-base-regret-bound}
\end{equation}
Moreover, using
\[
z_{c_n}
=
y_{n-\lambda_n}
\]
and \(\|\widehat g_t^{\mathtt{mode}}\|_2\le G_{\mathrm{zo}}\), we have
\begin{align}
\sum_{n=1}^T
\left\langle
\widehat g_{c_n}^{\mathtt{mode}},
y_n-z_{c_n}
\right\rangle
&\le
G_{\mathrm{zo}}
\sum_{n=1}^T
\left\|
y_n-y_{n-\lambda_n}
\right\|_2
\nonumber\\
&=
G_{\mathrm{zo}}\Delta_{\mathcal A},
\label{eq:fotzo-dolil-prediction-drift-bound}
\end{align}
and
\begin{align}
\sum_{n=1}^T
\left\langle
\widehat g_{c_n}^{\mathtt{mode}},
u_{c_n}-u_n
\right\rangle
&\le
G_{\mathrm{zo}}
\sum_{n=1}^T
\left\|
u_{c_n}-u_n
\right\|_2
\nonumber\\
&=
G_{\mathrm{zo}}
C_T
\left(
u_{1:T};
c_{1:T}
\right).
\label{eq:fotzo-dolil-comparator-drift-bound}
\end{align}

Combining \eqref{eq:fotzo-dolil-expected-linearization-sum}--\eqref{eq:fotzo-dolil-comparator-drift-bound}, and then taking the supremum over
\[
B\in\mathrm{Adv}^{\rho,\mathtt{mode}},
\]
gives
\begin{align}
&
\mathcal{DR}_{\alpha,\mathrm{Adv}^{\rho,\mathtt{mode}}}^{
T,\mathtt{DOLIL}(\mathcal A)
}
(u_{1:T})
\le
\beta
\sup_{B\in\mathrm{Adv}^{\rho,\mathtt{mode}}}
\mathbb E\Bigl[
\mathcal B_{\mathcal A}
\left(
u_{1:T};
\widehat g_{c_1:c_T}^{\mathtt{mode}}
\right)
+
G_{\mathrm{zo}}\Delta_{\mathcal A}
+
G_{\mathrm{zo}}
C_T
\left(
u_{1:T};
c_{1:T}
\right)
\Bigr].
\end{align}
Substituting this inequality into \eqref{eq:fotzo-dolil-blackbox-proof-start} proves \eqref{eq:delayed-fotzo-dolil-transfer}.
\end{proof}

\subsection{Projected \(\mathtt{OGA}\) Specialization}

{With projected $\mathtt{OGA}$ as the base learner, the linear regret and the prediction drift in Corollary~\ref{cor:delayed-fotzo-dolil-transfer} can be bounded explicitly.}

\begin{corollary}
\label{cor:delayed-fotzo-oga-base}
Under the assumptions of Corollary~\ref{cor:delayed-fotzo-dolil-transfer}, let \(\mathcal A=\mathtt{OGA}\) over \(\mathcal K\). Then, for every \(u_{1:T}\in\mathcal K^T\) and every \(\eta>0\),
\begin{equation}
\label{eq:delayed-fotzo-oga-base}
\begin{aligned}
\mathcal{DR}_{\alpha,\mathrm{Adv}}^{
T,\mathtt{FOTZO}_{\mathtt{mode}}(\mathtt{DOLIL}(\mathtt{OGA}))
}
(u_{1:T})
&\le
{(1+\alpha)\left(1+\frac{D}{r}\right)}M\rho T
+
\beta
\sup_{B\in\mathrm{Adv}^{\rho,\mathtt{mode}}}
\mathbb E\Bigg[
\frac{D^2}{2\eta}
+
\frac{D}{\eta}P_T(u_{1:T})
\\
&\hspace{28mm}
+
\eta G_{\mathrm{zo}}^2
\left(
\frac{T}{2}
+
d_{\mathrm{tot}}
\right)
+
G_{\mathrm{zo}}
C_T
\left(
u_{1:T};
c_{1:T}
\right)
\Bigg].
\end{aligned}
\end{equation}
\end{corollary}

\begin{proof}
The arrival-ordered projected \(\mathtt{OGA}\) update is
\[
y_{n+1}
=
\Pi_{\mathcal K}
\left(
y_n
+
\eta\widehat g_{c_n}^{\mathtt{mode}}
\right),
\qquad
n\in[T].
\]
{By \eqref{eq:fotzo-dolil-estimator-properties}, \(\|\widehat g_t^{\mathtt{mode}}\|_2\le G_{\mathrm{zo}}\). Lemma~\ref{lem:delayed-oga}(a), applied with \(q_t=\widehat g_t^{\mathtt{mode}}\) and \(G=G_{\mathrm{zo}}\), gives, for every realization,}
\begin{align}
\mathcal B_{\mathtt{OGA}}
\left(
u_{1:T};
\widehat g_{c_1:c_T}^{\mathtt{mode}}
\right)
\nonumber
&\le
\frac{D^2}{2\eta}
+
\frac{D}{\eta}
P_T(u_{1:T})
+
\frac{\eta}{2}
\sum_{n=1}^T
\left\|
\widehat g_{c_n}^{\mathtt{mode}}
\right\|_2^2
\nonumber\\
&\le
\frac{D^2}{2\eta}
+
\frac{D}{\eta}
P_T(u_{1:T})
+
\frac{\eta G_{\mathrm{zo}}^2T}{2}.
\label{eq:fotzo-oga-linear-regret-bound}
\end{align}
{Since \(z_{c_n}=y_{n-\lambda_n}\), Lemma~\ref{lem:delayed-oga}(b) gives
\begin{equation}
\Delta_{\mathtt{OGA}}
=
\sum_{n=1}^T
\left\|
y_n-y_{n-\lambda_n}
\right\|_2
\le
\eta G_{\mathrm{zo}}d_{\mathrm{tot}}.
\label{eq:fotzo-oga-prediction-drift}
\end{equation}
Therefore,}
\[
G_{\mathrm{zo}}\Delta_{\mathtt{OGA}}
\le
\eta G_{\mathrm{zo}}^2d_{\mathrm{tot}}.
\]
Substituting these bounds into Corollary~\ref{cor:delayed-fotzo-dolil-transfer} proves \eqref{eq:delayed-fotzo-oga-base}.
\end{proof}

\subsection{Static Regret}

{For a constant comparator, choosing $\eta$ and $\rho$ as functions of $T$ and the delay budget gives the following static rates.}

\begin{corollary}[Static regret under delayed zeroth-order full-information feedback]
\label{cor:delayed-fotzo-static-oga}
Under the assumptions of Corollary~\ref{cor:delayed-fotzo-oga-base}, {let \(\Delta_\star\ge d_{\mathrm{tot}}(B)\) for every \(B\in\mathrm{Adv}\). Then the choices of \(\eta\) and \(\rho\) in the proof give}
\begin{equation}
\label{eq:delayed-fotzo-static-rates}
\mathcal R_{\alpha,\mathrm{Adv}}^{
T,\mathtt{FOTZO}_{1\mathrm P}(\mathtt{DOLIL}(\mathtt{OGA}))
}
=
{O\!\left(
T^{1/2}\bigl(T+\Delta_\star\bigr)^{1/4}
\right)},
\end{equation}
and
\begin{equation}
\label{eq:delayed-fotzo-static-rate-two-point}
\mathcal R_{\alpha,\mathrm{Adv}}^{
T,\mathtt{FOTZO}_{2\mathrm P}(\mathtt{DOLIL}(\mathtt{OGA}))
}
=
O\!\left(
\sqrt{
T+\Delta_\star
}
\right).
\end{equation}
\end{corollary}

\begin{proof}
Fix an arbitrary realized adversary \(B\in\mathrm{Adv}\). Since the adversary is oblivious, the reward sequence is fixed independently of the learner and perturbation randomness. Let \(u^\star\in\mathcal K\) be a maximizer of
\[
u
\longmapsto
\sum_{t=1}^T f_t(u).
\]
Consider the constant comparator sequence
\[
u_1=\cdots=u_T=u^\star.
\]
{Hence}
\[
P_T(u_{1:T})
=
0,
\qquad
C_T
\left(
u_{1:T};
c_{1:T}
\right)
=
0.
\]
Corollary~\ref{cor:delayed-fotzo-oga-base}{, together with \(d_{\mathrm{tot}}(B)\le\Delta_\star\) for every \(B\in\mathrm{Adv}^{\rho,\mathtt{mode}}\),} therefore gives, for every \(\eta>0\),
\begin{align}
\mathcal R_{\alpha,\mathrm{Adv}}^{
T,\mathtt{FOTZO}_{\mathtt{mode}}(\mathtt{DOLIL}(\mathtt{OGA}))
}
&\le
{(1+\alpha)\left(1+\frac{D}{r}\right)}M\rho T
+
\beta
\left[
\frac{D^2}{2\eta}
+
\eta G_{\mathrm{zo}}^2
\left(
\frac{T}{2}
+
\Delta_\star
\right)
\right].
\label{eq:fotzo-static-preoptimization}
\end{align}
Choose
\begin{equation}
\label{eq:fotzo-static-optimal-stepsize}
\eta
=
\frac{D}{
G_{\mathrm{zo}}
\sqrt{
T+2\Delta_\star
}
}.
\end{equation}
Then
\begin{align}
\mathcal R_{\alpha,\mathrm{Adv}}^{
T,\mathtt{FOTZO}_{\mathtt{mode}}(\mathtt{DOLIL}(\mathtt{OGA}))
}
&\le
{(1+\alpha)\left(1+\frac{D}{r}\right)}M\rho T
+
\beta D G_{\mathrm{zo}}
\sqrt{
T+2\Delta_\star
}.
\label{eq:fotzo-static-after-stepsize}
\end{align}

\textnormal{(i) One-point \(\mathtt{FOTZO}\).}
For \(\mathtt{mode}=1\mathrm P\),
\[
G_{\mathrm{zo}}
=
\frac{kH}{\rho}.
\]
{Write
\[
a
:=
(1+\alpha)\left(1+\frac Dr\right)M,
\qquad
b
:=
\beta DkH\sqrt{T+2\Delta_\star}.
\]
Then \eqref{eq:fotzo-static-after-stepsize} states that the regret is at most \(a\rho T+b/\rho\) for every \(\rho\in(0,r)\). In one-point mode, \(|f_t|\le H\) on \(\mathcal K\), every played action lies in \(\mathcal K\), and \(0<\alpha\le1\), so the regret is also at most \(2HT\). Choose
\begin{equation}
\label{eq:fotzo-static-one-point-radius}
\rho
=
\min\left\{\frac r2,\ \sqrt{\frac{b}{aT}}\right\}.
\end{equation}
Lemma~\ref{lem:radius-tuning}, applied with \(c=0\), gives
\[
\mathcal R_{\alpha,\mathrm{Adv}}^{
T,\mathtt{FOTZO}_{1\mathrm P}(\mathtt{DOLIL}(\mathtt{OGA}))
}
\le
\kappa\sqrt{abT}
=
\kappa\sqrt{a\beta DkH}\;
T^{1/2}\bigl(T+2\Delta_\star\bigr)^{1/4},
\qquad
\kappa
=
\max\left\{2,\frac{4H}{ar}\right\}.
\]
Since \(T+2\Delta_\star\le2(T+\Delta_\star)\), this proves \eqref{eq:delayed-fotzo-static-rates}.}

\textnormal{(ii) Two-point \(\mathtt{FOTZO}\).}
For \(\mathtt{mode}=2\mathrm P\),
\[
G_{\mathrm{zo}}
=
kM,
\]
which is independent of \(\rho\). Choose
\begin{equation}
\label{eq:fotzo-static-two-point-radius}
\rho
=
\min
\left\{
\frac{r}{2},
T^{-1}
\right\}.
\end{equation}
Then
\[
\rho T
=
O(1).
\]
It follows from \eqref{eq:fotzo-static-after-stepsize} that
\[
\mathcal R_{\alpha,\mathrm{Adv}}^{
T,\mathtt{FOTZO}_{2\mathrm P}(\mathtt{DOLIL}(\mathtt{OGA}))
}
=
O\!\left(
\sqrt{
T+\Delta_\star
}
\right),
\]
which proves \eqref{eq:delayed-fotzo-static-rate-two-point}.
\end{proof}

\subsection{Dynamic Regret}

{For moving comparators, the corresponding dynamic rates are as follows.}

\begin{corollary}[Dynamic regret under delayed zeroth-order full-information feedback]
\label{cor:delayed-fotzo-dynamic-oga}
Under the assumptions of Corollary~\ref{cor:delayed-fotzo-oga-base},
let \(\Delta_\star\ge d_{\mathrm{tot}}(B)\) and
\(d_{\max,\star}\ge d_{\max}(B)\) for every \(B\in\mathrm{Adv}\),
and let \(P_\star\ge0\). Then the choices of \(\eta\) and \(\rho\)
in the proof give, for every \(u_{1:T}\in\mathcal K^T\) with
\(P_T(u_{1:T})\le P_\star\),
\begin{equation}
\label{eq:delayed-fotzo-dynamic-rate-one-point}
\begin{aligned}
\mathcal{DR}_{\alpha,\mathrm{Adv}}^{
T,\mathtt{FOTZO}_{1\mathrm P}(\mathtt{DOLIL}(\mathtt{OGA}))
}
(u_{1:T})
&=
O\Bigg(
T^{1/2}
\Bigl(
\bigl(T+\Delta_\star\bigr)
\bigl(1+P_\star\bigr)
\Bigr)^{1/4}
+
\sqrt{T d_{\max,\star}P_\star}
\Bigg).
\end{aligned}
\end{equation}
Under Assumption~\ref{ass:in-order-arrivals}, the final term in
\eqref{eq:delayed-fotzo-dynamic-rate-one-point} vanishes.

For the two-point estimator,
\begin{equation}
\label{eq:delayed-fotzo-dynamic-rate-two-point}
\begin{aligned}
&\mathcal{DR}_{\alpha,\mathrm{Adv}}^{
T,\mathtt{FOTZO}_{2\mathrm P}(\mathtt{DOLIL}(\mathtt{OGA}))
}
(u_{1:T})
=
O\Bigg(
\sqrt{
\bigl(T+\Delta_\star\bigr)
\bigl(1+P_\star\bigr)
}
+
\min\bigl\{T,\,d_{\max,\star}P_\star\bigr\}
\Bigg).
\end{aligned}
\end{equation}
Under Assumption~\ref{ass:in-order-arrivals}, the final term in
\eqref{eq:delayed-fotzo-dynamic-rate-two-point} also vanishes.
\end{corollary}

\begin{proof}
Fix \(u_{1:T}\in\mathcal K^T\) with \(P_T(u_{1:T})\le P_\star\).
Corollary~\ref{cor:delayed-fotzo-oga-base}, together with
\(P_T(u_{1:T})\le P_\star\) and
\(d_{\mathrm{tot}}(B)\le\Delta_\star\) for every
\(B\in\mathrm{Adv}^{\rho,\mathtt{mode}}\), gives, for every
\(\eta>0\),
\begin{align}
&
\mathcal{DR}_{\alpha,\mathrm{Adv}}^{
T,\mathtt{FOTZO}_{\mathtt{mode}}(\mathtt{DOLIL}(\mathtt{OGA}))
}
(u_{1:T})
\nonumber\\
&\le
(1+\alpha)\left(1+\frac{D}{r}\right)M\rho T
+
\beta
\sup_{B\in\mathrm{Adv}^{\rho,\mathtt{mode}}}
\mathbb E
\Bigg[
\frac{D^2+2DP_\star}{2\eta}
+
\frac{\eta G_{\mathrm{zo}}^2}{2}
\left(T+2\Delta_\star\right)
\nonumber\\
&\hspace{38mm}
+
G_{\mathrm{zo}}
C_T\left(u_{1:T};c_{1:T}\right)
\Bigg].
\label{eq:fotzo-dynamic-preoptimization}
\end{align}
Choose
\begin{equation}
\label{eq:fotzo-dynamic-optimal-stepsize}
\eta
=
\frac{
\sqrt{D^2+2DP_\star}
}{
G_{\mathrm{zo}}\sqrt{T+2\Delta_\star}
}.
\end{equation}
Then
\begin{align}
&
\mathcal{DR}_{\alpha,\mathrm{Adv}}^{
T,\mathtt{FOTZO}_{\mathtt{mode}}(\mathtt{DOLIL}(\mathtt{OGA}))
}
(u_{1:T})
\nonumber\\
&\le
(1+\alpha)\left(1+\frac{D}{r}\right)M\rho T
+
\beta G_{\mathrm{zo}}
\sqrt{
\left(D^2+2DP_\star\right)
\left(T+2\Delta_\star\right)
}
\nonumber\\
&\quad+
\beta G_{\mathrm{zo}}
\sup_{B\in\mathrm{Adv}^{\rho,\mathtt{mode}}}
\mathbb E
\left[
C_T\left(u_{1:T};c_{1:T}\right)
\right].
\label{eq:fotzo-dynamic-after-stepsize}
\end{align}

Lemma~\ref{lem:comparator-arrival-drift-dmax}, applied to the
comparator sequence with \(N_{\mathrm{out}}\le T\),
\(P_T(u_{1:T})\le P_\star\), and
\(d_{\max}(B)\le d_{\max,\star}\), gives
\[
C_T\left(u_{1:T};c_{1:T}\right)
\le
\min\bigl\{DT,\ 2d_{\max,\star}P_\star\bigr\}.
\]
Consequently,
\begin{align}
&
\mathcal{DR}_{\alpha,\mathrm{Adv}}^{
T,\mathtt{FOTZO}_{\mathtt{mode}}(\mathtt{DOLIL}(\mathtt{OGA}))
}
(u_{1:T})
\nonumber\\
&\le
(1+\alpha)\left(1+\frac{D}{r}\right)M\rho T
+
\beta G_{\mathrm{zo}}
\sqrt{
\left(D^2+2DP_\star\right)
\left(T+2\Delta_\star\right)
}
\nonumber\\
&\quad+
\beta G_{\mathrm{zo}}
\min\bigl\{DT,\ 2d_{\max,\star}P_\star\bigr\}.
\label{eq:fotzo-dynamic-after-drift}
\end{align}
We also write \(D_2:=\max\{D^2,2D\}\), so that
\[
D^2+2DP_\star\le D_2(1+P_\star).
\]

\textnormal{(i) One-point \(\mathtt{FOTZO}\).}
For \(\mathtt{mode}=1\mathrm P\), \(G_{\mathrm{zo}}=kH/\rho\).
Write
\[
a
:=
(1+\alpha)\left(1+\frac Dr\right)M
\]
and
\[
b
:=
\beta kH
\left[
\sqrt{
\left(D^2+2DP_\star\right)
\left(T+2\Delta_\star\right)
}
+
\min\bigl\{DT,\ 2d_{\max,\star}P_\star\bigr\}
\right].
\]
Then \eqref{eq:fotzo-dynamic-after-drift} states that the dynamic
regret is at most \(a\rho T+b/\rho\) for every \(\rho\in(0,r)\).
In one-point mode, \(|f_t|\le H\) on \(\mathcal K\), every played
action lies in \(\mathcal K\), and \(0<\alpha\le1\). Thus, the
dynamic regret is also at most \(2HT\). Choose
\[
\rho
=
\min\left\{
\frac r2,\ \sqrt{\frac{b}{aT}}
\right\}.
\]
Lemma~\ref{lem:radius-tuning}, applied with \(c=0\), bounds the
dynamic regret by \(\kappa\sqrt{abT}\), where
\[
\kappa=\max\left\{2,\frac{4H}{ar}\right\}.
\]
Using \(\sqrt{x+y}\le\sqrt x+\sqrt y\),
\(T+2\Delta_\star\le2(T+\Delta_\star)\), and
\[
\min\{DT,2d_{\max,\star}P_\star\}
\le 2d_{\max,\star}P_\star,
\]
we obtain
\begin{align*}
\kappa\sqrt{abT}
&\le
\kappa\sqrt{a\beta kH}
\Bigg[
(2D_2)^{1/4}\,
T^{1/2}
\Bigl(
\bigl(T+\Delta_\star\bigr)
\bigl(1+P_\star\bigr)
\Bigr)^{1/4}
\\
&\hspace{35mm}
+
\sqrt{2Td_{\max,\star}P_\star}
\Bigg],
\end{align*}
which proves \eqref{eq:delayed-fotzo-dynamic-rate-one-point}.

If Assumption~\ref{ass:in-order-arrivals} holds, then \(c_n=n\)
for every \(n\in[T]\), and hence
\(C_T(u_{1:T};c_{1:T})=0\). The same argument then applies with
\[
b=
\beta kH
\sqrt{
(D^2+2DP_\star)(T+2\Delta_\star)
},
\]
and the term \(\sqrt{2Td_{\max,\star}P_\star}\) does not appear.

\textnormal{(ii) Two-point \(\mathtt{FOTZO}\).}
For \(\mathtt{mode}=2\mathrm P\), \(G_{\mathrm{zo}}=kM\), which
does not depend on \(\rho\). Choose
\[
\rho
=
\min\left\{
\frac r2,\ T^{-1}
\right\}.
\]
Then \(\rho T\le1\), so the first term of
\eqref{eq:fotzo-dynamic-after-drift} is at most
\((1+\alpha)(1+D/r)M\). The second term satisfies
\[
\begin{aligned}
&\beta kM
\sqrt{
\left(D^2+2DP_\star\right)
\left(T+2\Delta_\star\right)
}
\\
&\quad\le
\beta kM\sqrt{2D_2}\,
\sqrt{
\bigl(T+\Delta_\star\bigr)
\bigl(1+P_\star\bigr)
}.
\end{aligned}
\]
The third term satisfies
\[
\begin{aligned}
&\beta kM\min\{DT,2d_{\max,\star}P_\star\}
\\
&\quad\le
\beta kM\max\{D,2\}
\min\{T,d_{\max,\star}P_\star\}.
\end{aligned}
\]
Substituting these three bounds into
\eqref{eq:fotzo-dynamic-after-drift} proves
\eqref{eq:delayed-fotzo-dynamic-rate-two-point}.
Under Assumption~\ref{ass:in-order-arrivals},
\(C_T(u_{1:T};c_{1:T})=0\), so the third term does not appear.
\end{proof}

{

\section{{Proofs of the Zeroth-Order Rates for FC~1, FC~3, and FC~4 in Table~\ref{tab:bandit-zo-positioning-drsubmodular}}}
\label{app:zo-surrogate-repair}

{This appendix proves the zeroth-order guarantees for FC~1, FC~3, and FC~4 in Table~\ref{tab:bandit-zo-positioning-drsubmodular}. For these classes, the surrogate $g(f,z)$ is the gradient of an auxiliary potential rather than $\nabla_{\mathcal L_0}f(z)$, so the estimator of Section~\ref{sec:delayed-fotzo} cannot be used directly. We estimate the auxiliary surrogate from value queries at rescaled points of $\mathcal K$, with the notation $S_\rho$, $a_\rho$, $f^\rho$, $\mathcal L_0$, $k$, $\mathbb B_0$, $\mathbb S_0$, and $\nabla_{\mathcal L_0}$ of Section~\ref{sec:delayed-bandit}.

\subsection{Setting and assumptions}

Let \(\mathcal K\subseteq[0,1]^d\) be nonempty, compact, and convex. FC~1 requires \(\mathbf 0\in\mathcal K\), FC~3 requires \(\mathcal K\) to be down-closed, and FC~4 imposes no further condition on \(\mathcal K\). Each reward satisfies the cube assumptions of Section~\ref{sec:prelim}, and \(f_t\) is \(M\)-Lipschitz on \(\mathcal K\). The one-point estimator additionally requires \(0\le f_t(x)\le H\) on \(\mathcal K\). As in Assumption~\ref{ass:oblivious-delayed-zeroth-order}, the rewards and delays are fixed before the learner draws its auxiliary surrogate samples and perturbation directions. Value queries are exact and may be made at feasible points other than the played action, and the two queries of the two-point estimator evaluate the same \(f_t\). The delays and the quantities \(d_{\mathrm{tot}}\), \(d_{\max}\), \(m(t)\), \(c_{1:T}\), and \(\lambda_{1:T}\) are as in Section~\ref{sec:prelim}, where \(d_t\) is the delay until all values needed for the surrogate of round \(t\) have arrived. As in Section~\ref{sec:delayed-bandit}, we assume \(k\ge1\), and we take \(0<\rho\le r/2\). The cube extension of \(f_t^\rho\) is defined by the same expression as \eqref{eq:smoothed-function-bandit}, with \(x\in[0,1]^d\).
}

\subsection{Feasibility and preservation of the function classes}

{The rescaled perturbed points are feasible, and smoothing with rescaling preserves the assumptions of the three classes. Both facts are stated in \cite[Section~5 and Remark~1]{pedramfar2026linearizable}, which covers \(\gamma\)-weakly up-concave rewards with respect to their own gradient. DR-submodularity is the case \(\gamma=1\). We record them in the form used below.}

\begin{lemma}[{\cite[Remark~1]{pedramfar2026linearizable}}]
\label{lem:zo-repair-geometry}
For every \(x\in\mathcal K\) and \(\xi\in\mathbb B_0\), \(S_\rho(x)+\rho\xi\in\mathcal K\). Moreover, the cube extension of \(f_t^\rho\) is nonnegative and DR-submodular on \([0,1]^d\) and is monotone for FC~1, and \(f_t^\rho\) is \(a_\rho M\)-Lipschitz on \(\mathcal K\).
\end{lemma}

\subsection{The required surrogates}

Fix
\[
\underline x\in\arg\min_{x\in\mathcal K}\|x\|_\infty.
\]
For FC~4, assume \(\|\underline x\|_\infty<1\) when a positive approximation coefficient is required; otherwise its zero-coefficient regret is nonpositive. For \(s\in[0,1]\), define
\[
p_1(z,s):=sz,
\qquad
p_3(z,s):=\mathbf1-e^{-sz},
\qquad
p_4(z,s):=\underline x+\frac{s}{2}(z-\underline x),
\]
where exponentials are coordinatewise, and define
\[
W_1(z,s):=I,
\qquad
W_3(z,s):=\operatorname{diag}(e^{-sz}),
\qquad
W_4(z,s):=I.
\]
The scalar sampling densities are
\[
w_1(s)=w_3(s):=\frac{e^{s-1}}{1-e^{-1}},
\qquad
w_4(s):=\frac{1}{3(1-s/2)^3}.
\]
They integrate to one:
\[
\int_0^1w_1(s)\,ds=1,
\qquad
\int_0^1w_4(s)\,ds
=
\frac{(1-1/2)^{-2}-1}{3}
=
1.
\]

For a transformed reward \(\phi\), introduce the potentials
\begin{align*}
F_{1,\phi}(z)
&:=
\int_0^1
\frac{w_1(s)}{s}
\bigl(\phi(sz)-\phi(0)\bigr)\,ds,
\\
F_{3,\phi}(z)
&:=
\int_0^1
\frac{w_3(s)}{s}
\bigl(\phi(\mathbf1-e^{-sz})-\phi(0)\bigr)\,ds,
\\
F_{4,\phi}(z)
&:=
\int_0^1
\frac{2w_4(s)}{s}
\bigl(\phi(p_4(z,s))-\phi(\underline x)\bigr)\,ds.
\end{align*}
The differences in parentheses are \(O(s)\), by Lipschitz continuity along the feasible query paths, so these improper integrals are well-defined.

The upper-linearization certificates of \cite[Lemmas~2--3]{pedramfar2024linearizable} and \cite[Theorem~1]{lu2026upper}, applied to \(\phi\), give
\begin{equation}
\label{eq:zo-repair-certificate}
\alpha_j\phi(u)-\phi(h_j(z))
\le
\beta_j
\langle g_j(\phi,z),u-z\rangle,
\qquad
g_j(\phi,z):=P_{\mathcal L_0}\nabla F_{j,\phi}(z),
\end{equation}
for \(j\in\{1,3,4\}\), with
\begin{align*}
(\alpha_1,\beta_1,h_1(z))
&=
(1-e^{-1},\,1-e^{-1},\,z),
\\
(\alpha_3,\beta_3,h_3(z))
&=
(e^{-1},\,1-e^{-1},\,\mathbf1-e^{-z}),
\\
(\alpha_4,\beta_4,h_4(z))
&=
\left(
\frac{1-\|\underline x\|_\infty}{4},
\,\frac38,
\,\frac{z+\underline x}{2}
\right).
\end{align*}
Projection does not change the certificates, since \(u-z\in\mathcal L_0\).

\begin{lemma}
\label{lem:zo-repair-surrogate}
For each of these three classes, the query point \(p_j(z,s)\) and action \(h_j(z)\) belong to \(\mathcal K\), \(\|W_j(z,s)\|_{\mathrm{op}}\le1\), and
\begin{equation}
\label{eq:zo-repair-query-representation}
g_j(\phi,z)
=
\mathbb E_{Z\sim w_j}
\left[
W_j(z,Z)\nabla_{\mathcal L_0}\phi(p_j(z,Z))
\right].
\end{equation}
\end{lemma}

\begin{proof}
For FC~1, feasibility follows from convexity and \(0\in\mathcal K\). For FC~3,
\[
0\le\mathbf1-e^{-sz}\le sz\le z
\]
coordinatewise, so down-closedness gives feasibility; setting \(s=1\) also proves feasibility of \(h_3(z)\). For FC~4, both the query and the action are convex combinations of \(z\) and \(\underline x\). The operator-norm bound is immediate for \(W_1,W_4\); for \(W_3\), every diagonal entry belongs to \((0,1]\).

Differentiating the potentials gives
\begin{align*}
\nabla F_{1,\phi}(z)
&=
\int_0^1
w_1(s)\nabla\phi(sz)\,ds,
\\
\nabla F_{3,\phi}(z)
&=
\int_0^1
w_3(s)\operatorname{diag}(e^{-sz})
\nabla\phi(\mathbf1-e^{-sz})\,ds,
\\
\nabla F_{4,\phi}(z)
&=
\int_0^1
w_4(s)\nabla\phi(p_4(z,s))\,ds.
\end{align*}
In the first two expressions, the chain rule contributes a factor \(s\), cancelling \(1/s\); in the third, it contributes \(s/2\), cancelling \(2/s\). After this cancellation, the integrands are bounded by an integrable density times a finite gradient bound, justifying differentiation under the integrals.

For FC~1 and FC~4, applying \(P_{\mathcal L_0}\) directly gives \eqref{eq:zo-repair-query-representation}. For FC~3, let
\[
J:=\{i:\exists x\in\mathcal K,\ x_i>0\}.
\]
Down-closedness implies that a positive multiple of \(e_i\) belongs to \(\mathcal K\) for each \(i\in J\), while every point of \(\mathcal K\) has zero coordinates outside \(J\). Since \(0\in\mathcal K\),
\[
\mathcal L_0
=
\operatorname{span}\{e_i:i\in J\}.
\]
Consequently, \(P_{\mathcal L_0}\) is a coordinate projection and commutes with the diagonal matrix \(W_3(z,s)\). Hence
\[
P_{\mathcal L_0}W_3(z,s)\nabla\phi(p_3(z,s))
=
W_3(z,s)P_{\mathcal L_0}\nabla\phi(p_3(z,s)),
\]
proving the claimed representation also in this case.
\end{proof}

\subsection{Algorithm and surrogate estimation}

Fix a class \(j\in\{1,3,4\}\), a mode \(\mathtt m\in\{\mathtt{1P},\mathtt{2P}\}\), a radius \(0<\rho\le r/2\), and a constant stepsize \(\eta>0\). Initialize a projected online gradient-ascent learner at \(y_1\in\mathcal K\). At each real round \(t\), perform the following operations.

\begin{enumerate}

\item Let \(z_t\in\mathcal K\) be the current prediction of the linear learner, using only feedback processed before round \(t\), and play
\[
x_t:={h_j(z_t)}.
\]

\item Independently draw \(Z_t\) with density \(w_j\) and \(v_t\sim\operatorname{Unif}(\mathbb S_0)\), conditionally on the history before these draws. Set
\[
p_t:=p_j(z_t,Z_t),
\qquad
q_t:=S_\rho(p_t).
\]

\item In one-point mode, query \(f_t(q_t+\rho v_t)\). In two-point mode, query both \(f_t(q_t+\rho v_t)\) and \(f_t(q_t-\rho v_t)\).

\item Store \(z_t,Z_t,v_t\). Once the required values arrive, construct
\[
\widehat b_t^{\,\mathtt{1P}}
:=
\frac{a_\rho k}{\rho}
f_t(q_t+\rho v_t)v_t
\]
or
\[
\widehat b_t^{\,\mathtt{2P}}
:=
\frac{a_\rho k}{2\rho}
\bigl(
f_t(q_t+\rho v_t)-f_t(q_t-\rho v_t)
\bigr)v_t,
\]
and let
\[
\widehat s_t
:=
W_j(z_t,Z_t)\widehat b_t^{\,\mathtt m}.
\]

\item At the end of each round, process every available packet in the specified arrival order. If the packet from round \(t\) is the \(n\)-th processed packet, update
\[
y_{n+1}
:=
\Pi_{\mathcal K}(y_n+\eta\widehat s_t).
\]

\end{enumerate}

{Each round uses one or two value queries, and the potentials \(F_{j,\phi}\) appear only in the analysis. The next lemma shows that these queries are feasible and give a bounded, conditionally unbiased estimate of the surrogate.}

\begin{lemma}
\label{lem:zo-repair-estimator}
All played actions and value-query points are feasible. If \(\mathcal H_t\) is the history before drawing \(Z_t,v_t\), then
\begin{equation}
\label{eq:zo-repair-unbiased}
\mathbb E[\widehat s_t\mid\mathcal H_t]
=
g_j(f_t^\rho,z_t).
\end{equation}
Moreover, almost surely,
\begin{equation}
\label{eq:zo-repair-norm}
\|\widehat s_t\|_2
\le
G_{\mathtt m},
\qquad
G_{\mathtt{1P}}:=\frac{kH}{\rho},
\qquad
G_{\mathtt{2P}}:=kM.
\end{equation}
\end{lemma}

\begin{proof}
The preceding lemmas give \(h_j(z_t),p_t\in\mathcal K\). Hence the action is feasible, and
\[
q_t\pm\rho v_t
=
a_\rho p_t+\frac{\rho}{r}(c\pm rv_t)
\in\mathcal K.
\]

For a point \(q\) with \(q+\rho\mathbb B_0\subseteq\mathcal K\), write
\[
\hat f_t(q)
:=
\mathbb E_{\xi\sim\operatorname{Unif}(\mathbb B_0)}
f_t(q+\rho\xi).
\]
{The ball-smoothing identity \cite[Lemma~1]{flaxman2005online}, applied in the \(k\)-dimensional space \(\mathcal L_0\), gives
\begin{equation}
\label{eq:zo-repair-ball-smoothing}
\nabla_{\mathcal L_0}\hat f_t(q)
=
\frac{k}{\rho}
\mathbb E_{v\sim\operatorname{Unif}(\mathbb S_0)}
[f_t(q+\rho v)v].
\end{equation}}

Since \(f_t^\rho=\hat f_t\circ S_\rho\), the chain rule gives
\[
\nabla_{\mathcal L_0}f_t^\rho(p)
=
a_\rho\nabla_{\mathcal L_0}\hat f_t(S_\rho(p)).
\]
Conditionally on \(\mathcal H_t,Z_t\), the query center \(q_t\) is fixed and \(v_t\) is uniform. Thus
\[
\mathbb E[
\widehat b_t^{\,\mathtt{1P}}
\mid
\mathcal H_t,Z_t
]
=
\nabla_{\mathcal L_0}f_t^\rho(p_t).
\]
For the two-point estimator, symmetry of the sphere implies
\[
\mathbb E_v[f_t(q-\rho v)v]
=
-\mathbb E_v[f_t(q+\rho v)v],
\]
which gives the same conditional mean:
\[
\mathbb E[
\widehat b_t^{\,\mathtt{2P}}
\mid
\mathcal H_t,Z_t
]
=
\nabla_{\mathcal L_0}f_t^\rho(p_t).
\]
Applying the tower property and Lemma~\ref{lem:zo-repair-surrogate},
\begin{align*}
\mathbb E[\widehat s_t\mid\mathcal H_t]
&=
\mathbb E_{Z_t}\!\left[
W_j(z_t,Z_t)
\nabla_{\mathcal L_0}f_t^\rho(p_j(z_t,Z_t))
\mid\mathcal H_t
\right]
\\
&=
g_j(f_t^\rho,z_t).
\end{align*}

For the one-point estimator,
\[
\|\widehat b_t^{\,\mathtt{1P}}\|_2
\le
\frac{a_\rho kH}{\rho}
\le
\frac{kH}{\rho}.
\]
For the two-point estimator, both queries lie in \(\mathcal K\), so
\[
|f_t(q_t+\rho v_t)-f_t(q_t-\rho v_t)|
\le
2M\rho.
\]
Consequently,
\[
\|\widehat b_t^{\,\mathtt{2P}}\|_2
\le
a_\rho kM
\le
kM.
\]
Multiplication by \(W_j(z_t,Z_t)\) does not increase either norm.
\end{proof}

\subsection{Transfer back to the original rewards}

Fix a class and abbreviate \(\alpha=\alpha_j\), \(\beta=\beta_j\), and \(h=h_j\). For a comparator sequence \(u_{1:T}\in\mathcal K^T\) fixed independently of the learner's randomness, let
\[
P_T
:=
\sum_{t=2}^T\|u_t-u_{t-1}\|_2,
\]
and
\[
R_\alpha(u_{1:T})
:=
\mathbb E\!\left[
\sum_{t=1}^T
\bigl(
\alpha f_t(u_t)-f_t(x_t)
\bigr)
\right].
\]
Define
\[
\varepsilon_\rho
:=
{(1+\alpha)\left(1+\frac Dr\right)M\rho
\le
2\left(1+\frac Dr\right)M\rho}.
\]

\begin{lemma}
\label{lem:zo-repair-reward-transfer}
For every such comparator sequence,
\begin{equation}
\label{eq:zo-repair-linear-transfer}
R_\alpha(u_{1:T})
\le
\varepsilon_\rho T
+
\beta\mathbb E
\sum_{t=1}^T
\langle\widehat s_t,u_t-z_t\rangle.
\end{equation}
\end{lemma}

\begin{proof}
For every \(u\in\mathcal K\), feasibility and Lipschitz continuity imply
\begin{align*}
|f_t^\rho(u)-f_t(u)|
&\le
M\mathbb E_\xi
\|S_\rho(u)+\rho\xi-u\|_2
\\
&\le
M\left(
\frac{\rho}{r}\|c-u\|_2+\rho
\right)
\\
&\le
M\rho\left(1+\frac Dr\right).
\end{align*}
{The played action is \(x_t=h(z_t)\in\mathcal K\). Applying the preceding display with \(u=h(z_t)\) gives
\begin{equation}
\label{eq:zo-repair-action-error}
|f_t^\rho(h(z_t))-f_t(x_t)|
\le
\left(1+\frac Dr\right)M\rho.
\end{equation}
Now decompose
\begin{equation}
\label{eq:zo-repair-three-terms}
\alpha f_t(u_t)-f_t(x_t)
=
\alpha\bigl(f_t(u_t)-f_t^\rho(u_t)\bigr)
+
\bigl(\alpha f_t^\rho(u_t)-f_t^\rho(h(z_t))\bigr)
+
\bigl(f_t^\rho(h(z_t))-f_t(x_t)\bigr).
\end{equation}
The first term is at most \(\alpha M\rho(1+D/r)\) by the preceding display, the second is at most \(\beta\langle g_j(f_t^\rho,z_t),u_t-z_t\rangle\) by \eqref{eq:zo-repair-certificate} applied with \(u=u_t\) and \(z=z_t\), and the third is at most \((1+D/r)M\rho\) by \eqref{eq:zo-repair-action-error}. By the definition of \(\varepsilon_\rho\), this gives, pointwise,
\begin{equation}
\label{eq:zo-repair-pointwise}
\alpha f_t(u_t)-f_t(x_t)
\le
\varepsilon_\rho
+
\beta
\langle g_j(f_t^\rho,z_t),u_t-z_t\rangle.
\end{equation}}
The vector \(u_t-z_t\) is \(\mathcal H_t\)-measurable. Therefore \eqref{eq:zo-repair-unbiased} yields
\[
\mathbb E
\langle g_j(f_t^\rho,z_t),u_t-z_t\rangle
=
\mathbb E
\langle\widehat s_t,u_t-z_t\rangle.
\]
{Taking expectations in \eqref{eq:zo-repair-pointwise}, substituting this identity, and summing over \(t\in[T]\) proves \eqref{eq:zo-repair-linear-transfer}.} {Unbiasedness is applied round by round, before Lemma~\ref{lem:delayed-oga} reorders the sum by arrival time.}
\end{proof}

\subsection{Static and dynamic regret bounds}

{Combining Lemma~\ref{lem:zo-repair-reward-transfer} with Lemma~\ref{lem:delayed-oga} gives the following bound, where $P_T:=P_T(u_{1:T})$ and $C_T:=C_T(u_{1:T};c_{1:T})$.}

\begin{theorem}
\label{thm:zo-repair-regret}
Under the assumptions of this appendix, the algorithm described above satisfies, for every fixed comparator sequence and every \(\eta>0\),
\begin{equation}
\label{eq:zo-repair-master}
R_\alpha(u_{1:T})
\le
\varepsilon_\rho T
+
\beta
\left[
\frac{D^2+2DP_T}{2\eta}
+
\frac{\eta G_{\mathtt m}^2}{2}
(T+2d_{\mathrm{tot}})
+
G_{\mathtt m}\mathbb E[C_T]
\right].
\end{equation}
In particular, {for budgets \(\Delta_\star\ge d_{\mathrm{tot}}\) and \(P_\star\ge P_T\),} the stepsize
\[
\eta
=
\frac{\sqrt{D^2+2D{P_\star}}}
{G_{\mathtt m}\sqrt{T+2{\Delta_\star}}}
\]
gives
\begin{align}
\label{eq:zo-repair-optimized}
R_\alpha(u_{1:T})
\le{}&
\varepsilon_\rho T
+
\beta G_{\mathtt m}
\sqrt{(D^2+2D{P_\star})(T+2{\Delta_\star})}
\nonumber\\
&+
{\beta G_{\mathtt m}
\min\{DT,\,2d_{\max}P_T\}}.
\end{align}
The last term can be omitted under in-order arrivals.
\end{theorem}

\begin{proof}
{By Lemma~\ref{lem:zo-repair-estimator}, \(\|\widehat s_t\|_2\le G_{\mathtt m}\) almost surely, and the learner is projected \(\mathtt{OGA}\) processing \(\widehat s_t\) in arrival order with \(z_t=y_{m(t)}\). Lemma~\ref{lem:delayed-oga}(c), applied with \(q_t=\widehat s_t\) and \(G=G_{\mathtt m}\), therefore gives, for every realization,
\[
\sum_{t=1}^T
\langle\widehat s_t,u_t-z_t\rangle
\le
\frac{D^2+2DP_T}{2\eta}
+
\frac{\eta G_{\mathtt m}^2}{2}(T+2d_{\mathrm{tot}})
+
G_{\mathtt m}C_T.
\]
Taking expectations and substituting into \eqref{eq:zo-repair-linear-transfer} from Lemma~\ref{lem:zo-repair-reward-transfer} gives \eqref{eq:zo-repair-master}. For the optimized bound,} {write \(A_\star:=D^2+2DP_\star\) and \(B_\star:=T+2\Delta_\star\). Since \(P_T\le P_\star\) and \(d_{\mathrm{tot}}\le\Delta_\star\), the two terms depending on \(\eta\) satisfy
\[
\frac{D^2+2DP_T}{2\eta}
+
\frac{\eta G_{\mathtt m}^2}{2}(T+2d_{\mathrm{tot}})
\le
\frac{A_\star}{2\eta}
+
\frac{\eta G_{\mathtt m}^2B_\star}{2}.
\]
At \(\eta=\sqrt{A_\star}/(G_{\mathtt m}\sqrt{B_\star})\), each of the two terms on the right equals \(\tfrac12G_{\mathtt m}\sqrt{A_\star B_\star}\), so their sum is \(G_{\mathtt m}\sqrt{A_\star B_\star}\).}
{Finally, Lemma~\ref{lem:comparator-arrival-drift-dmax} and \(N_{\mathrm{out}}\le T\) give \(C_T\le\min\{DT,2d_{\max}P_T\}\) for every realization, so \(G_{\mathtt m}\mathbb E[C_T]\le G_{\mathtt m}\min\{DT,2d_{\max}P_T\}\). Under in-order arrivals, \(c_n=n\) and hence \(C_T=0\). Substituting these two bounds into \eqref{eq:zo-repair-master} proves \eqref{eq:zo-repair-optimized}.}
\end{proof}

{Choosing the smoothing radius by Lemma~\ref{lem:radius-tuning} in one-point mode, and as \(\min\{r/2,T^{-1}\}\) in two-point mode, gives the following rates.}

\begin{corollary}
\label{cor:zo-repair-rates}
Treat \(D,r,k,M,H,\alpha,\beta\) as fixed constants{. Let \(\Delta_\star\ge d_{\mathrm{tot}}\), \(P_\star\ge P_T\), and \(d_{\max,\star}\ge d_{\max}\) be budgets, and write \(\Lambda_\star:=1+P_\star\)}. With the stepsize from Theorem~\ref{thm:zo-repair-regret}, one-point feedback with
{\begin{gather*}
\rho=\min\left\{\frac r2,\ \sqrt{\frac{b}{aT}}\right\},
\qquad
a:=(1+\alpha)\left(1+\frac Dr\right)M,
\\
b:=\beta kH\left[\sqrt{(D^2+2DP_\star)(T+2\Delta_\star)}+\min\{DT,2d_{\max,\star}P_\star\}\right],
\end{gather*}}
satisfies
\begin{equation}
\label{eq:zo-repair-one-point-rate}
R_\alpha(u_{1:T})
\le
{O\!\left(
T^{1/2}\bigl((T+\Delta_\star)\Lambda_\star\bigr)^{1/4}
+
\sqrt{Td_{\max,\star}P_\star}
\right)}.
\end{equation}
Two-point feedback with
\[
\rho=\min\{r/2,T^{-1}\}
\]
satisfies
\begin{equation}
\label{eq:zo-repair-two-point-rate}
R_\alpha(u_{1:T})
\le
O\!\left(
\sqrt{(T+\Delta_\star)\Lambda_\star}
+
{\min\{T,\,d_{\max,\star}P_\star\}}
\right).
\end{equation}
Under in-order arrivals, the final term in each bound is absent{, and in one-point mode \(b\) is taken without its last term}.
\end{corollary}

\begin{proof}
{Write \(D_2:=\max\{D^2,2D\}\), so that \(D^2+2DP_\star\le D_2\Lambda_\star\). Recall that \(\varepsilon_\rho=(1+\alpha)(1+D/r)M\rho=a\rho\).

For one-point feedback, \(G_{\mathtt{1P}}=kH/\rho\). Hence \eqref{eq:zo-repair-optimized}, together with \(P_T\le P_\star\) and \(d_{\max}\le d_{\max,\star}\) in its last term, gives \(R_\alpha(u_{1:T})\le a\rho T+b/\rho\) for every \(\rho\in(0,r)\). The played actions \(x_t=h_j(z_t)\) lie in \(\mathcal K\), \(|f_t|\le H\) on \(\mathcal K\), and \(0<\alpha\le1\), so \(R_\alpha(u_{1:T})\le2HT\). Lemma~\ref{lem:radius-tuning}, applied with \(c=0\), gives \(R_\alpha(u_{1:T})\le\kappa\sqrt{abT}\) with \(\kappa=\max\{2,4H/(ar)\}\). Using \(\sqrt{x+y}\le\sqrt x+\sqrt y\), \(T+2\Delta_\star\le2(T+\Delta_\star)\), and \(\min\{DT,2d_{\max,\star}P_\star\}\le2d_{\max,\star}P_\star\), we obtain
\[
\kappa\sqrt{abT}
\le
\kappa\sqrt{a\beta kH}
\left[
(2D_2)^{1/4}T^{1/2}\bigl((T+\Delta_\star)\Lambda_\star\bigr)^{1/4}
+
\sqrt{2Td_{\max,\star}P_\star}
\right],
\]
which proves \eqref{eq:zo-repair-one-point-rate}. Under in-order arrivals, the last term of \(b\) is absent, and so is the last term of this bound.

For two-point feedback, \(G_{\mathtt{2P}}=kM\) does not depend on \(\rho\), and \(\rho T\le1\). Hence \(\varepsilon_\rho T\le a\le2(1+D/r)M\). The square-root term of \eqref{eq:zo-repair-optimized} is at most \(\beta kM\sqrt{2D_2(T+\Delta_\star)\Lambda_\star}\), and the last term is at most \(\beta kM\max\{D,2\}\min\{T,d_{\max,\star}P_\star\}\). Substituting these bounds into \eqref{eq:zo-repair-optimized} proves \eqref{eq:zo-repair-two-point-rate}.}
\end{proof}

{For a constant comparator, Theorem~\ref{thm:zo-repair-regret} gives the following static rates.}

\begin{corollary}
\label{cor:zo-repair-static}
For an oblivious reward sequence, define expected static regret by
\[
R_\alpha^{\mathrm{stat}}
:=
\mathbb E\!\left[
\alpha\max_{u\in\mathcal K}
\sum_{t=1}^T f_t(u)
-
\sum_{t=1}^T f_t(x_t)
\right].
\]
{Let \(\Delta_\star\ge d_{\mathrm{tot}}\), and choose}
\[
\eta
=
\frac{D}
{G_{\mathtt m}\sqrt{T+2\Delta_\star}}.
\]
{In one-point mode, choose \(\rho=\min\{r/2,\sqrt{b/(aT)}\}\), where \(a=(1+\alpha)(1+D/r)M\) and \(b=\beta DkH\sqrt{T+2\Delta_\star}\). In two-point mode, choose \(\rho=\min\{r/2,T^{-1}\}\). Then} the one-point and two-point constructions satisfy, respectively,
\[
R_\alpha^{\mathrm{stat}}
\le
{O\bigl(T^{1/2}(T+\Delta_\star)^{1/4}\bigr)},
\]
and
\[
R_\alpha^{\mathrm{stat}}
\le
O(\sqrt{T+\Delta_\star}).
\]
\end{corollary}

\begin{proof}
Continuity and compactness ensure that a maximizer
\[
u^\star
\in
\arg\max_{u\in\mathcal K}
\sum_{t=1}^T f_t(u)
\]
exists. Because the rewards are fixed independently of the learner's randomness, choose \(u^\star\) independently of that randomness. Apply \eqref{eq:zo-repair-master} to \(u_t=u^\star\) for every \(t\). Then \(P_T=C_T=0\){, and \(d_{\mathrm{tot}}\le\Delta_\star\) together with the choice of \(\eta\) gives}
\[
R_\alpha^{\mathrm{stat}}
\le
\varepsilon_\rho T
+
\beta D G_{\mathtt m}
\sqrt{T+2\Delta_\star}.
\]
{For one-point feedback, \(\varepsilon_\rho=a\rho\) and \(G_{\mathtt{1P}}=kH/\rho\), so the preceding display states that \(R_\alpha^{\mathrm{stat}}\le a\rho T+b/\rho\) for every \(\rho\in(0,r)\). The played actions lie in \(\mathcal K\), \(|f_t|\le H\) on \(\mathcal K\), and \(0<\alpha\le1\), so \(R_\alpha^{\mathrm{stat}}\le2HT\). Lemma~\ref{lem:radius-tuning}, applied with \(c=0\), gives
\[
R_\alpha^{\mathrm{stat}}
\le
\kappa\sqrt{abT}
=
\kappa\sqrt{a\beta DkH}\;T^{1/2}\bigl(T+2\Delta_\star\bigr)^{1/4}
=
O\bigl(T^{1/2}(T+\Delta_\star)^{1/4}\bigr),
\qquad
\kappa=\max\left\{2,\frac{4H}{ar}\right\}.
\]
For two-point feedback with \(\rho=\min\{r/2,T^{-1}\}\), we have \(\varepsilon_\rho T\le 2(1+D/r)M\) and \(G_{\mathtt{2P}}=kM\), so
\[
R_\alpha^{\mathrm{stat}}
\le
2\Bigl(1+\frac Dr\Bigr)M
+
\beta DkM\sqrt{T+2\Delta_\star}
=
O\bigl(\sqrt{T+\Delta_\star}\bigr).
\]} Uniform bounds over an adversary class follow by taking its supremum when the stated constants and delay budgets hold uniformly.
\end{proof}

}

\end{document}